\documentclass[11pt]{article}
\usepackage{graphicx, float} 
\usepackage{amsmath,amssymb,amsthm}

\newtheorem{proposition}{Proposition}[section]

\usepackage{amsmath}
\usepackage{booktabs}
\usepackage{multirow}
\usepackage{dutchcal}
\usepackage{xcolor}
\usepackage{amsthm}
\usepackage{caption}
\usepackage{subcaption}
\usepackage[margin=1in]{geometry}
\usepackage{rotating}
\usepackage{adjustbox}
\usepackage{authblk}
\usepackage{booktabs}
\usepackage{physics}
\usepackage{apacite}
\usepackage[authoryear,round]{natbib}

\usepackage{graphicx}%
\usepackage{multirow}%
\usepackage{orcidlink}
\usepackage{amsmath,amssymb,amsfonts}%
\usepackage{amsthm}%
\usepackage{mathrsfs}%
\usepackage[title]{appendix}%
\usepackage{textcomp}%
\usepackage{manyfoot}%
\usepackage{booktabs}%
\usepackage{algorithm}%
\usepackage{algorithmicx}%
\usepackage{algpseudocode}%
\usepackage{listings}%
\usepackage{amssymb}
\usepackage[normalem]{ulem}
\usepackage{array} 
\usepackage{algorithm}
\usepackage{algpseudocode}
\usepackage{subcaption}  
\usepackage{comment}
\usepackage{graphicx}  
\usepackage{tabularx, makecell, array}
\newcolumntype{Y}{>{\raggedright\arraybackslash}X}
\usepackage{booktabs}
\usepackage{makecell}
\usepackage{booktabs,tabularx,makecell,caption}
\usepackage{pdflscape} 

\newcolumntype{C}{>{\centering\arraybackslash}X}
\usepackage[dvipsnames]{xcolor}
\usepackage{hyperref}
\usepackage{cleveref} 

\title{\textcolor{black}{Modeling Zeros, Positive values, and Heavy Tails: A Zero-Adjusted Gamma-Pareto Regression Approach}}
\author[1]{Rohan Hemant Chhatre~\orcidlink{0009-0007-1200-0832}\thanks{Corresponding author. E-mail: rohan.chhatre@uconn.edu}}
\author[1]{Nalini Ravishanker~\orcidlink{0000-0002-2028-4771}\thanks{E-mail: nalini.ravishanker@uconn.edu}}
\author[2]{James O'Donnell~\orcidlink{0000-0001-8845-8910}\thanks{E-mail: james.odonnell@uconn.edu}}
\affil[1]{{Department of Statistics, University of Connecticut, Storrs, CT 06269, U.S.A.}}
\affil[2]{{Connecticut Institute for Resilience and Climate Adaptation, Department of Marine Sciences, University of Connecticut, Groton, CT 06340, U.S.A.}}
\date{}
\begin{document}
\maketitle
\begin{abstract}
{\color{black}
High-frequency non-negative time series often contain frequent zeros, right-skewed positive values, and heavy upper tails, posing challenges for conventional zero-adjusted Gamma regression. We investigate a Gamma-Pareto splicing approach within a distributional regression framework. The resulting Zero-Adjusted Gamma-Pareto (ZAGP) distribution combines a point mass at zero, a Gamma bulk, and a Pareto upper tail, with positive-component mixing probabilities determined by the Gamma distribution at a splice threshold. We derive key distributional properties and develop likelihood-based estimation procedures, including numerical selection of the unknown threshold. A Monte Carlo study assesses parameter recovery under varying zero inflation, tail heaviness, and threshold exceedance frequencies.

We implement ZAGP within Generalized Additive Models for Location, Scale and Shape (GAMLSS), allowing the zero probability, Gamma parameters, and Pareto tail shape to depend separately on covariates. We apply the framework to readjust hourly precipitation from the North American Regional Reanalysis (\textit{NARR}), using \textit{CONUS404} as the reference at seven Connecticut stations. 
Out-of-sample comparisons with zero-adjusted Gamma regression and unadjusted \textit{NARR} show improved prediction accuracy for large observed precipitation amounts and generally lower overall RMSE, although improvements do not extend uniformly to other error measures.
}
\end{abstract}
\section{Introduction}\label{sec:intro}
{\color{black}
High frequency time series with non-negative responses characterized by a substantial proportion of zeros, right-skewed positive observations, and heavy upper tails arise in numerous applications. Examples include hourly observed precipitations \citep{Vogel2024, Chhatre2026} or hourly reanalysis 
values \citep{Rasmussen2023}, hourly sea level data \citep{Pais2023}, and hourly environmental pollutant concentrations \citep{Ott1990, Williams2020}.
Accurate statistical modeling and prediction of environmental time series are important for assessing climate-related risks, supporting natural-hazard preparedness, and understanding environmental health hazards \citep{Iman2006,Friess1977}.
In this paper, we present 
a useful statistical 
approach to model zeros, moderate positive values, and unusually large observations within a coherent regression framework which accommodates 
complex non-linear dynamics
between the response and predictor time series. 
In the case of precipitation, a substantial proportion of hourly observations are exactly zero, reflecting periods without precipitation. Conditional on positive precipitation, the distribution is typically right-skewed, with many relatively small observations and occasional unusually large amounts. These characteristics motivate three 
statistical modeling and forecasting challenges: representing the probability of zero precipitation, describing moderate positive amounts, and adequately characterizing the upper tail.




}
Several statistical approaches have been developed to model non-negative outcomes with zero observations and right-skewed positive values.
In particular, Tweedie compound Poisson–Gamma models provide a unified framework for modeling zeros and positive observations. These models have been applied to precipitation occurrence and intensity \citep{Dunn2004} and to insurance claims, where they accommodate claim-free periods and positive aggregate losses \citep{Jrgensen1994,Smyth_Jørgensen_2002}. Their distributional properties and computational implementation have also been studied extensively \citep{Dunn2005}.

Extensions of the Tweedie model have introduced additional flexibility in modeling semicontinuous observations. In particular, \citet{Gu2024} developed a zero-inflated Tweedie approach. 
However, these models retain the compound Poisson--Gamma structure for positive observations and do not explicitly introduce a separate Pareto component to characterize the upper tail. This motivates considering distributions that accommodate zeros and ordinary positive observations while allowing the behavior of extreme values to be governed by an additional tail parameter.
The generalized additive models for location, scale, and shape (\texttt{gamlss}) framework of  \citet{Rigby2005} provides considerable flexibility by allowing multiple distributional parameters to depend on explanatory variables through separate spline regression equations. The framework also allows new probability distributions to be incorporated into regression models. For example, \citet{Ramires2015} developed a flexible bimodal distribution for lifetime data,
while \citet{Prataviera2021} proposed a new regression model for rates and proportions. Both studies implemented their proposed distributions within \texttt{gamlss}, demonstrating its usefulness for extending existing distributional models. In particular, zero-adjusted distributions provide an alternative approach for non-negative responses, where the probability mass at zero is modeled separately from the distribution of positive observations \citep{Hwang2024}.


Spliced distributions provide an established approach for modeling responses whose central and upper-tail behavior cannot be adequately represented by a single parametric family. 
In particular, \citet{Gan2018} developed spliced regression models for heavy-tailed insurance claims, while \citet{CastroCamilo2019} developed a Gamma-generalized Pareto model for probabilistic wind-speed forecasting. These studies demonstrate the usefulness of combining different distributional families to represent ordinary and extreme observations.

Building on this modeling principle, we investigate a parsimonious zero-adjusted Gamma-Pareto (ZAGP) specification within the \texttt{gamlss} framework. Unlike spliced formulations with independently estimated bulk-tail mixing probabilities, the proposed specification determines the probabilities assigned to the positive components through the Gamma distribution function at the splice threshold. This reduces the number of freely estimated mixing parameters and links the exceedance probability to the Gamma parameters, although it also restricts the flexibility of the mixture. Furthermore, the \texttt{gamlss} implementation allows the zero-adjustment probability, Gamma parameters, and Pareto tail shape to vary separately with explanatory variables, with the splice threshold selected through profile likelihood.

The primary objective of this study is to investigate the estimation and practical implementation of this formulation and to
evaluate whether explicitly modeling the upper tail improves predictive performance when large positive observations are of
particular interest. We address this objective through three contributions. First, we derive the distributional and likelihood properties of ZAGP, develop estimation procedures for its parameters, including the unknown threshold, and investigate their finite-sample performance through Monte Carlo simulation. Second, we implement ZAGP as a four-parameter distributional regression model within \texttt{gamlss}, providing a framework in which zeros, moderate positive values, and upper-tail behavior can be modeled through separate parameter equations. Third, we evaluate the proposed approach in the statistical readjustment of hourly precipitation from the North American Regional Reanalysis (\textit{NARR}), using CONUS404 as the reference. The application examines the improvements and trade-offs associated with introducing
a Pareto upper tail relative to conventional zero-adjusted Gamma regression.

The remainder of this paper is organized as follows. 
Section~\ref{sec:zagp} introduces the ZAGP distribution, and defines its principal properties. Section~\ref{sec:estimation_simulation} describes the maximum likelihood estimation 
and provides a thorough simulation study to test the recovery of the parameters. Additional propositions and their proofs for the limiting distributions, and MLEs 
are described in Appendix~\ref{app:limiting_distributions},~\ref{app:zagp_mle_gamma}.  Section~\ref{sec:gamlss_zagp} presents the implementation of the proposed distribution under the \texttt{gamlss} modeling approach. 
Section~\ref{sec:app} evaluates the proposed approach under the application of readjusting the reanalysis models for precipitation. Section~\ref{sec:conclusion} concludes with a discussion of the model's practical advantages, limitations, potential applications, and directions of future work. 

\section{The Zero-Adjusted Gamma–Pareto Distribution}\label{sec:zagp}
In this section, we define the ZAGP distribution and derive its principal distributional properties, including its 
moments, characteristic function, and limiting relationships with other distributions.
\subsection{Definition}\label{sec:zagp_defn}
Many applied settings produce non-negative, right-skewed outcomes $Y$ with a non-trivial fraction of exact zeros, examples including hourly rainfall \citep{Chhatre2026}, insurance claim amounts, mortgage loans \citep{Tong2013}, biomass, healthcare costs \citep{Wang2023}, etc. 
The gamma distribution (which gives zero probability to $Y$ = 0) or a (truncated) normal approximation are often inadequate.
\citet{Rigby2005, Stasinopoulos2019, Stasinopoulos2017} subsequently proposed the
ZAGA distribution under their \texttt{gamlss} models which handles this by mixing a point mass at zero with a gamma density on the positive axis. 
Thus, the ZAGA (zero-adjusted Gamma) distribution is useful when a continuous non-negative random variable $Y$ has a substantial probability of being exactly zero, while its positive values are continuous and right-skewed. It is represented as a two-component mixture, with
\begin{align}
Y \sim \nu \ \delta_0 + (1-\nu) \ X
\label{eq:Ysim}
\end{align}
where, $\nu$ denotes the probability of an exact zero, $\delta_0$ is the Dirac delta distribution with a point mass at zero, and $X\sim\mathrm{Gamma}(\mu,\sigma)$.
The  p.d.f. of the ZAGA distribution is
\begin{align}
f_{Y}(y \mid \mu, \sigma, \nu) =
\begin{cases}
\nu, & y = 0, \; 0 < \nu < 1 \\[6pt]
(1-\nu) \ f_{X}(y \mid \mu, \sigma)
& y > 0, \; \mu > 0, \; \sigma > 0,
\end{cases}
\label{eq:zaga_pdf}
\end{align}
The corresponding c.d.f of the ZAGA distribution is
\begin{align}
F_{Y}(y \mid \mu, \sigma, \nu) =
\begin{cases}
0, & y < 0,  \\[2pt]
\nu, & y = 0, \; 0 < \nu < 1 \\[2pt]
\nu+(1-\nu) \ F_{X}(y \mid \mu, \sigma)
& y > 0, \; \mu > 0, \; \sigma > 0,
\end{cases}
\label{eq:zaga_cdf}
\end{align}
where
\begin{align}
f_{X}(y \mid \mu, \sigma) = \left[
\frac{1}{(\sigma^2 \mu)^{1/\sigma^2}\,\Gamma(1/\sigma^2)}
\, y^{\frac{1}{\sigma^2}-1}
\, \exp\!\left(-\frac{y}{\sigma^2 \mu}\right)
\right] \mathbf{1}(y>0;\mu>0,\sigma>0)
\label{eq:gamma_pdf_mu_sigma}
\end{align}
\textcolor{black}{is the $\mathrm{Gamma}(\mu,\sigma)$ p.d.f. (with shape $1/\sigma^2$ and scale $\mu \sigma^2$), and 
$P(Y=0)=\nu$. 
The unconditional mean and variance of $Y$ 
are given by $\mathbb{E}(Y) = (1-\nu)\mu$, $\operatorname{Var}(Y) = (1-\nu)\mu^2(\nu + \sigma^2)$, where $\mu$ denotes the mean of the positive observations. 
Note that $\nu$ 
lowers the unconditional mean relative to the conditional gamma mean $\mu$, i.e. $\mathbb{E}(Y)\leq \mathbb{E}(Y|Y>0)$. The change in the unconditional variance relative to the conditional variance depends on the underlying gamma parameters \citep{Rigby2005}.
}
Unlike the Tweedie compound Poisson-Gamma distribution specified by \citet{Jrgensen1987, BarLev1986}, the hurdle-type structure of the ZAGA distribution models zeros independently and therefore provides more flexibility. 

\textcolor{black}{When $Y$ additionally exhibits, heavy-tailed behavior which cannot be adequately explained by the ZAGA distribution. Hence, motivate the ZAGA-Pareto mixture.}

Let $W\sim \mathrm{Pareto}( \tau,u)$. The probability density function of $W$
is defined as follows \citep{johnson1994continuous} 
\begin{align}
f_{{W}}(y \mid \tau,u)
=
\begin{cases}
\dfrac{\tau u^\tau}{y^{\tau+1}},
& y \geq u,\ ; \ u>0,\;\tau>0 \\[8pt]
0,
& y < u\ ; \ u>0,\;\tau>0
\end{cases}
\label{eq:pareto_reparam}
\end{align}

{\color{black}
We define the ZAGP distribution as a three-component
mixture consisting of a point mass at zero, a
truncated Gamma component, and a Pareto upper tail.
Let $X\sim\operatorname{Gamma}(\mu,\sigma)$ and define $X_B$ to have the conditional distribution of $X$ given $0<X\leq u$. Further, let $W\sim\operatorname{Pareto}(\tau,u)$.
The ZAGP random variable $Z$ is then represented by the following three-component mixture:
\begin{equation}
Z\sim
\begin{cases}
0, & \text{with probability } \pi_1,\\
X_B, & \text{with probability } \pi_2,\\
W, & \text{with probability } \pi_3,
\end{cases}
\label{eq:zagp_mixture}
\end{equation}
where
\[
\pi_1=\nu,\qquad
\pi_2=(1-\nu)F_X(u\mid\mu,\sigma),\qquad
\pi_3=(1-\nu)[1-F_X(u\mid\mu,\sigma)].
\]
These mixing probabilities satisfy
$\pi_1+\pi_2+\pi_3=1$.
The corresponding probability mass-density function
is given by \eqref{eq:zagp_pdf}.
}
The distribution can be broadly classified into three components: the \textit{zeros}, the \textit{bulk} and the \textit{tail}. 
\begin{align}
f_Z(y \mid \mu,\sigma,\nu,\tau;u)
=
\begin{cases}
\nu,
& y = 0; \ 0<\nu<1 \\[8pt]
(1-\nu)\,
f_{X}(y \mid \mu,\sigma),
& 0 < y \leq u<\infty; \ \mu,\sigma>0, \ 0<\nu<1 \\[8pt]
(1-\nu)\,
\left[1-{F}_{X}(u \mid \mu,\sigma)\right]\,
f_{{W}}(y \mid u,\tau),
& y > u; \ \mu,\sigma,\tau>0, \ 0<\nu<1,
\end{cases}
\label{eq:zagp_pdf}
\end{align}
The c.d.f of the random variable $Z$ is defined as
\begin{align}
F_Z(y \mid \mu, \sigma, \nu, \tau, u) &=
\begin{cases}
    0, & y<0 \\
    \nu, & y=0; \ 0<\nu<1\\
    \nu+(1-\nu)F_X(y\mid\mu,\sigma), &  0<y\leq u; \ \mu,\sigma>0, \ 0<\nu<1,\\
    1-(1-\nu)\left[1-F_X(u\mid\mu,\sigma)\right] \left(\dfrac{u}{y}\right)^\tau & y>u;  \ \mu,\sigma,\tau>0, \ 0<\nu<1
\end{cases}
\label{eq:zagp_cdf}
\end{align}
\begin{figure}[H]
    \centering
    \includegraphics[width=\textwidth]{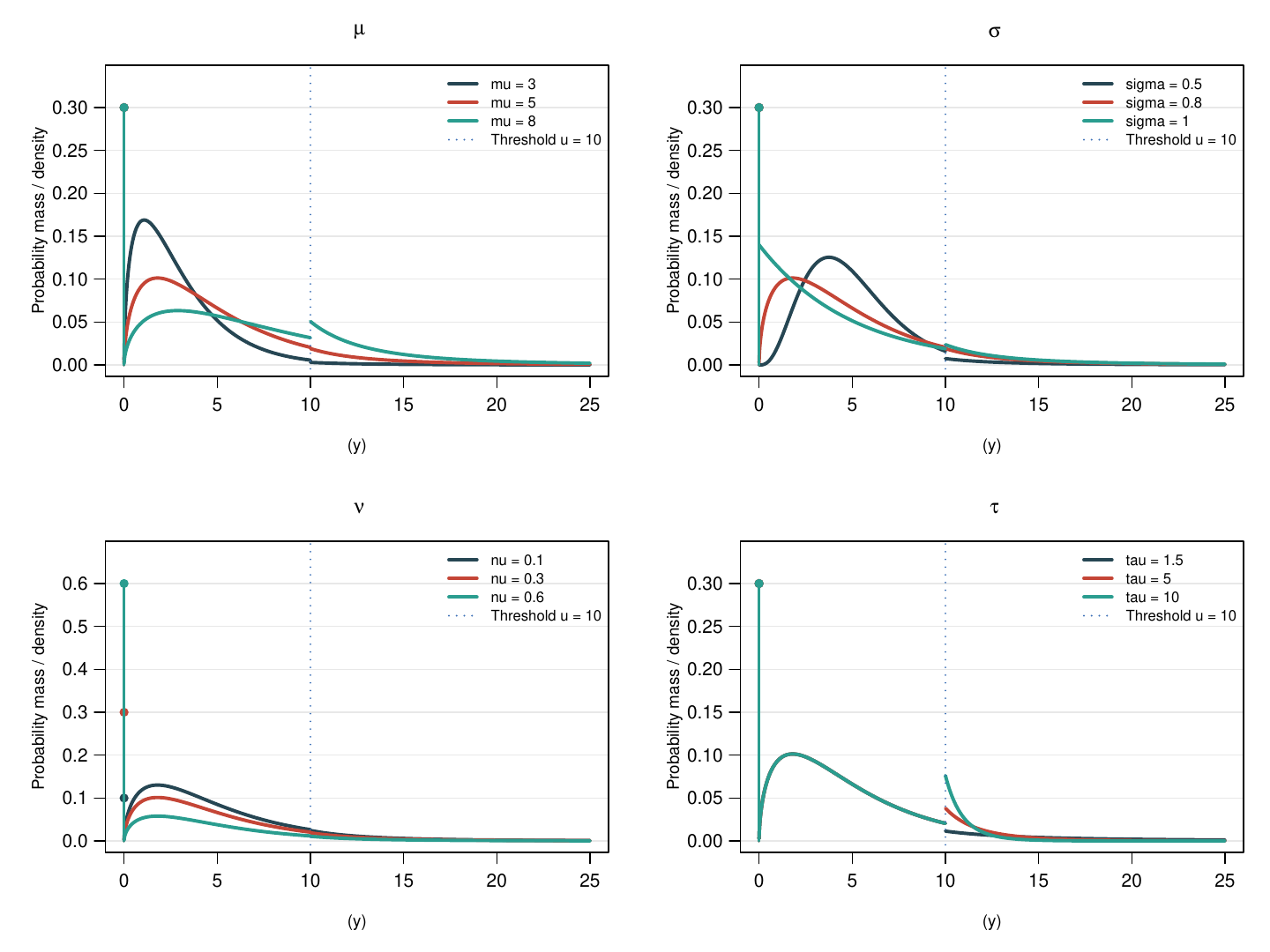}
    \caption{Effect of the ZAGP distributional parameters
    $\mu$, $\sigma$, $\nu$, and $\tau$ on the probability
    mass at zero and the density for positive observations.
    The remaining parameters are held fixed at their
    baseline values. The dotted vertical line indicates
    the pareto threshold parameter set at $u=10$.}
    \label{fig:zagp_parameter_effects}
\end{figure}
\begin{figure}
    \centering
    \includegraphics[width=.75\linewidth]{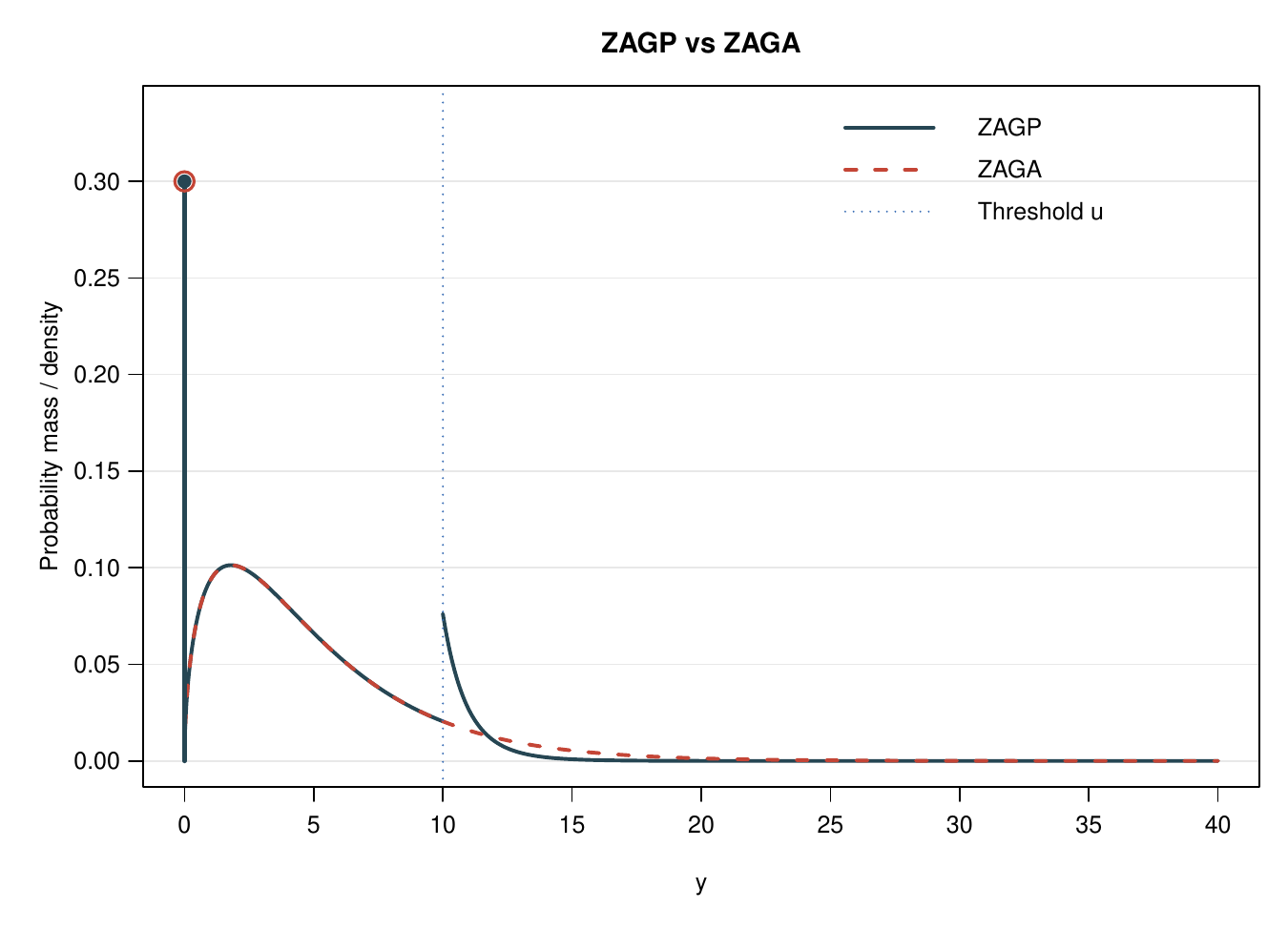}
    \caption{A comparison between the Zero Adjusted Gamma(ZAGA), and the Zero Adjusted Gamma Pareto(ZAGP) probability density functions. The heavy tail nature of ZAGP after threshold $u$ can be useful in many applications.}
    \label{fig:zaga_zagp_pdf_compare}
\end{figure}
\subsection{Generating Functions and Moments}\label{sec:zagp_moments}
In this section, we discuss the existence of the Moment Generating Function (M.G.F.), define the Characteristic Function (C.F), 
and the moments associated with the ZAGP distribution. 
\paragraph{Moment Generating Function (M.G.F.)} 
The M.G.F. of the ZAGP random variable $Z$ does not exist in a neighborhood of zero due to its Pareto upper tail.
The Pareto
distribution has an infinite exponential moment
for any $t>0$ \citep{johnson1994continuous}. In particular,
for $Z\sim\mathrm{ZAGP}(\mu,\sigma,\nu,\tau;u)$,
the contribution of the Pareto component to
$\mathbb{E}(e^{tZ})$ is
\begin{equation}
(1-\nu)\bigl[1-F_X(u\mid\mu,\sigma)\bigr]
\tau u^\tau
\int_u^\infty e^{tz}z^{-(\tau+1)}\,dz
=\infty,\qquad t>0,
\end{equation}
for $0\leq\nu<1$ and finite $u>0$. Consequently, the M.G.F. of $Z$ is not finite for any $t>0$. Despite this, the distribution possesses
finite raw moments of order $r$ whenever
$\tau > r$, as discussed below \citep{Klar2025}.
\paragraph{Characteristic Function (C.F.)} 
Although the moment-generating function of ZAGP is not finite for all $t>0$, its
characteristic function $\mathrm{C}_Z(t)$ exists for all $t\in\mathbb{R}$. For $Z\sim\mathrm{ZAGP}(\mu,\sigma,\nu,\tau;u)$, let $k=1/\sigma^2$ and $\theta=\mu\sigma^2$.
The characteristic function for \(t\neq0\) is given as
\begin{align}
    \mathrm{C}_Z(t) &=
    \nu \ +
    \bigg\{\frac{(1-\nu)\cdot \gamma(k,(\theta^{-1}-\mathrm{i}t)u)\cdot (\theta^{-1}-\mathrm{i}t)^{-k}}{\theta^k\Gamma(k)}\bigg\} \ + 
    \bigg\{(1-\nu) \big(1-F_G(u;k,\theta)\big)\cdot (-\mathrm{i}t)^{\tau}\cdot \Gamma(-\tau,-\mathrm{i}tu)\ \tau u^{\tau} \bigg\}
\label{eq:cf_zagp}
\end{align}

where $\gamma(\cdot,\cdot)$ denotes the lower incomplete Gamma function, and $\Gamma(\cdot,\cdot)$ denotes the upper incomplete Gamma function \citep[Chapter~8]{Gradshteyn2014}, \citep[Section~8.2]{NIST:DLMF}.
At $t=0$, the characteristic function is defined by $C_Z(0)=1$. This agrees with the continuous extension of \eqref{eq:cf_zagp} to $t=0$. Consequently, $C_Z(t)$ exists and is continuous
for all $t\in\mathbb{R}$.
A detailed proof of the C.F. is shown in Appendix~\ref{app:zagp_moments_derivation}.

\paragraph{Moments:} 
We derive the expression for the $r^{\text{th}}$ raw moment of $Z$ in the Appendix~\ref{app:zagp_moments_derivation}. We set $k=\frac{1}{\sigma^2}$, $\theta=\mu \sigma^2$, $F_G(\cdot;k,\theta)$ is the Gamma CDF with shape \(k\) and scale \(\theta\), and to obtain a nice form of $r^{\text{th}}$ raw moment given as follows:
\begin{align}
\mathbb{E}(Z^r) &=
(1-\nu)
\left[
\mu^r \sigma^{2r}
\frac{\Gamma(k+r)}{\Gamma(k)}
F_{G}
\left(
u;
k+r,\theta
\right)
\ + \ 
\left\{
1-
F_{G}
\left(
u;k,\theta
\right)
\right\}
\frac{\tau u^r}{\tau-r}
\right], \quad \tau>r>0
\label{eq:zagp_rth_moment}
\end{align}
The unconditional mean, second raw moment 
are given as  
\begin{align}
\mathbb{E}(Z)=
(1-\nu)
\left[
\mu
F_{G}
\left(
u;
k+1,\theta
\right)
+
\left\{
1-
F_{G}
\left(
u;k,\theta
\right)
\right\}
\frac{\tau u}{\tau-1}
\right], \qquad \tau>1
\label{eq:zagp_E}
\end{align}
\begin{align}
\mathbb{E}(Z^2)=
(1-\nu)
\left[
\mu^2(1+\sigma^2)
F_{G}
\left(
u;
k+2,\theta
\right)
+
\left\{
1-
F_{G}
\left(
u;k,\theta
\right)
\right\}
\frac{\tau u^2}{\tau-2}
\right], \qquad \tau>2
\label{eq:zagp_E2}
\end{align}
The variance, skewness, and kurtosis can be subsequently derived for the random variable $Z$.

\subsection{Limiting distributions and distributional relationships}\label{sec:zagp_limiting}

In this section, we establish limiting
relationships between the ZAGP distribution
and related probability distributions.
Let $X\sim\operatorname{Gamma}(\mu,\sigma)$,
$Y\sim\operatorname{ZAGA}(\mu,\sigma,\nu)$,
and $Z\sim\operatorname{ZAGP}
(\mu,\sigma,\nu,\tau;u)$.
\begin{proposition}[Convergence to ZAGA]
\label{prop:zagp_zaga}
Let $Z\sim\mathrm{ZAGP}(\mu,\sigma,\nu,\tau,u)$,
where $\mu,\sigma,\tau>0$ and $0\leq\nu<1$ are fixed.
Then, as $u\to\infty$,
\begin{align*}
\lim_{u\to\infty}
F_{Z}(y\mid\mu,\sigma,\nu,\tau,u)
=
F_Y(y\mid\mu,\sigma,\nu),
\end{align*}
\begin{align*}
Z_u\xrightarrow[u\to\infty]{d}Y
\end{align*}
\end{proposition}

\begin{proposition}[Convergence to the Gamma-Pareto distribution]
\label{prop:zagp_gp}
Let $Z\sim\mathrm{ZAGP}(\mu,\sigma,\nu,\tau,u)$,
where $\mu,\sigma,\tau,u>0$ are fixed.
As $\nu\to0$, the ZAGP distribution converges
to the Gamma-Pareto spliced distribution
$V\sim\mathrm{GP}(\mu,\sigma,\tau,u)$, with CDF
\begin{equation}
\begin{aligned}
\lim_{\nu\to0}
F_{Z}(y\mid\mu,\sigma,\nu,\tau,u)
&=
\begin{cases}
0, & y\leq0,\\[2mm]
F_X(y\mid\mu,\sigma),
&0<y\leq u,\\[2mm]
1-[1-F_X(u\mid\mu,\sigma)]
\left(\dfrac{u}{y}\right)^\tau,
&y>u
\end{cases}\\[2mm]
&=F_V(y\mid\mu,\sigma,\tau,u)
\end{aligned}
\label{eq:limiting_result_2}
\end{equation}
Consequently,
\begin{equation}
Z\xrightarrow[\nu\to0]{d}V
\end{equation}
\end{proposition}

\begin{proposition}[Degeneracy at zero]
\label{prop:zagp_degenerate}
Let $Z\sim\mathrm{ZAGP}(\mu,\sigma,\nu,\tau,u)$,
where $\mu,\sigma,\tau,u>0$ are fixed.
Then, as $\nu\to1$,
\begin{equation}
Z\xrightarrow[\nu\to1]{d}\delta_0
\label{eq:limiting_result_3}
\end{equation}
where the limiting distribution is the Dirac
measure $\delta_0$, concentrated at zero.
\end{proposition}

The proofs of Propositions~\ref{prop:zagp_zaga}-\ref{prop:zagp_degenerate} are provided in
Appendix~\ref{app:limiting_distributions}.
\section{Parameter Estimation and simulation study}\label{sec:estimation_simulation}
In Section~\ref{subsec:mle}, we derive the maximum likelihood estimators for the ZAGP distribution defined in~\eqref{eq:zagp_pdf}. Closed-form expressions are obtained for some parameters, while others are estimated numerically using likelihood score equations and profile likelihood. In Section~\ref{subsec:simulation}, we conduct a Monte Carlo simulation study to evaluate the ability of the proposed estimation procedure to recover the true parameter values, $\boldsymbol{\varphi}=(\mu,\sigma,\nu,\tau,u)^\top$.
\subsection{Maximum Likelihood Estimation}
\label{subsec:mle}
{\color{black}
Let $Z_1,Z_2,\ldots Z_n$ be independent identically distributed $\mathrm{ZAGP}(\mu,\sigma,\nu,\tau,u)$ random variables. 
The parameter
vector is denoted by
$\boldsymbol{\varphi}=(\mu,\sigma,\nu,\tau,u)^\top$,
with $\mu,\sigma,\tau>0$ and $0<\nu<1$,$u>0$.
We first define the index sets given as
\begin{align}
\label{eq:index_sets}
\mathcal{I}_0 &= \{i:Z_i=0\} \nonumber\\
\mathcal{I}_B &= \{i:0<Z_i\leq u\} \\ 
\mathcal{I}_T &= \{i:Z_i>u\}\nonumber
\end{align}
with corresponding sample sizes $n_0= |\mathcal{I}_0|$, $n_B=|\mathcal{I}_B|$, and
$n_T=|\mathcal{I}_T|$, such that $n=n_0+n_B+n_T$.
Using the density function in
\eqref{eq:zagp_pdf}, the likelihood function is
\begin{align}
L(\boldsymbol{\varphi})
={}&
\nu^{n_0}(1-\nu)^{n-n_0}
\prod_{i\in\mathcal{I}_B}
f_X(Z_i\mid\mu,\sigma)
\nonumber\\
&\times
[1-F_X(u\mid\mu,\sigma)]^{n_T}
\prod_{i\in\mathcal{I}_T}
\frac{\tau u^\tau}{Z_i^{\tau+1}}
\label{eq:zagp_likelihood}
\end{align}
where $f_X$ and $F_X$ denote the density and
cumulative distribution function of the Gamma
distribution, respectively.
Taking logarithm for \eqref{eq:zagp_likelihood}, the log-likelihood is
\begin{align}
\ell(\boldsymbol{\varphi})
={}&
n_0\log\nu+(n-n_0)\log(1-\nu)
+
\sum_{i\in\mathcal{I}_B}
\log f_X(Z_i\mid\mu,\sigma)
+
n_T\log[1-F_X(u\mid\mu,\sigma)]
\nonumber\\
&+
n_T\log\tau+n_T\tau\log u
-
(\tau+1)\sum_{i\in\mathcal{I}_T}\log Z_i
\label{eq:zagp_loglik}
\end{align}

{\color{black}
An important feature of the ZAGP likelihood is that, conditional on a fixed threshold $u$, the log-likelihood can be decomposed as
\begin{equation}
\ell(\boldsymbol{\varphi};u)
=
\ell_0(\nu)
+
\ell_G(\mu,\sigma;u)
+
\ell_P(\tau;u),
\end{equation}
where $\ell_0$ corresponds to the zero-adjustment component, $\ell_G$ contains the Gamma density and survival contributions, and $\ell_P$ corresponds to the Pareto tail contribution.

Consequently, for a fixed $u$, the parameters $\nu$, $(\mu,\sigma)$, and $\tau$ can be estimated separately by maximizing their respective log-likelihood components. When $u$ is unknown, however, its estimation involves both the Gamma and Pareto components, and the threshold is estimated using the profile-likelihood procedure described below.
}
\paragraph{Maximum Likelihood Estimator of $\nu$:}
Differentiating \eqref{eq:zagp_loglik} with respect
to $\nu$ gives
\begin{equation*}
\frac{\partial\ell}{\partial\nu}
=
\frac{n_0}{\nu}
-
\frac{n-n_0}{1-\nu}
\end{equation*}

Equating the score function to zero, we obtain the maximum likelihood estimator of $\nu$
\begin{equation}
\widehat{\nu}=\frac{n_0}{n}
\label{eq:zagp_nu_mle}
\end{equation}
\paragraph{Maximum Likelihood Estimator of $\tau$:}
Similarly, differentiating the log-likelihood
with respect to $\tau$ gives
\begin{equation*}
\frac{\partial\ell}{\partial\tau}
=
\frac{n_T}{\tau}
-
\sum_{i\in\mathcal{I}_T}
\log\left(\frac{Z_i}{u}\right)
\end{equation*}
Thus, provided $n_T>0$, the maximum likelihood
estimator of the Pareto shape parameter is
\begin{equation}
\widehat{\tau}
=
\frac{n_T}{
\displaystyle\sum_{i\in\mathcal{I}_T}
\log(Z_i/u)
}
\label{eq:zagp_tau_mle}
\end{equation}
\paragraph{Maximum Likelihood Estimators of $\mu$ and $\sigma$:}
The maximum likelihood estimators of $\mu$, and $\sigma$ are obtained by maximizing the gamma component of the log-likelihood function in
\eqref{eq:zagp_loglik}. In particular, 
the corresponding score equations are
\begin{align}
\frac{\partial\ell}{\partial\mu}
&=
\sum_{i\in\mathcal{I}_B}
\frac{Z_i-\mu}{\mu^2\sigma^2}
+n_T\frac{\partial}{\partial\mu}
\log[1-F_X(u\mid\mu,\sigma)]
=0,
\label{eq:zagp_mu_score}\\[2mm]
\frac{\partial\ell}{\partial\sigma}
&=
\frac{2}{\sigma^3}
\sum_{i\in\mathcal{I}_B}
\left[
\frac{Z_i}{\mu}-1
+\log\left(\frac{\mu\sigma^2}{Z_i}\right)
+\psi\left(\frac{1}{\sigma^2}\right)
\right]+
n_T\frac{\partial}{\partial\sigma}
\log[1-F_X(u\mid\mu,\sigma)]
=0,
\end{align}
where $\psi(x) = \frac{d}{dx}\operatorname{ln}\Gamma(x)$ denotes the digamma function.
The estimators of the Gamma parameters $\mu$ and $\sigma$
do not generally admit closed-form solutions. Instead,
they are obtained by numerically solving the corresponding
score equations,
\begin{equation}
\frac{\partial\ell}{\partial\mu}=0,
\qquad
\frac{\partial\ell}{\partial\sigma}=0.
\label{eq:zagp_gamma_score_system}
\end{equation}
Analytical expressions for these score functions are
provided in Appendix~\ref{app:zagp_mle_gamma}.

\paragraph{Maximum Likelihood Estimation of the Threshold $u$:}
When the threshold $u$ is unknown, it must be estimated jointly with the other parameters. Unlike $\nu$ and $\tau$, the threshold does not admit a closed-form maximum likelihood estimator.
For a fixed partition of the observations into the Gamma and Pareto components, differentiation of \eqref{eq:zagp_loglik} with respect to $u$ gives
\begin{equation}
\frac{\partial\ell}{\partial u}
=
n_T
\left[
\frac{\tau}{u}
-
\frac{f_X(u\mid\mu,\sigma)}
{1-F_X(u\mid\mu,\sigma)}
\right]
\label{eq:zagp_u_score}
\end{equation}
where $n_T=|\mathcal{I}_T|$. $\mathcal{I}_T$ is described in~\eqref{eq:index_sets}.  
Equating \eqref{eq:zagp_u_score} to zero, we obtain the corresponding score equation
\begin{equation}
\frac{\tau}{u}
=
\frac{f_X(u\mid\mu,\sigma)}
{1-F_X(u\mid\mu,\sigma)}
\label{eq:zagp_u_score_equation}
\end{equation}

The right-hand side of
\eqref{eq:zagp_u_score_equation} is the hazard
function of the Gamma distribution. Thus, an
interior stationary point satisfies
\begin{equation}
\tau = u\,h_X(u\mid\mu,\sigma),
\label{eq:zagp_u_hazard}
\end{equation}
where
$h_X(u\mid\mu,\sigma)
=f_X(u\mid\mu,\sigma)/
[1-F_X(u\mid\mu,\sigma)]$.

The ZAGP density in~\eqref{eq:zagp_pdf}, and the Figures~\ref{fig:zagp_parameter_effects}~and~\ref{fig:zaga_zagp_pdf_compare} illustrate that the the density can be discontinuous at the threshold~$u$. 
The log-likelihood is not globally differentiable with respect to $u$, and solving the score equation alone need not yield the maximum likelihood estimate.
We therefore adopt a 
profile-likelihood approach to estimate the unknown threshold $u$. For a given value of $u$, the remaining four parameters are estimated by maximizing the log-likelihood conditional on that threshold. The resulting maximized log-likelihood is
denoted by
\begin{equation}
\ell_p(u)
=
\max_{\mu,\sigma,\nu,\tau}
\ell(\mu,\sigma,\nu,\tau;u)
\label{eq:zagp_u_profile_mle}
\end{equation}

To estimate $u$, we first evaluate $\ell_p(u)$ over an initial grid of candidate thresholds. At each candidate, the estimates of $\mu$, $\sigma$, $\nu$, and $\tau$ are recalculated, and the corresponding maximized log-likelihood is recorded. The candidates with the highest profile log-likelihoods are then used as starting points for further numerical optimization using the likelihood score functions.  However, since the likelihood is not globally differentiable with respect to $u$, we also evaluate the profile log-likelihood at and near relevant observed
values, as well as at identified roots of the threshold score equation.


All evaluated candidates are compared using their maximized profile log-likelihoods, and the estimated threshold is given by
\begin{equation}
\widehat{u}
=
\underset{u\in\mathcal{U}_{\mathrm{eval}}}
{\operatorname{arg\,max}}
\ell_p(u)
\label{eq:zagp_u_hat}
\end{equation}
where $\mathcal{U}_{\mathrm{eval}}$ denotes the
set of admissible thresholds examined during
the numerical search. The estimates of the remaining distributional
parameters are obtained by maximizing the
likelihood conditional on $\widehat{u}$.




In the Monte Carlo simulation study, threshold estimation is conducted over the restricted interval $6\leq u\leq24$. Candidate thresholds must leave at least three observations in the Pareto component and ten positive observations in the Gamma component. An initial grid $u\in\{6,8,\ldots,24\}$ is used to initialize the score-assisted numerical search, with additional candidates evaluated through continuous optimization and examination of relevant observation boundaries.

The resulting estimate maximizes the profile log-likelihood over the admissible candidates examined by the numerical procedure, rather than necessarily representing the unrestricted global maximum.

\subsection{Simulation Study}\label{subsec:simulation}
A Monte Carlo simulation study is conducted to investigate the finite-sample performance of the maximum likelihood estimators under the proposed ZAGP distribution. We examine parameter recovery, estimation accuracy, and the parameter convergence 
under different sample sizes. 


For each parameter configuration
$\boldsymbol{\varphi}
=(\mu,\sigma,\nu,\tau,u)^\top$,
independent random samples are generated from the ZAGP distribution. The random sample generation is performed using the \texttt{rZAGP($\ldots$)} function developed for \texttt{R}.
The sample sizes are chosen as
$n\in\{500,2500,5000,10000,20000,50000\}$.
For each configuration and sample size, $B=1000$ 
Monte Carlo replications are generated, and the parameters are estimated by using the expressions obtained in Section~\ref{subsec:mle}. The parameters $\nu, \tau$ have closed form expressions. However, the parameters $\mu,\sigma$ are estimated using the score equations \eqref{eq:zagp_mu_score}, \eqref{eq:zagp_sigma_score} mentioned in Appendix~\ref{app:zagp_mle_gamma}. This is operationalized in \texttt{R} using \texttt{stats::optim($\ldots$)} with the \texttt{BFGS} optimixation method.

For a given parameter $\varphi_j; \ j=1,\ldots 5$, let
$\widehat{\varphi}_j^{(b)}$ denote its estimate in the $b^{\text{th}}$ replication.
We report the following summary measures in~\eqref{eq:summary metric} across the $B$ replications for the five scenarios described in Table~\ref{tab:zagp_simulation_scenarios}.

\begin{table}[H]
\centering
\begin{tabular}{|l|c|c|c|c|c|}
\hline
\textbf{Scenario} &
$\boldsymbol{\mu}$ &
$\boldsymbol{\sigma}$ &
$\boldsymbol{\nu}$ &
$\boldsymbol{\tau}$ &
$\boldsymbol{u}$ \\
\hline
Baseline         & 5 & 0.7 & 0.3 & 2.5 & 10 \\
Zero inflation   & 5 & 0.7 & 0.7 & 2.5 & 10 \\
Heavy tail       & 5 & 0.7 & 0.3 & 1.3 & 10 \\
Light tail       & 5 & 0.7 & 0.3 & 5.0 & 10 \\
Rare exceedances & 5 & 0.7 & 0.3 & 2.5 & 20 \\
\hline
\end{tabular}
\caption{The parameter configurations used for the ZAGP Monte Carlo simulation study.}
\label{tab:zagp_simulation_scenarios}
\end{table}
\begin{align}
\label{eq:summary metric}
\operatorname{\text{Average Bias ($\varphi_j$)}}
&=
\frac{1}{B}
\sum_{b=1}^{B}
\left(\widehat{\varphi}_j^{(b)}-\varphi_j\right) \nonumber \\
\operatorname{\text{Average RMSE ($\varphi_j$)}}
&=
\sqrt{
\frac{1}{B}
\sum_{b=1}^{B}
\left(\widehat{\varphi}_j^{(b)}-\varphi_j\right)^2
}  \\
\operatorname{\text{Average Estimate ($\varphi_j$)}}  &= \frac{1}{B} \sum_{b=1}^{B}\widehat{\varphi}^{(b)}_j \nonumber
\end{align}
The Monte Carlo simulation results presented in Tables~\ref{tab:zagp_sim_baseline}-\ref{tab:zagp_sim_rare_exceedances} demonstrate the finite-sample performance of th ZAGP maximum likelihood estimators proposed in Section~\ref{subsec:mle}. Across the five scenarios, the estimators of $\mu$, $\sigma$, and $\nu$ exhibit small biases and decreasing RMSE as the sample size increases. The estimator of the Pareto shape, and threshold parameter $\tau$, and $u$ improves slowly as compared to the other parameters 
with increasing sample size.
This is because the
effective sample size ($n_\text{tail}$) shown in~\eqref{eq:effective_sample_size_tau}, which is required to estimate $\tau$ is small in comparison with sample size $n$. In the rare exceedances scenario, approximately only $0.197\%$ of the observations are available to estimate the parameter $\tau$.
\begin{equation}
\begin{aligned}
\mathbb{E}[n_{\mathrm{tail}}]
&=n(1-\nu)\left[1-F_X(u\mid\mu,\sigma)\right]
\end{aligned}
\label{eq:effective_sample_size_tau}
\end{equation}

The rare-exceedances scenario also illustrates the effect of the admissibility restrictions imposed during threshold estimation. At
$n=500$, the expected number of observations exceeding the true threshold $u=20$ is approximately $0.98$. Consequently, the true threshold frequently fails to satisfy the minimum-three-exceedances requirement used in the numerical search. The large estimation errors for $\tau$ and $u$ at smaller sample sizes therefore reflect both limited tail information and the effect of the threshold admissibility constraint.

In 
Table~\ref{tab:zagp_sim_rare_exceedances}, average measures pertaining to $\tau$ are substantially less precise for smaller samples. 
Nevertheless, both bias, and RMSE decrease as the sample size increases. 
Figure~\ref{fig:bias_by_sample_size} demonstrates the decrease in bias with the sample size $n$. 
Additional simulation results for all sample sizes considered in the study, and for various other parameters is made 
available in the \href{https://github.com/Rohan-Chhatre/precip_2.0}{GitHub repository}.
\begin{table}[H]
\centering
\small
\resizebox{\textwidth}{!}{%
\begin{tabular}{|c|c|c|c|c|c|}
\hline
$\mathbf{n}$ & \textbf{Parameter} & \textbf{True value} & \textbf{Average estimate} & \textbf{Average Bias} & \textbf{Average RMSE} \\
\hline
\multirow{5}{*}{500} & $\mu$ & 5.0 & 5.029 & +0.029 & 0.213 \\
  & $\sigma$ & 0.7 & 0.701 & +0.001 & 0.030 \\
  & $\nu$ & 0.3 & 0.300 & 0.000* & 0.021 \\
  & $\tau$ & 2.5 & 3.103 & +0.603 & 5.884 \\
  & $u$ & 10 & 10.083 & +0.083 & 3.098 \\
\hline
\multirow{5}{*}{2,500} & $\mu$ & 5.0 & 4.997 & -0.003 & 0.088 \\
  & $\sigma$ & 0.7 & 0.699 & -0.001 & 0.013 \\
  & $\nu$ & 0.3 & 0.300 & +0.0004 & 0.009 \\
  & $\tau$ & 2.5 & 2.497 & -0.003 & 0.227 \\
  & $u$ & 10 & 9.499 & -0.501 & 1.246 \\
\hline
\multirow{5}{*}{5,000} & $\mu$ & 5.0 & 4.996 & -0.004 & 0.063 \\
  & $\sigma$ & 0.7 & 0.699 & -0.001 & 0.008 \\
  & $\nu$ & 0.3 & 0.300 & 0.000* & 0.007 \\
  & $\tau$ & 2.5 & 2.511 & +0.011 & 0.147 \\
  & $u$ & 10 & 9.554 & -0.446 & 0.901 \\
\hline
\multirow{5}{*}{10,000} & $\mu$ & 5.0 & 4.999 & -0.001 & 0.043 \\
  & $\sigma$ & 0.7 & 0.699 & -0.001 & 0.006 \\
  & $\nu$ & 0.3 & 0.300 & 0.000* & 0.005 \\
  & $\tau$ & 2.5 & 2.504 & +0.004 & 0.107 \\
  & $u$ & 10 & 9.766 & -0.234 & 0.599 \\
\hline
\multirow{5}{*}{20,000} & $\mu$ & 5.0 & 4.999 & -0.001 & 0.030 \\
  & $\sigma$ & 0.7 & 0.700 & 0.000* & 0.004 \\
  & $\nu$ & 0.3 & 0.300 & -0.0001 & 0.003 \\
  & $\tau$ & 2.5 & 2.500 & -0.0002 & 0.073 \\
  & $u$ & 10 & 9.890 & -0.110 & 0.346 \\
\hline
\multirow{5}{*}{50,000} & $\mu$ & 5.0 & 5.000 & +0.0004 & 0.019 \\
  & $\sigma$ & 0.7 & 0.700 & 0.000* & 0.003 \\
  & $\nu$ & 0.3 & 0.300 & 0.000* & 0.002 \\
  & $\tau$ & 2.5 & 2.503 & +0.003 & 0.046 \\
  & $u$ & 10 & 9.973 & -0.027 & 0.079 \\
\hline
\end{tabular}%
}
\caption{Monte Carlo performance of the ZAGP score-assisted estimators when the threshold $u$ is estimated: baseline scenario. An asterisk indicates an absolute average bias smaller than $10^{-4}$.}
\label{tab:zagp_sim_baseline}
\end{table}

\begin{table}[H]
\centering
\small
\resizebox{\textwidth}{!}{%
\begin{tabular}{|c|c|c|c|c|c|}
\hline
$\mathbf{n}$ & \textbf{Parameter} & \textbf{True value} & \textbf{Average estimate} & \textbf{Average Bias} & \textbf{Average RMSE} \\
\hline
\multirow{5}{*}{500} & $\mu$ & 5.0 & 5.037 & +0.037 & 0.337 \\
  & $\sigma$ & 0.7 & 0.703 & +0.003 & 0.043 \\
  & $\nu$ & 0.7 & 0.699 & -0.001 & 0.020 \\
  & $\tau$ & 2.5 & 3.890 & +1.390 & 8.419 \\
  & $u$ & 10 & 9.751 & -0.249 & 2.957 \\
\hline
\multirow{5}{*}{2,500} & $\mu$ & 5.0 & 5.003 & +0.003 & 0.148 \\
  & $\sigma$ & 0.7 & 0.700 & +0.0004 & 0.020 \\
  & $\nu$ & 0.7 & 0.700 & +0.0004 & 0.009 \\
  & $\tau$ & 2.5 & 2.474 & -0.026 & 0.971 \\
  & $u$ & 10 & 9.567 & -0.433 & 2.101 \\
\hline
\multirow{5}{*}{5,000} & $\mu$ & 5.0 & 4.997 & -0.003 & 0.098 \\
  & $\sigma$ & 0.7 & 0.699 & -0.001 & 0.013 \\
  & $\nu$ & 0.7 & 0.700 & 0.000* & 0.007 \\
  & $\tau$ & 2.5 & 2.469 & -0.031 & 0.244 \\
  & $u$ & 10 & 9.538 & -0.462 & 1.451 \\
\hline
\multirow{5}{*}{10,000} & $\mu$ & 5.0 & 4.996 & -0.004 & 0.069 \\
  & $\sigma$ & 0.7 & 0.699 & -0.001 & 0.009 \\
  & $\nu$ & 0.7 & 0.700 & 0.000* & 0.005 \\
  & $\tau$ & 2.5 & 2.495 & -0.005 & 0.160 \\
  & $u$ & 10 & 9.606 & -0.394 & 0.918 \\
\hline
\multirow{5}{*}{20,000} & $\mu$ & 5.0 & 4.998 & -0.002 & 0.047 \\
  & $\sigma$ & 0.7 & 0.699 & -0.001 & 0.006 \\
  & $\nu$ & 0.7 & 0.700 & 0.000* & 0.003 \\
  & $\tau$ & 2.5 & 2.501 & +0.001 & 0.108 \\
  & $u$ & 10 & 9.729 & -0.271 & 0.642 \\
\hline
\multirow{5}{*}{50,000} & $\mu$ & 5.0 & 4.998 & -0.002 & 0.029 \\
  & $\sigma$ & 0.7 & 0.700 & -0.0002 & 0.004 \\
  & $\nu$ & 0.7 & 0.700 & 0.000* & 0.002 \\
  & $\tau$ & 2.5 & 2.508 & +0.008 & 0.071 \\
  & $u$ & 10 & 9.905 & -0.095 & 0.308 \\
\hline
\end{tabular}%
}
\caption{Monte Carlo performance of the ZAGP score-assisted estimators when the threshold $u$ is estimated: zero-inflation scenario. An asterisk indicates an absolute average bias smaller than $10^{-4}$.}
\label{tab:zagp_sim_zero_inflation}
\end{table}

\begin{table}[H]
\centering
\small
\resizebox{\textwidth}{!}{%
\begin{tabular}{|c|c|c|c|c|c|}
\hline
$\mathbf{n}$ & \textbf{Parameter} & \textbf{True value} & \textbf{Average estimate} & \textbf{Average Bias} & \textbf{Average RMSE} \\
\hline
\multirow{5}{*}{500} & $\mu$ & 5.0 & 4.977 & -0.023 & 0.197 \\
  & $\sigma$ & 0.7 & 0.696 & -0.004 & 0.027 \\
  & $\nu$ & 0.3 & 0.301 & +0.001 & 0.021 \\
  & $\tau$ & 1.3 & 1.309 & +0.009 & 0.279 \\
  & $u$ & 10 & 9.782 & -0.218 & 0.983 \\
\hline
\multirow{5}{*}{2,500} & $\mu$ & 5.0 & 4.997 & -0.003 & 0.086 \\
  & $\sigma$ & 0.7 & 0.699 & -0.001 & 0.011 \\
  & $\nu$ & 0.3 & 0.300 & +0.0001 & 0.009 \\
  & $\tau$ & 1.3 & 1.299 & -0.001 & 0.103 \\
  & $u$ & 10 & 9.954 & -0.046 & 0.123 \\
\hline
\multirow{5}{*}{5,000} & $\mu$ & 5.0 & 4.997 & -0.003 & 0.061 \\
  & $\sigma$ & 0.7 & 0.700 & 0.000* & 0.008 \\
  & $\nu$ & 0.3 & 0.300 & -0.0002 & 0.006 \\
  & $\tau$ & 1.3 & 1.315 & +0.015 & 0.094 \\
  & $u$ & 10 & 9.926 & -0.074 & 0.288 \\
\hline
\multirow{5}{*}{10,000} & $\mu$ & 5.0 & 4.999 & -0.001 & 0.043 \\
  & $\sigma$ & 0.7 & 0.700 & -0.0001 & 0.006 \\
  & $\nu$ & 0.3 & 0.300 & 0.000* & 0.004 \\
  & $\tau$ & 1.3 & 1.300 & +0.0002 & 0.052 \\
  & $u$ & 10 & 9.988 & -0.012 & 0.032 \\
\hline
\multirow{5}{*}{20,000} & $\mu$ & 5.0 & 4.998 & -0.002 & 0.031 \\
  & $\sigma$ & 0.7 & 0.700 & -0.0001 & 0.004 \\
  & $\nu$ & 0.3 & 0.300 & 0.000* & 0.003 \\
  & $\tau$ & 1.3 & 1.300 & +0.0002 & 0.037 \\
  & $u$ & 10 & 9.994 & -0.006 & 0.013 \\
\hline
\multirow{5}{*}{50,000} & $\mu$ & 5.0 & 4.999 & -0.001 & 0.020 \\
  & $\sigma$ & 0.7 & 0.700 & 0.000* & 0.002 \\
  & $\nu$ & 0.3 & 0.300 & 0.000* & 0.002 \\
  & $\tau$ & 1.3 & 1.300 & -0.0002 & 0.023 \\
  & $u$ & 10 & 9.997 & -0.003 & 0.007 \\
\hline
\end{tabular}%
}
\caption{Monte Carlo performance of the ZAGP score-assisted estimators when the threshold $u$ is estimated: heavy-tail scenario. An asterisk indicates an absolute average bias smaller than $10^{-4}$.}
\label{tab:zagp_sim_heavy_tail}
\end{table}

\begin{table}[H]
\centering
\small
\resizebox{\textwidth}{!}{%
\begin{tabular}{|c|c|c|c|c|c|}
\hline
$\mathbf{n}$ & \textbf{Parameter} & \textbf{True value} & \textbf{Average estimate} & \textbf{Average Bias} & \textbf{Average RMSE} \\
\hline
\multirow{5}{*}{500} & $\mu$ & 5.0 & 5.012 & +0.012 & 0.198 \\
  & $\sigma$ & 0.7 & 0.701 & +0.001 & 0.026 \\
  & $\nu$ & 0.3 & 0.300 & -0.0001 & 0.021 \\
  & $\tau$ & 5.0 & 10.013 & +5.013 & 12.594 \\
  & $u$ & 10 & 11.680 & +1.680 & 3.185 \\
\hline
\multirow{5}{*}{2,500} & $\mu$ & 5.0 & 4.993 & -0.007 & 0.086 \\
  & $\sigma$ & 0.7 & 0.700 & -0.0004 & 0.012 \\
  & $\nu$ & 0.3 & 0.300 & 0.000* & 0.009 \\
  & $\tau$ & 5.0 & 6.641 & +1.641 & 9.368 \\
  & $u$ & 10 & 10.804 & +0.804 & 2.599 \\
\hline
\multirow{5}{*}{5,000} & $\mu$ & 5.0 & 5.001 & +0.001 & 0.062 \\
  & $\sigma$ & 0.7 & 0.699 & -0.001 & 0.008 \\
  & $\nu$ & 0.3 & 0.300 & 0.000* & 0.006 \\
  & $\tau$ & 5.0 & 5.227 & +0.227 & 2.186 \\
  & $u$ & 10 & 10.333 & +0.333 & 1.582 \\
\hline
\multirow{5}{*}{10,000} & $\mu$ & 5.0 & 5.004 & +0.004 & 0.044 \\
  & $\sigma$ & 0.7 & 0.700 & -0.0002 & 0.006 \\
  & $\nu$ & 0.3 & 0.300 & 0.000* & 0.004 \\
  & $\tau$ & 5.0 & 5.041 & +0.041 & 0.215 \\
  & $u$ & 10 & 10.033 & +0.033 & 0.091 \\
\hline
\multirow{5}{*}{20,000} & $\mu$ & 5.0 & 5.001 & +0.001 & 0.031 \\
  & $\sigma$ & 0.7 & 0.700 & 0.000* & 0.004 \\
  & $\nu$ & 0.3 & 0.300 & 0.000* & 0.003 \\
  & $\tau$ & 5.0 & 5.019 & +0.019 & 0.135 \\
  & $u$ & 10 & 10.014 & +0.014 & 0.036 \\
\hline
\multirow{5}{*}{50,000} & $\mu$ & 5.0 & 5.000 & 0.000* & 0.019 \\
  & $\sigma$ & 0.7 & 0.700 & 0.000* & 0.003 \\
  & $\nu$ & 0.3 & 0.300 & 0.000* & 0.002 \\
  & $\tau$ & 5.0 & 5.006 & +0.006 & 0.087 \\
  & $u$ & 10 & 10.006 & +0.006 & 0.014 \\
\hline
\end{tabular}%
}
\caption{Monte Carlo performance of the ZAGP score-assisted estimators when the threshold $u$ is estimated: light-tail scenario. An asterisk indicates an absolute average bias smaller than $10^{-4}$.}
\label{tab:zagp_sim_light_tail}
\end{table}

\begin{table}[H]
\centering
\small
\resizebox{\textwidth}{!}{%
\begin{tabular}{|c|c|c|c|c|c|}
\hline
$\mathbf{n}$ & \textbf{Parameter} & \textbf{True value} & \textbf{Average estimate} & \textbf{Average Bias} & \textbf{Average RMSE} \\
\hline
\multirow{5}{*}{500} & $\mu$ & 5.0 & 5.031 & +0.031 & 0.198 \\
  & $\sigma$ & 0.7 & 0.702 & +0.002 & 0.026 \\
  & $\nu$ & 0.3 & 0.299 & -0.001 & 0.021 \\
  & $\tau$ & 2.5 & 13.388 & +10.888 & 23.886 \\
  & $u$ & 20 & 13.592 & -6.408 & 7.198 \\
\hline
\multirow{5}{*}{2,500} & $\mu$ & 5.0 & 5.006 & +0.006 & 0.084 \\
  & $\sigma$ & 0.7 & 0.700 & 0.000* & 0.011 \\
  & $\nu$ & 0.3 & 0.299 & -0.001 & 0.009 \\
  & $\tau$ & 2.5 & 5.043 & +2.543 & 11.031 \\
  & $u$ & 20 & 17.523 & -2.477 & 3.953 \\
\hline
\multirow{5}{*}{5,000} & $\mu$ & 5.0 & 4.998 & -0.002 & 0.060 \\
  & $\sigma$ & 0.7 & 0.700 & -0.0005 & 0.008 \\
  & $\nu$ & 0.3 & 0.300 & 0.000* & 0.006 \\
  & $\tau$ & 2.5 & 2.925 & +0.425 & 1.992 \\
  & $u$ & 20 & 19.041 & -0.959 & 2.453 \\
\hline
\multirow{5}{*}{10,000} & $\mu$ & 5.0 & 4.998 & -0.002 & 0.043 \\
  & $\sigma$ & 0.7 & 0.700 & -0.0003 & 0.006 \\
  & $\nu$ & 0.3 & 0.300 & -0.0002 & 0.004 \\
  & $\tau$ & 2.5 & 2.551 & +0.051 & 0.884 \\
  & $u$ & 20 & 19.768 & -0.232 & 1.220 \\
\hline
\multirow{5}{*}{20,000} & $\mu$ & 5.0 & 4.999 & -0.001 & 0.030 \\
  & $\sigma$ & 0.7 & 0.700 & 0.000* & 0.004 \\
  & $\nu$ & 0.3 & 0.300 & +0.0003 & 0.003 \\
  & $\tau$ & 2.5 & 2.511 & +0.011 & 0.461 \\
  & $u$ & 20 & 19.922 & -0.078 & 0.537 \\
\hline
\multirow{5}{*}{50,000} & $\mu$ & 5.0 & 5.000 & +0.0004 & 0.018 \\
  & $\sigma$ & 0.7 & 0.700 & 0.000* & 0.002 \\
  & $\nu$ & 0.3 & 0.300 & 0.000* & 0.002 \\
  & $\tau$ & 2.5 & 2.508 & +0.008 & 0.259 \\
  & $u$ & 20 & 19.967 & -0.033 & 0.184 \\
\hline
\end{tabular}%
}
\caption{Monte Carlo performance of the ZAGP score-assisted estimators when the threshold $u$ is estimated: rare-exceedances scenario. An asterisk indicates an absolute average bias smaller than $10^{-4}$.}
\label{tab:zagp_sim_rare_exceedances}
\end{table}

\begin{figure}[H]
    \centering
    \includegraphics[width=1\linewidth]{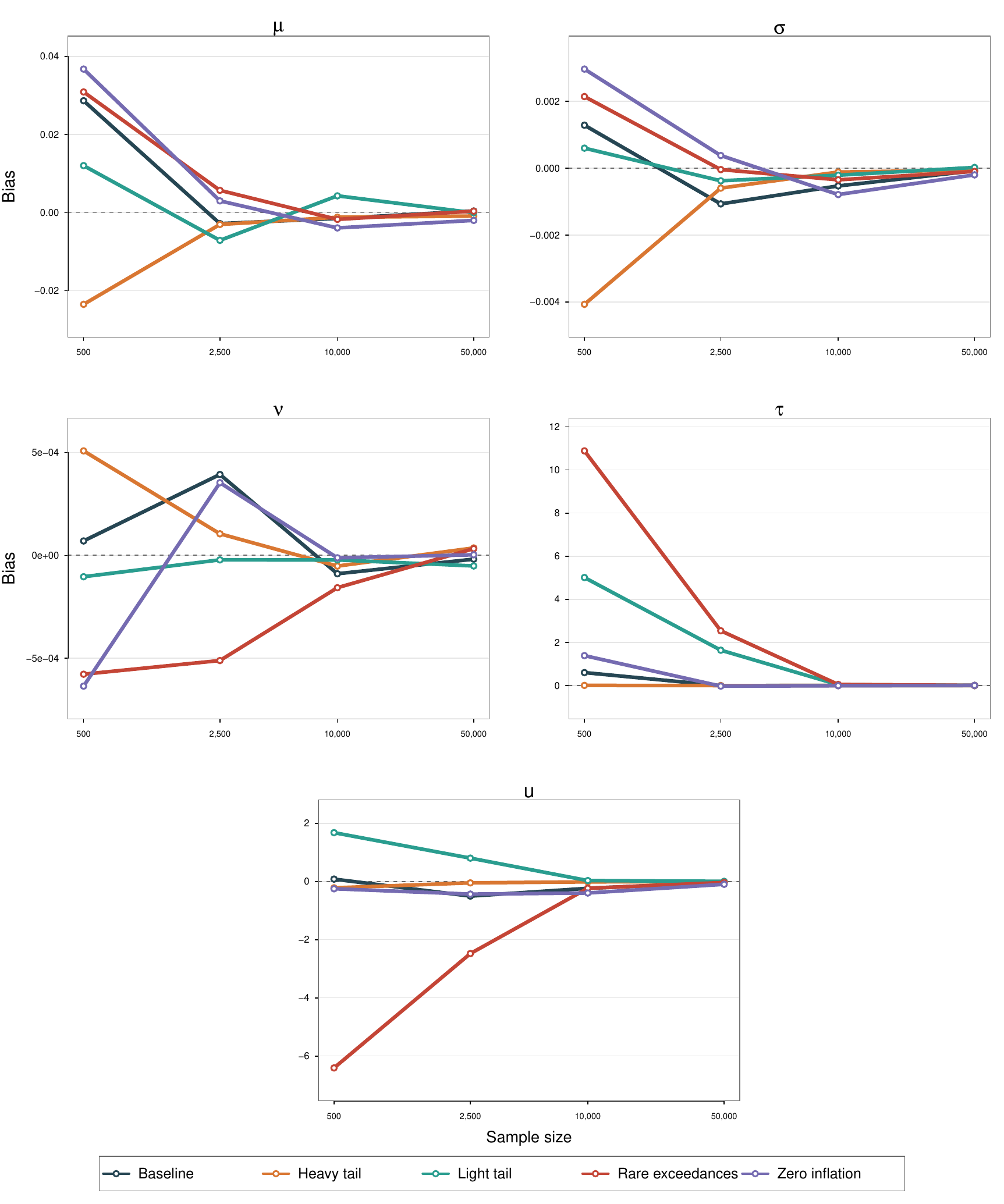}
    \caption{Average bias of the ZAGP parameter estimators for $\mu$, $\sigma$, $\nu$, $\tau$, and $u$ across sample sizes and Monte Carlo scenarios. The dashed horizontal lines indicate zero bias. Estimation of the Pareto shape parameter and splice threshold is particularly sensitive to sample size when threshold exceedances are scarce.}
    \label{fig:bias_by_sample_size}
\end{figure}
The simulation study in this section focuses on parameter recovery under correctly specified ZAGP models, across different degrees of zero inflation, tail heaviness, and threshold exceedance frequency. Further investigations could examine the robustness of the proposed estimation procedure under model misspecification, including departures from the assumed Gamma bulk and Pareto tail.
\section{\texttt{gamlss} Formulation and Implementation}\label{sec:gamlss_zagp}
Generalized Additive Models for Location, Scale and Shape (\texttt{gamlss}), introduced by \citet{Rigby2005}, provides a flexible regression model in which multiple parameters of the response distribution can be modeled as functions of explanatory variables. Unlike conventional generalized linear models, \texttt{gamlss} is not restricted to distributions belonging to the exponential family and allows the location, scale, and shape characteristics of the response distribution to vary with covariates. The implementation in \texttt{R}, 
supports a wide range of continuous, discrete, and mixed distributions through the \texttt{\texttt{gamlss}.dist} package. A comprehensive account of the available distribution families is provided by \citet{Stasinopoulos2019}.

The framework also accommodates user-defined probability distributions, as demonstrated by several extensions developed within \texttt{gamlss} \citep{Ramires2015,Prataviera2021}. This flexibility is particularly useful for zero-adjusted models, in which the probability mass at zero is modeled separately from the distribution of positive observations.


Let $Y_t$ denote the response variable at time $t$ and let $\boldsymbol{x}_t$ denote the vector of explanatory variables. The conditional distribution is specified as 
\begin{equation}
Y_t \mid \boldsymbol{x}_t
\sim
\operatorname{ZAGP}
(\mu_t,\sigma_t,\nu_t,\tau_t;u),
\label{eq:zagp_gamlss}
\end{equation}
where $\mu_t>0$ and $\sigma_t>0$ characterize the Gamma component, $\nu_t\in(0,1)$ represents the probability of zeros in the data, and $\tau_t>0$ controls the Pareto tail. 
In the present implementation, we model
the four distributional parameters
$(\mu_t,\sigma_t,\nu_t,\tau_t)$ within
\texttt{gamlss}, while the splice threshold
$u>0$ is selected separately using the
profile-likelihood procedure described
in Section~\ref{subsec:gamlss_threshold}.
The Pareto threshold $u>0$ is therefore estimated using a profile likelihood technique in Section~\ref{subsec:gamlss_threshold}.
The four distributional parameters are related to explanatory variables through separate link functions:
\begin{align}
g_\mu(\mu_t)
=
\eta_{\mu,t}
=
\boldsymbol{x}_{\mu,t}^{\top}
\boldsymbol{\beta}_\mu,
\quad
g_\sigma(\sigma_t)
=
\eta_{\sigma,t}
=
\boldsymbol{x}_{\sigma,t}^{\top}
\boldsymbol{\beta}_\sigma,
\quad
g_\nu(\nu_t)
=
\eta_{\nu,t}
=
\boldsymbol{x}_{\nu,t}^{\top}
\boldsymbol{\beta}_\nu,
\quad
g_\tau(\tau_t)
=
\eta_{\tau,t}
=
\boldsymbol{x}_{\tau,t}^{\top}
\boldsymbol{\beta}_\tau
\label{eq:zagp_gamlss_predictors}
\end{align}
In this implementation, log 
link
functions are adopted for $\mu_t$, $\sigma_t$, and
$\tau_t$, while a logit link is used for $\nu_t$:
\begin{equation}
\begin{aligned}
g_\mu(\mu_t)=\log(\mu_t),\quad
g_\sigma(\sigma_t)=\log(\sigma_t),\quad
g_\nu(\nu_t)=\log\left(
\frac{\nu_t}{1-\nu_t}
\right),\quad
g_\tau(\tau_t)&=\log(\tau_t)
\end{aligned}
\label{eq:zagp_gamlss_links}
\end{equation}
These link functions ensure that the estimated parameters satisfy their respective constraints. Alternative link functions, such as the inverse and probit links, may also be used. A comprehensive discussion of link functions available within the \texttt{gamlss} model is provided by \citet{Stasinopoulos2019}.

The conditional mean of the ZAGP response
is finite provided $\tau_t>1$. Let
$k_t=\sigma_t^{-2}$ and
$\theta_t=\mu_t\sigma_t^2$. Then,
\begin{equation}
\begin{aligned}
\mathbb{E}(Y_t\mid\mathbf{x}_t)
=(1-\nu_t)\Bigg[
\mu_t F_X(u;k_t+1,\theta_t)
+[1-F_X(u;k_t,\theta_t)]
\frac{\tau_t u}{\tau_t-1}
\Bigg],
\end{aligned}
\label{eq:zagp_conditional_mean}
\end{equation}
where $F_X(\cdot;k,\theta)$ denotes the
Gamma cumulative distribution function
with shape $k$ and scale $\theta$.
For $\tau_t\leq 1$, the conditional
expectation is infinite. Thus, the use
of the conditional mean for point
prediction requires fitted tail-shape
parameters satisfying $\tau_t>1$.

A practical advantage of this formulation is that the zero-adjustment probability, the Gamma parameters, and the Pareto tail shape can be modeled through separate regression equations, allowing explanatory variables to influence different aspects of the conditional response distribution. In particular, the Pareto shape parameter governs the heaviness of the upper tail, while the Gamma parameters and zero-adjustment probability determine the probability of exceeding the splice threshold. This permits a relatively parsimonious representation of both ordinary and extreme positive observations without introducing an additional regression equation for the bulk–tail mixing probability. The resulting model can be estimated using the existing \texttt{gamlss} framework, with the threshold selected externally through profile likelihood.

\subsection{Implementation in \texttt{R}}
\label{sec:gamlss_r_implementation}
The ZAGP distribution is implemented as a user-defined four-parameter family within the \texttt{gamlss} model, following the general structure of the distribution families provided by \texttt{\texttt{gamlss}.dist}. The implementation uses the probability mass-density function defined in~\eqref{eq:zagp_pdf}, with the threshold $u$ supplied as a fixed quantity.

The distributional functions comprise the probability density function \texttt{dZAGP}, cumulative distribution function \texttt{pZAGP}, quantile function \texttt{qZAGP}, and random sample generator \texttt{rZAGP}. 
To incorporate the ZAGP family into the iterative \texttt{RS} algorithm for \texttt{gamlss}, 
we additionally provide the score functions mentioned in Appendix~\ref{app:zagp_mle_gamma} and the expected Hessian Matrix with respect to the four distributional parameters $(\mu,\sigma,\nu,\tau)$. The required derivatives are obtained from the loglikelihood developed in Section~\ref{subsec:mle}. The resulting expressions are used in the \texttt{RS} algorithm to estimate
parameters under the selected link functions. The implementation is publicly available in this \href{https://github.com/Rohan-Chhatre/precip_2.0} {GitHub repository}.
\subsection{Selection of the Pareto Threshold}
\label{subsec:gamlss_threshold}
The Pareto threshold $u$ determines the point beyond which the Gamma component is replaced by the Pareto tail. Although $u$ is fixed during the estimation of the four \texttt{gamlss} distributional parameters, its selection can influence the fitted distribution and the resulting predictions.

We consider a finite set of candidate thresholds defined by high empirical quantiles of the positive precipitation observations in the training sample. The choice of these quantiles depends on the application. In precipitation studies, upper quantiles, particularly the 95th percentile and above, have been widely used to characterize heavy and extreme rainfall events
\citep{MarquardtCollow2016,Schr2016}. 
In our application, the candidate set is defined as
\begin{equation}
\mathcal{U}
=
\left\{
Q_{\mathrm{train}}(p):p\in\mathcal{P}
\right\}
\label{eq:zagp_threshold_candidates}
\end{equation}
where $Q_{\mathrm{train}}(p)$ denotes the empirical $p$-quantile of the positive hourly precipitation observations in the training sample. We consider ten equally spaced quantile levels,
\[
\mathcal{P}
=
\{0.950,0.955,\ldots,0.995\}
\]

We select the threshold using the profile
likelihood approach. For each candidate
$u\in\mathcal{U}$, the ZAGP model is fitted to
the training observations, treating $u$ as fixed
while estimating the \texttt{gamlss} regression
coefficients associated with
$(\mu,\sigma,\nu,\tau)$.
Let
$\boldsymbol{\beta}
=
(\boldsymbol{\beta}_{\mu}^{\top},
 \boldsymbol{\beta}_{\sigma}^{\top},
 \boldsymbol{\beta}_{\nu}^{\top},
 \boldsymbol{\beta}_{\tau}^{\top})^{\top}$
denote the collection of \texttt{gamlss} regression
coefficients, and $\mathcal{T}_{\text{train}}$ be the training observations.
For a fixed threshold $u$, let
$\widehat{\boldsymbol{\beta}}(u)$ denote
their maximum likelihood estimates.
The profile log-likelihood
\citep{pawitan2026} is then given by
\begin{equation}
\begin{aligned}
\ell_p(u)
&=
\max_{\boldsymbol{\beta}}
\sum_{t\in\mathcal{T}_{\mathrm{train}}}
\log f_{\mathrm{ZAGP}}
\left(
Y_t\mid
\mu_t,\sigma_t,\nu_t,\tau_t;u
\right)\\
\ell_p(u)&=
\ell\left(u,\widehat{\boldsymbol{\beta}}(u)\right)
\end{aligned}
\label{eq:zagp_profile_likelihood}
\end{equation}
The optimal threshold is then selected as
\begin{equation}
\widehat{u}
=
\operatorname*{arg\,max}_{u\in\mathcal{U}_{\mathrm{valid}}}
\ell_p(u)
\label{eq:zagp_threshold_selection}
\end{equation}
where $\mathcal{U}_{\mathrm{valid}}$ contains candidate thresholds for which the \texttt{gamlss} estimation converges and at least 30 training observations exceed the threshold.
The log-likelihood is evaluated over the entire training sample, including zero and positive precipitation observations. The selected threshold $\widehat{u}$ is subsequently held fixed when generating out-of-sample predictions. 

\section{Application}\label{sec:app}
Early global products such as the \textit{NCEP–NCAR Reanalysis 1}, introduced by \citet{Kalnay1996}, provided multi-decadal global coverage at a relatively coarse spatial resolution of approximately 278.3 km ($2.5^\circ$). 
A major advancement for the North American applications came with the \textit{North American Regional Reanalysis (NARR)}, developed by \citet{Mesinger2006}, which increased the horizontal resolution to approximately 32 km with 3-hour output. This resulted in substantial improvements in precipitation estimates over the whole of North America relative to earlier global reanalyses, although its representation of rainfall remains dependent on gauge availability, and limitations have been identified for localized and grid-scale precipitation. 
Subsequent
ly, the \textit{CONUS404} regional hydro-climate reanalysis represents a substantial increase in spatial resolution for the contiguous United States. 
Developed by NCAR and the USGS, \textit{CONUS404} dynamically downscales \textit{ERA5} using the Weather Research and Forecasting (WRF) model to a 4-km grid, enabling a finer representation of spatial variability in precipitation than is possible with coarser-resolution reanalyses \citep{Rasmussen2023}.
The development from coarse global products such as NCEP–NCAR through finer products such as \textit{NARR} to high-resolution products such as CONUS404, thus, reflects a progressive improvement in the spatial and temporal representation of precipitation, although these improvements are accompanied by substantially greater computational cost. Despite of these improvements, the greater spatial resolution of the \textit{CONUS404} product can be accompanied by more restricted temporal coverage, with the dataset currently extending only from January 1979 to September 2022, which may limit their direct use for modeling precipitation after September 2022. 
Previous studies demonstrate that, despite the improvements introduced by data assimilation in \textit{NARR}, its precipitation fields can retain systematic errors in magnitude, spatial variability, and the representation of localized events, and a three-hour data frequency \citep{Bukovsky2007, West2007, Hunter2019}. 

Consequently, several studies have considered either post-processing or downscaling to improve the accuracy of \textit{NARR} precipitation. For example, \citet{Ainslie2010} dynamically downscaled \textit{NARR} precipitation and subsequently applied observation-based bias correction, thus obtaining improved agreement with station observations. Similarly, downscaling and station-based correction procedures have been used in hilly regions, where the coarse spatial resolution of \textit{NARR} can lead to substantial biases in precipitation magnitude \citep{Jarosch2010}. 
These studies demonstrate the value of post-processing \textit{NARR}; however, existing approaches have largely relied on  deterministic scaling and spatial interpolation. Such corrections primarily target systematic biases in precipitation magnitude or spatial climatology and do not explicitly model the conditional distribution of precipitation. 

However, in this study, we address this problem by proposing a regression-based readjustment of \textit{NARR}, inspired by the regression-based  adjustment approach by \citet{Pais2023} in the context of wind speeds. Rather than assuming Gaussian errors, however, we account explicitly for the distributional characteristics of hourly precipitation through a zero-adjusted distribution, following the precipitation modeling by \citet{Chhatre2026}. The readjustment is estimated using a Generalized Linear Models for Location, Scale, and Shape (\texttt{gamlss})-based regression over the period in which \textit{NARR} and \textit{CONUS404} overlap, allowing information from the higher-resolution \textit{CONUS404} product to inform the adjustment of \textit{NARR}. The resulting \textit{ZAGP (readjusted NARR)} series is intended to retain the longer temporal availability of \textit{NARR} while improving its ability to represent observed precipitation, particularly its occurrence, magnitude, and extreme values. 

\subsection{Data description and readjustment approach}\label{sec:app_data}
We consider hourly precipitation data for seven weather stations in Connecticut: Groton, Bradley, New Haven, Danbury, Windham, Meriden, and Sikorsky. The analysis uses two precipitation datasets: 
the North American Regional Reanalysis (\textit{NARR}), and the high-resolution \textit{CONUS404} reanalysis. The LCDv2 observations provide a station-level comparison, while CONUS404 serves as the reference response for the statistical readjustment of NARR.

The three datasets are compared on a common hourly time index in UTC. Although NARR provides precipitation information at three-hour resolution and recorded in UTC, the corresponding series is converted on the hourly analysis grid by uniformly allocating across the three hours. For example, if the rainfall at a given station for the period 06:00:00 UTC - 09:00:00 UTC is 9mm, then each of the three hours: 06:00:00 UTC, 07:00:00 UTC, 08:00:00 UTC are assigned 3 mm each.
We restrict model estimation to the period for which both NARR and CONUS404 are available. Figures~\ref{fig:coastal_series}~and~\ref{fig:inland_series} compare the precipitation series for the coastal and inland stations, respectively.

\begin{figure}[H]
\centering

\begin{subfigure}[b]{0.4\textwidth}
\centering
\includegraphics[width=\textwidth]{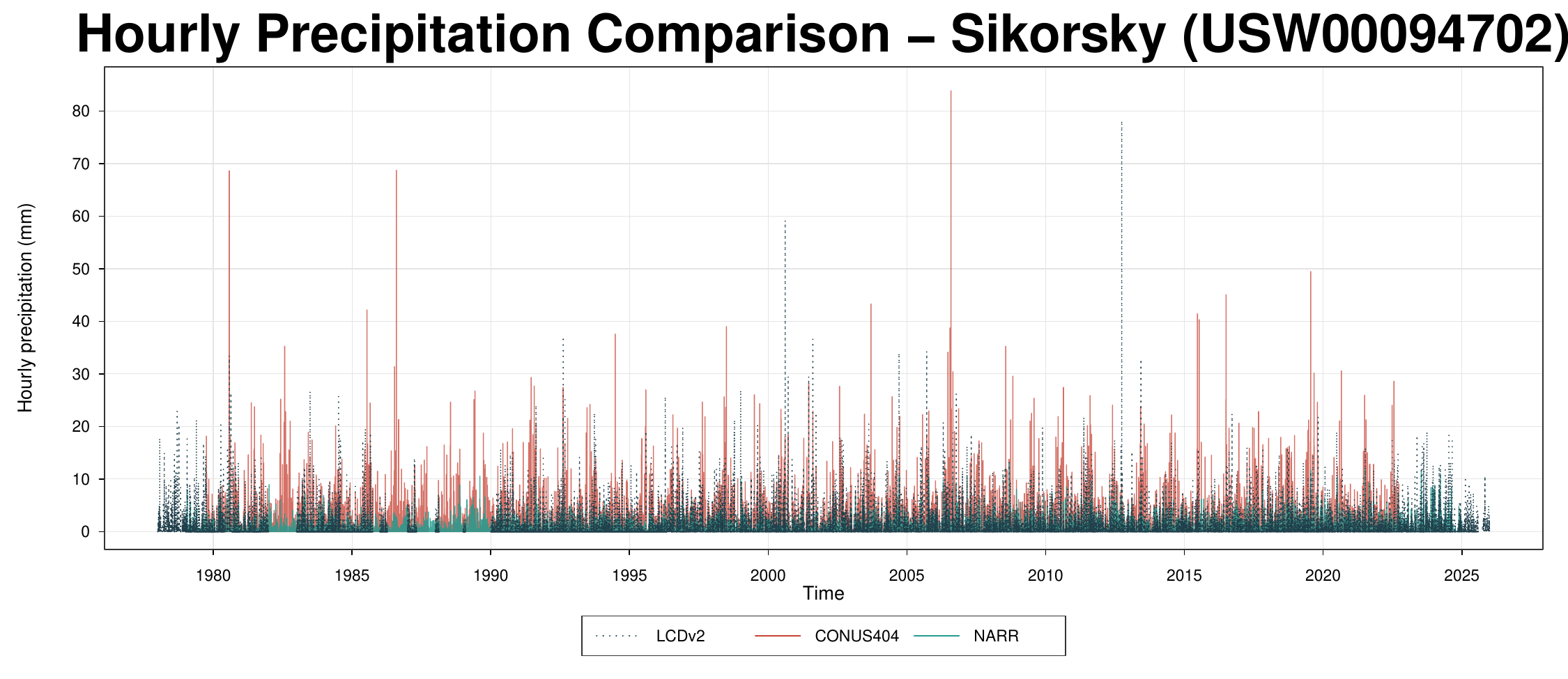}
\caption{Sikorsky}
\end{subfigure}
\hfil
\begin{subfigure}[b]{0.4\textwidth}
\centering
\includegraphics[width=\textwidth]{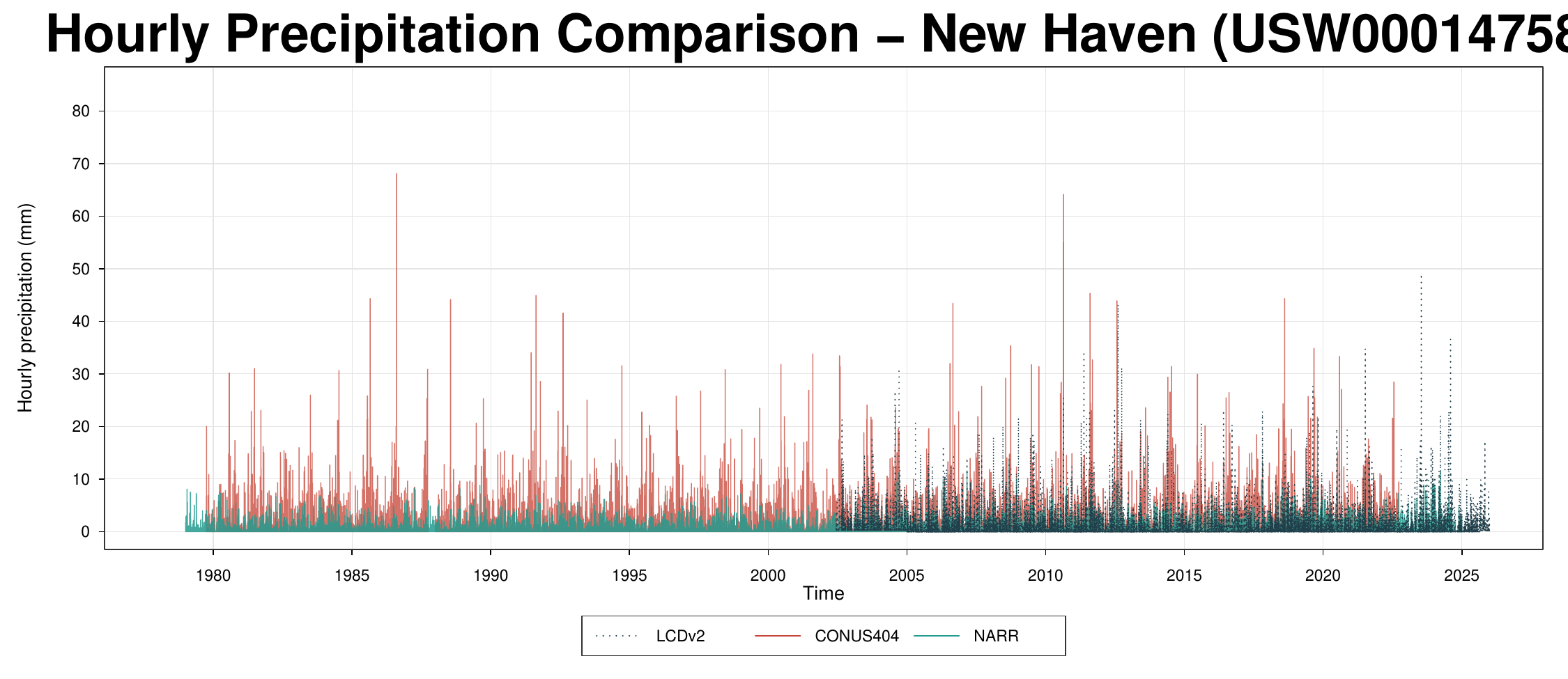}
\caption{New Haven}
\end{subfigure}
\vspace{0.4cm}
\begin{subfigure}[b]{0.4\textwidth}
\centering
\includegraphics[width=\textwidth]{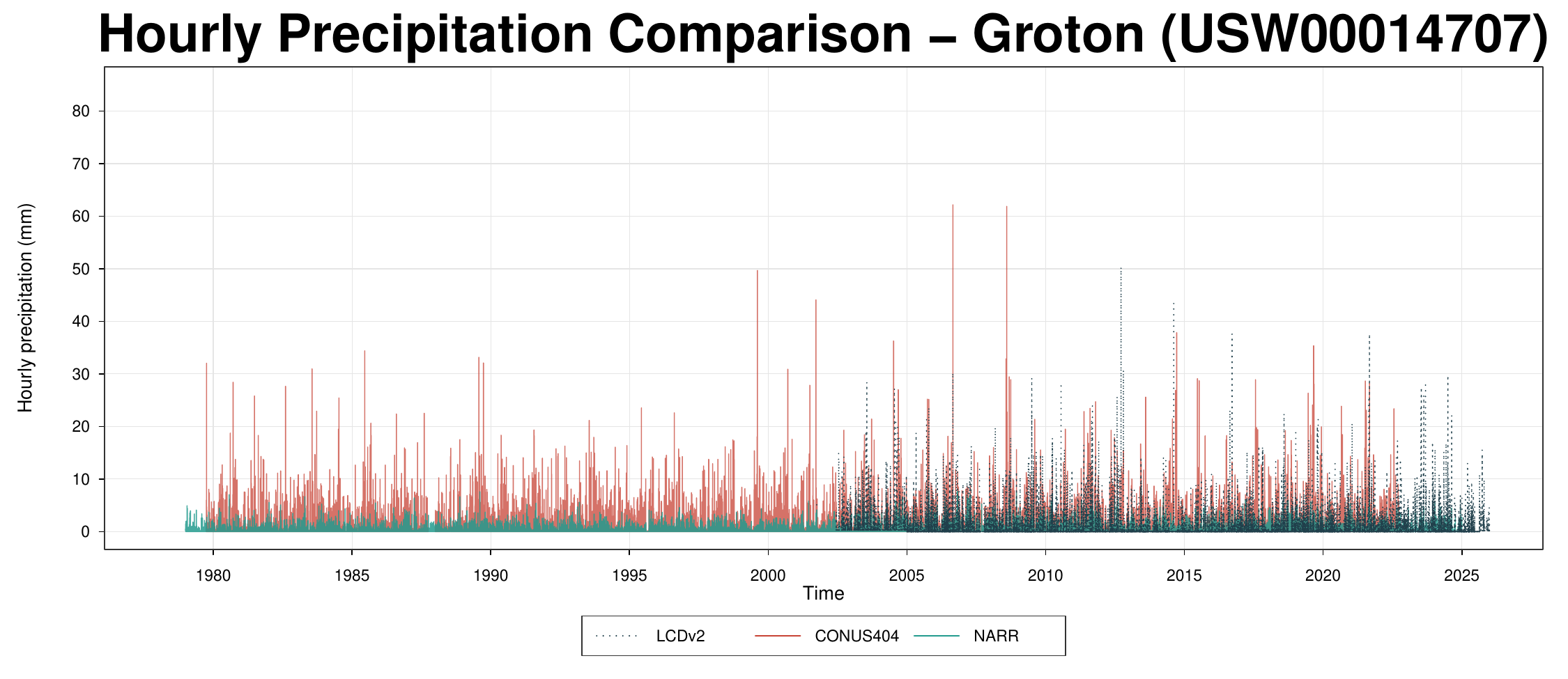}
\caption{Groton}
\end{subfigure}
\caption{The hourly precipitation (mm) recordings for the \textit{LCDv2, NARR, CONUS404} are on the Y-axis, while the X-axis records the time $\mathrm{t}$. These figures correspond to the weather records for the coastal stations in CT from west to east.}
\label{fig:coastal_series}
\end{figure}
\begin{figure}[H]
\centering

\begin{subfigure}[b]{0.4\textwidth}
\centering
\includegraphics[width=\textwidth]{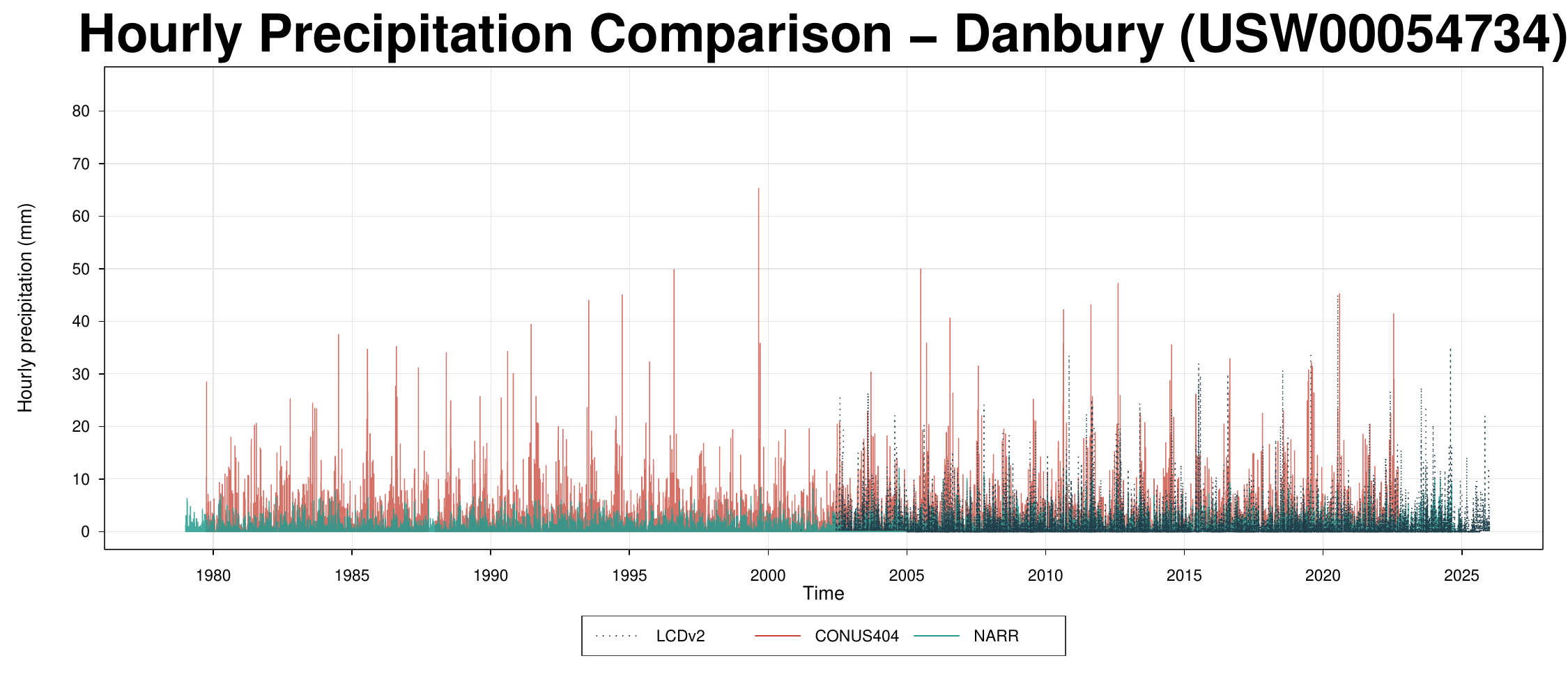}
\caption{Danbury}
\end{subfigure}
\hfil
\begin{subfigure}[b]{0.4\textwidth}
\centering
\includegraphics[width=\textwidth]{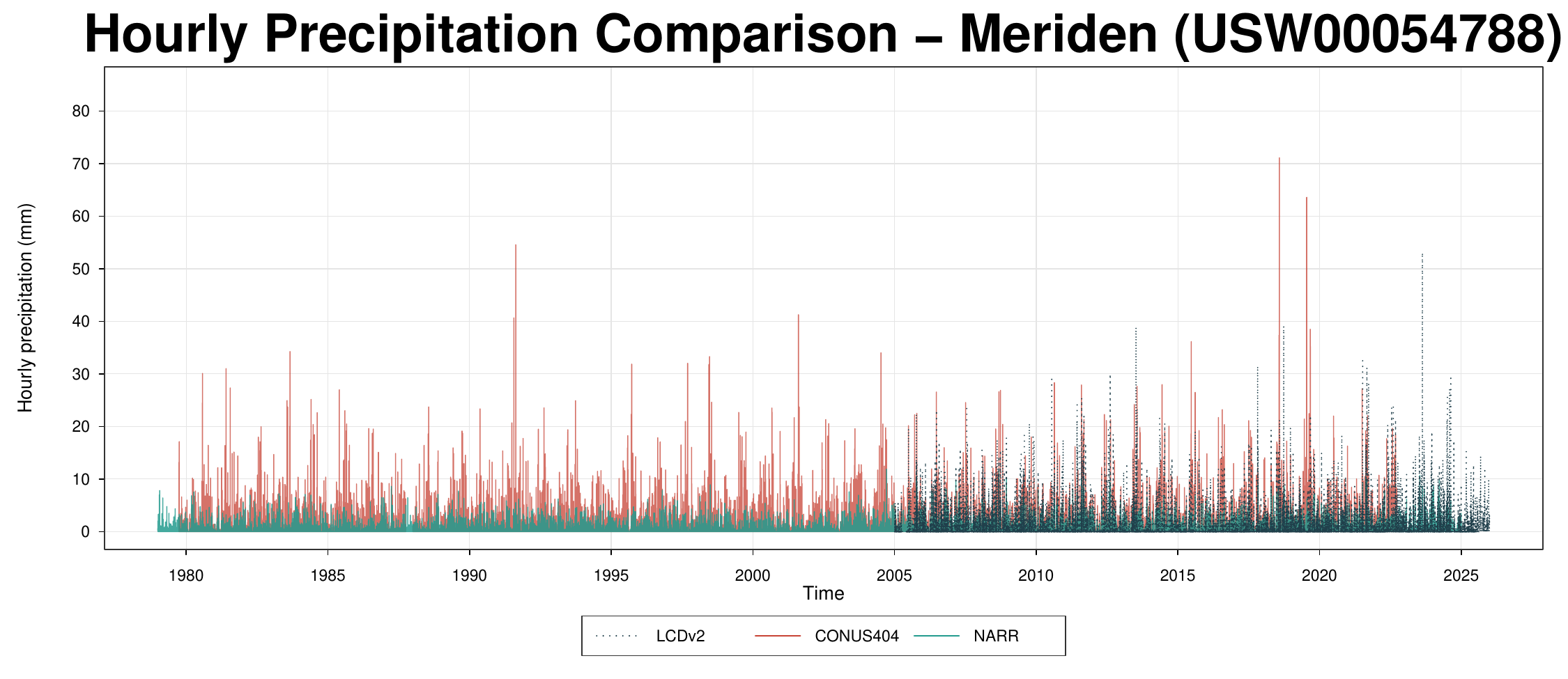}
\caption{Meriden}
\end{subfigure}
\vspace{0.4cm}
\begin{subfigure}[b]{0.4\textwidth}
\centering
\includegraphics[width=\textwidth]{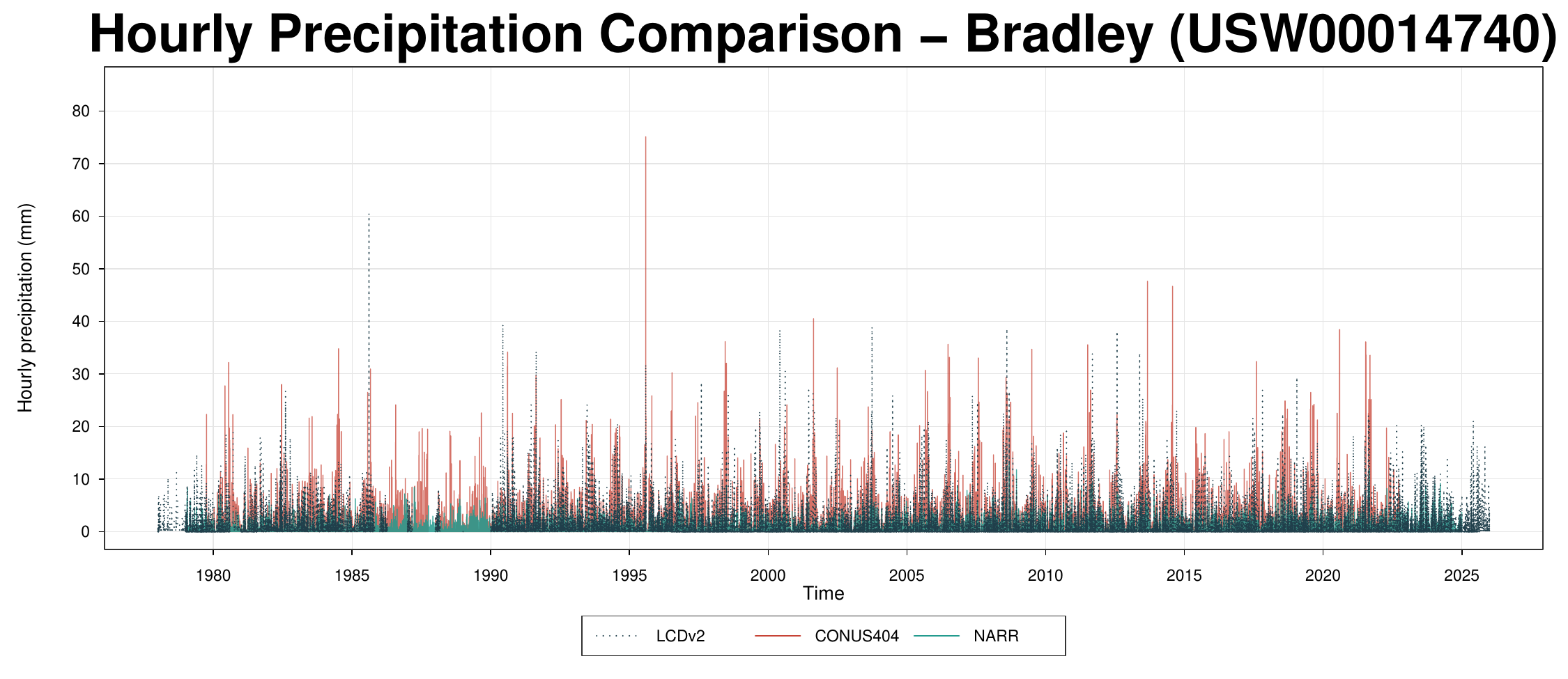}
\caption{Bradley}
\end{subfigure}
\hfil
\begin{subfigure}[b]{0.4\textwidth}
\centering
\includegraphics[width=\textwidth]{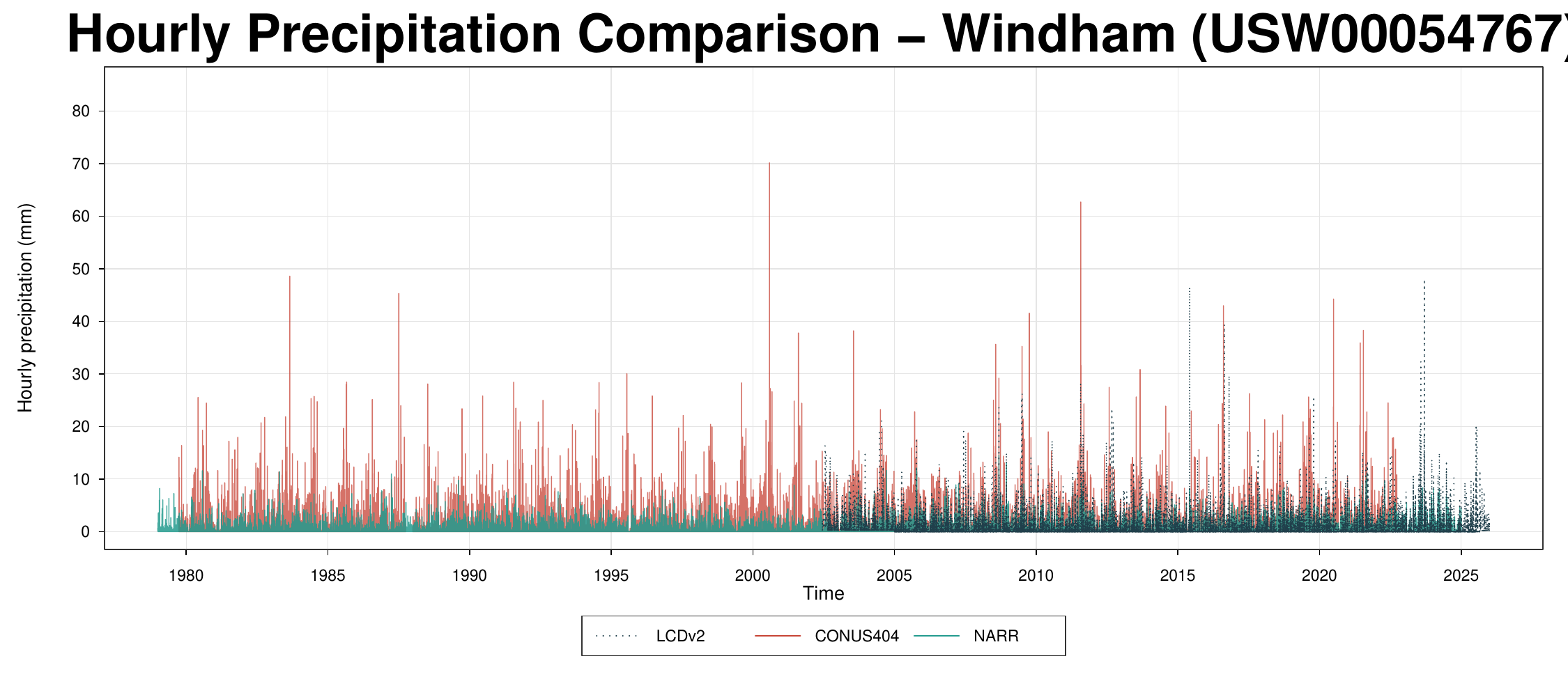}
\caption{Windham}
\end{subfigure}
\caption{The hourly precipitation (mm) recordings for the \textit{LCDv2, NARR, CONUS404} are on the Y-axis, while the X-axis records the time $\mathrm{t}$. These figures correspond to the weather records for the inland stations in CT from west to east.}
\label{fig:inland_series}
\end{figure}
\noindent Following Section~\ref{sec:gamlss_zagp}, we use the ZAGP distribution within the \texttt{gamlss} model to readjust NARR precipitation. Let $Y_t$ denote CONUS404 precipitation and $N_t$ the corresponding NARR precipitation at time $t$. We consider $N_t,N_{t-1},\ldots N_{t-6}$ as predictors, allowing the readjustment to account for temporal differences between the two precipitation series. 
Flexible spline-based distributed-lag
modeling has also been investigated for
environmental applications, including
the framework of \citet{Economou2025}.
The four distributional parameters of ZAGP are
modeled separately.
{\color{black}
\begin{equation}
\begin{aligned}
\eta_{\mu,t}
&=\log(\mu_t)
=\beta_{0,\mu}
+\sum_{k=0}^{6} f_{k,\mu}(N_{t-k}),\\
\eta_{\sigma,t}
&=\log(\sigma_t)
=\beta_{0,\sigma}
+\sum_{k=0}^{6} f_{k,\sigma}(N_{t-k}),\\
\eta_{\nu,t}
&=\operatorname{logit}(\nu_t)
=\beta_{0,\nu}
+\sum_{k=0}^{6} f_{k,\nu}(N_{t-k}),\\
\eta_{\tau,t}
&=\log(\tau_t)
=\beta_{0,\tau}
+\sum_{k=0}^{6} f_{k,\tau}(N_{t-k}).
\end{aligned}
\label{eq:zagp_gamlss_application}
\end{equation}
Here, $N_{t-k}$ denotes the NARR precipitation
at lag $k$, while $f_{k,j}$ denotes the splines with 
lag $k$
for the distributional parameter
$j\in\{\mu,\sigma,\nu,\tau\}$.
}
The fitted conditional expectation of $Y_t$ provides the point estimate of readjusted NARR precipitation, whenever this expectation is finite. The ZAGP model is compared with the conventional ZAGA \texttt{gamlss} model and a
ZAGA model fitted using \texttt{gamboostLSS}. Both alternatives use the same seven 
predictors for their three distributional parameters $(\mu,\sigma,\nu)$. 
Models are estimated using the common-period observations preceding September 22, 2020. The subsequent period, from September 22, 2020, through September 22, 2022, is reserved for out-of-sample evaluation. Recall from Section~\ref{sec:app} that September 22, 2022 is the hard temporal bound for the \textit{CONUS404} dataset. The ZAGP threshold is selected using profile likelihood on the training sample, as described in Section~\ref{subsec:gamlss_threshold}. 
For all seven stations considered in this study, the fitted out-of-sample Pareto shape parameters for the ZAGP \texttt{gamlss} model satisfied $\widehat{\tau}_t>1$, ensuring that the conditional means used for point prediction were finite.

In the following section, we evaluate the out-of-sample performance of the proposed readjustment model using CONUS404 as the reference response. Particular emphasis is placed on prediction accuracy for large observed precipitation amounts and on the trade-off between upper-tail and overall predictive performance.


\subsection{Out-of-Sample Performance}\label{sec:oos}
We follow the modeling procedure described in Section~\ref{sec:gamlss_zagp} to construct the ZAGP \texttt{gamlss} model in the data described in the section above. Next, we present the out of sample performance measures for the competing models for the seven stations.
Table~\ref{tab:oos_lag6_overall} reports the overall
out-of-sample performance across the seven Connecticut stations. The ZAGP readjustment achieves the lowest RMSE at six of the seven stations, with unadjusted NARR performing marginally better at New Haven. Improvements in MAE and MASE are less uniform, while unadjusted NARR achieves the lowest overall sMAPE at every station.
The benefits of ZAGP are more apparent in reducing large prediction errors. 

Tables~\ref{tab:oos_lag6_upper_rmse} and~\ref{tab:oos_lag6_upper_mae} show that ZAGP achieves the lowest RMSE and MAE at every station for thresholds ranging from Q95 to Q99.25. 
Overall, ZAGP achieves the lowest RMSE and MAE in 34 of the 35 comparisons. 
The MASE results in Table~\ref{tab:oos_lag6_upper_mase} show the same pattern. The ZAGP achieves the lowest upper-tail sMAPE values in Table~\ref{tab:oos_lag6_upper_smape} in all 35 comparisons as well.
At Q99, ZAGP reduces RMSE by approximately 9.8\% and MAE by 14.4\% on average across stations relative to unadjusted \textit{NARR}. For instance, at Groton, the Q99 RMSE decreases by almost 2 mm from \textit{NARR} to ZAGP while ZAGA performs the worst at predicting this quantile. 
Similar improvements are observed at both coastal and inland stations. Notably, these improvements are obtained not only over the unadjusted \textit{NARR} series, but also over ZAGA and \texttt{gamboostLSS} models using the same lagged predictors.

Figures~\ref{fig:coastal_quantiles} and
\ref{fig:inland_quantiles} compare the empirical upper-tail
quantiles of CONUS404, unadjusted NARR, and the three
readjustment models. ZAGP generally produces higher upper
quantiles than the Gamma-based alternatives, although its
agreement with CONUS404 varies across stations, highlighting
both the flexibility and limitations of the Pareto component.
The comparison illustrates an important trade-off in zero-adjusted distributional regression. Incorporating a Pareto upper tail improves prediction accuracy for large observed precipitation amounts in the present application, but these improvements do not translate uniformly to overall error measures. In particular, unadjusted NARR achieves lower overall sMAPE across the seven stations, whereas ZAGP generally performs better in the upper-tail RMSE and MAE comparisons. Thus, the benefits of the additional tail component depend on the modeling objective and the relative importance assigned to extreme positive observations. The results support the use of ZAGP when upper-tail accuracy is of primary interest, rather than establishing its universal superiority over simpler alternatives.
\begin{table}[H]
\centering
\tiny
\setlength{\tabcolsep}{3pt}
\noindent\textbf{Panel A: RMSE and MAE}\par\vspace{0.15cm}

\begin{tabular}{|l|rrrr|rrrr|}
\hline
 & \multicolumn{4}{c|}{RMSE} & \multicolumn{4}{c|}{MAE} \\
\cline{2-5}\cline{6-9}
Station & NARR & ZAGA & Boost & ZAGP & NARR & ZAGA & Boost & ZAGP \\
\hline\hline
Groton & 0.824 & 2.191 & 1.006 & \textbf{0.787} & \textbf{0.165} & 0.244 & 0.188 & 0.182 \\
Bradley & 1.003 & 1.767 & 1.320 & \textbf{0.929} & 0.197 & 0.237 & 0.216 & \textbf{0.193} \\
New Haven & \textbf{0.824} & 1.323 & 0.948 & 0.836 & \textbf{0.180} & 0.218 & 0.192 & 0.185 \\
Danbury & 0.914 & 1.667 & 1.267 & \textbf{0.872} & \textbf{0.184} & 0.219 & 0.202 & 0.184 \\
Windham & 0.990 & 2.262 & 1.282 & \textbf{0.912} & 0.198 & 0.263 & 0.219 & \textbf{0.197} \\
Meriden & 0.871 & 1.320 & 1.020 & \textbf{0.799} & 0.189 & 0.222 & 0.204 & \textbf{0.189} \\
Sikorsky & 0.847 & 1.333 & 1.004 & \textbf{0.772} & 0.178 & 0.211 & 0.188 & \textbf{0.173} \\
\hline
\end{tabular}\par\vspace{0.5cm}
\noindent\textbf{Panel B: MASE and sMAPE}\par\vspace{0.15cm}

\begin{tabular}{|l|rrrr|rrrr|}
\hline
 & \multicolumn{4}{c|}{MASE} & \multicolumn{4}{c|}{sMAPE (\%)} \\
\cline{2-5}\cline{6-9}
Station & NARR & ZAGA & Boost & ZAGP & NARR & ZAGA & Boost & ZAGP \\
\hline\hline
Groton & \textbf{1.375} & 2.027 & 1.560 & 1.513 & \textbf{97.164} & 181.362 & 181.944 & 180.319 \\
Bradley & 1.506 & 1.815 & 1.654 & \textbf{1.479} & \textbf{88.258} & 182.090 & 182.459 & 181.246 \\
New Haven & \textbf{1.383} & 1.674 & 1.474 & 1.420 & \textbf{87.516} & 181.623 & 182.103 & 180.771 \\
Danbury & \textbf{1.351} & 1.611 & 1.489 & 1.356 & \textbf{87.198} & 182.485 & 182.954 & 181.838 \\
Windham & 1.521 & 2.018 & 1.679 & \textbf{1.514} & \textbf{93.808} & 182.496 & 182.948 & 181.208 \\
Meriden & 1.442 & 1.689 & 1.551 & \textbf{1.438} & \textbf{87.859} & 182.100 & 182.623 & 181.309 \\
Sikorsky & 1.376 & 1.634 & 1.451 & \textbf{1.340} & \textbf{93.244} & 181.564 & 181.866 & 180.874 \\
\hline
\end{tabular}\par\vspace{0.1cm}
\caption{Overall out-of-sample \textbf{RMSE} and \textbf{MAE} at seven Connecticut stations under the seven-predictor NARR lag-0--6 specification. NARR is the unadjusted series; ZAGA is the ZAGA \texttt{gamlss} model; Boost is the ZAGA gamboostLSS model; and ZAGP \texttt{gamlss} model. 
}
\label{tab:oos_lag6_overall}
\end{table}
\begin{table}[H]
\centering
\tiny
\setlength{\tabcolsep}{3pt}
\noindent\textbf{Panel A: Q95 and Q97.5}\par\vspace{0.15cm}

\begin{tabular}{|l|rrrr|rrrr|}
\hline
& \multicolumn{4}{c|}{\textbf{Q95}} & \multicolumn{4}{c|}{\textbf{Q97.5}} \\
\cline{2-5}\cline{6-9}
Station & NARR & ZAGA & Boost & ZAGP & NARR & ZAGA & Boost & ZAGP \\
\hline\hline
Groton & 5.625 & 15.188 & 6.746 & \textbf{4.715} & 7.744 & 21.107 & 9.227 & \textbf{6.368} \\
Bradley & 6.707 & 12.143 & 9.094 & \textbf{6.158} & 9.148 & 16.054 & 12.177 & \textbf{8.441} \\
New Haven & 5.292 & 8.452 & 6.249 & \textbf{4.707} & 7.214 & 11.350 & 8.481 & \textbf{6.412} \\
Danbury & 6.143 & 10.428 & 8.192 & \textbf{5.635} & 8.416 & 13.950 & 11.090 & \textbf{7.734} \\
Windham & 5.953 & 14.797 & 8.240 & \textbf{5.451} & 7.989 & 19.014 & 10.677 & \textbf{7.347} \\
Meriden & 5.473 & 7.994 & 6.457 & \textbf{4.841} & 7.518 & 8.656 & 7.706 & \textbf{6.597} \\
Sikorsky & 5.593 & 9.320 & 7.068 & \textbf{5.040} & 7.626 & 12.883 & 9.736 & \textbf{6.922} \\
\hline
\end{tabular}\par\vspace{0.5cm}
\noindent\textbf{Panel B: Q99--Q99.5}\par\vspace{0.15cm}

\begin{tabular}{|l|rrrr|rrrr|rrrr|}
\hline
& \multicolumn{4}{c|}{\textbf{Q99}} & \multicolumn{4}{c|}{\textbf{Q99.25}} & \multicolumn{4}{c|}{\textbf{Q99.5}} \\
\cline{2-5}\cline{6-9}\cline{10-13}
Station & NARR & ZAGA & Boost & ZAGP & NARR & ZAGA & Boost & ZAGP & NARR & ZAGA & Boost & ZAGP \\
\hline\hline
Groton & 11.064 & 25.729 & 11.918 & \textbf{9.050} & 12.607 & 24.790 & 12.735 & \textbf{10.413} & 14.926 & 29.856 & 15.185 & \textbf{12.343} \\
Bradley & 13.088 & 15.190 & 13.737 & \textbf{12.197} & 14.567 & 17.038 & 15.347 & \textbf{13.601} & 16.345 & 16.541 & 15.937 & \textbf{15.320} \\
New Haven & 10.333 & 13.463 & 10.955 & \textbf{9.302} & 11.333 & 15.077 & 12.044 & \textbf{10.098} & 12.798 & 16.923 & 13.612 & \textbf{11.463} \\
Danbury & 12.073 & 12.621 & 12.442 & \textbf{11.181} & 12.979 & 12.513 & 12.579 & \textbf{11.972} & 16.392 & 15.727 & 15.940 & \textbf{15.449} \\
Windham & 11.861 & 29.035 & 16.096 & \textbf{11.107} & 12.833 & 31.696 & 17.503 & \textbf{12.053} & 14.960 & 25.865 & 16.959 & \textbf{14.055} \\
Meriden & 10.326 & 10.896 & 10.195 & \textbf{9.144} & 11.342 & 10.261 & 10.516 & \textbf{10.083} & 13.763 & \textbf{12.265} & 12.664 & 12.278 \\
Sikorsky & 10.346 & 16.979 & 13.010 & \textbf{9.502} & 11.320 & 18.779 & 14.399 & \textbf{10.551} & 14.631 & 19.793 & 16.411 & \textbf{13.735} \\
\hline
\end{tabular}\par\vspace{0.1cm}
\caption{Out-of-sample upper-tail \textbf{RMSE} for unadjusted NARR and three lag-0--6 recalibration models (ZAGA \texttt{gamlss}, ZAGA gamboostLSS, and ZAGP \texttt{gamlss}). For each station and quantile, observations are selected using the empirical quantile of positive training-period CONUS404 precipitation. 
Boldface indicates the minimum unrounded value for each station and threshold. Lower values are better.}
\label{tab:oos_lag6_upper_rmse}
\end{table}


\begin{table}[H]
\centering
\tiny
\setlength{\tabcolsep}{3pt}
\noindent\textbf{Panel A: Q95 and Q97.5}\par\vspace{0.15cm}

\begin{tabular}{|l|rrrr|rrrr|}
\hline
& \multicolumn{4}{c|}{\textbf{Q95}} & \multicolumn{4}{c|}{\textbf{Q97.5}} \\
\cline{2-5}\cline{6-9}
Station & NARR & ZAGA & Boost & ZAGP & NARR & ZAGA & Boost & ZAGP \\
\hline\hline
Groton & 3.932 & 6.223 & 4.257 & \textbf{3.202} & 6.013 & 9.739 & 6.555 & \textbf{4.733} \\
Bradley & 4.490 & 5.659 & 5.124 & \textbf{3.840} & 6.908 & 8.560 & 7.763 & \textbf{5.944} \\
New Haven & 3.977 & 5.044 & 4.395 & \textbf{3.373} & 6.020 & 7.495 & 6.566 & \textbf{5.002} \\
Danbury & 4.280 & 5.030 & 4.672 & \textbf{3.658} & 6.547 & 7.370 & 6.967 & \textbf{5.450} \\
Windham & 3.979 & 5.955 & 4.645 & \textbf{3.390} & 5.915 & 8.543 & 6.710 & \textbf{4.996} \\
Meriden & 4.067 & 4.726 & 4.418 & \textbf{3.466} & 6.272 & 6.414 & 6.220 & \textbf{5.128} \\
Sikorsky & 4.073 & 5.319 & 4.633 & \textbf{3.346} & 6.236 & 8.373 & 7.165 & \textbf{5.182} \\
\hline
\end{tabular}\par\vspace{0.5cm}
\noindent\textbf{Panel B: Q99--Q99.5}\par\vspace{0.15cm}

\begin{tabular}{|l|rrrr|rrrr|rrrr|}
\hline
& \multicolumn{4}{c|}{\textbf{Q99}} & \multicolumn{4}{c|}{\textbf{Q99.25}} & \multicolumn{4}{c|}{\textbf{Q99.5}} \\
\cline{2-5}\cline{6-9}\cline{10-13}
Station & NARR & ZAGA & Boost & ZAGP & NARR & ZAGA & Boost & ZAGP & NARR & ZAGA & Boost & ZAGP \\
\hline\hline
Groton & 9.278 & 12.970 & 9.300 & \textbf{7.261} & 10.926 & 13.782 & 10.541 & \textbf{8.796} & 13.535 & 16.929 & 13.214 & \textbf{11.038} \\
Bradley & 11.002 & 11.165 & 10.886 & \textbf{9.864} & 12.681 & 13.101 & 12.633 & \textbf{11.411} & 14.644 & 13.972 & 13.880 & \textbf{13.342} \\
New Haven & 9.376 & 10.573 & 9.591 & \textbf{8.077} & 10.360 & 11.919 & 10.560 & \textbf{8.677} & 11.966 & 13.957 & 12.329 & \textbf{10.117} \\
Danbury & 10.508 & 9.929 & 9.987 & \textbf{8.926} & 11.411 & 10.327 & 10.484 & \textbf{9.732} & 15.060 & 13.868 & 14.091 & \textbf{13.626} \\
Windham & 9.749 & 15.633 & 11.617 & \textbf{8.742} & 10.784 & 17.367 & 12.888 & \textbf{9.806} & 13.086 & 16.859 & 13.688 & \textbf{11.809} \\
Meriden & 9.276 & 9.049 & 8.932 & \textbf{7.837} & 10.432 & 9.143 & 9.473 & \textbf{8.919} & 13.014 & \textbf{11.081} & 11.643 & 11.250 \\
Sikorsky & 9.029 & 12.186 & 10.373 & \textbf{7.745} & 9.871 & 13.676 & 11.656 & \textbf{8.813} & 13.169 & 16.068 & 14.243 & \textbf{11.849} \\
\hline
\end{tabular}\par\vspace{0.1cm}
\caption{Out-of-sample upper-tail \textbf{MAE} for unadjusted NARR and three lag-0--6 recalibration models (ZAGA \texttt{gamlss}, ZAGA gamboostLSS, and ZAGP \texttt{gamlss}). For each station and quantile, observations are selected using the empirical quantile of positive training-period CONUS404 precipitation. 
Boldface indicates the minimum unrounded value for each station and threshold. Lower values are better.}
\label{tab:oos_lag6_upper_mae}
\end{table}


\begin{table}[H]
\centering
\tiny
\setlength{\tabcolsep}{3pt}
\noindent\textbf{Panel A: Q95 and Q97.5}\par\vspace{0.15cm}

\begin{tabular}{|l|rrrr|rrrr|}
\hline
& \multicolumn{4}{c|}{\textbf{Q95}} & \multicolumn{4}{c|}{\textbf{Q97.5}} \\
\cline{2-5}\cline{6-9}
Station & NARR & ZAGA & Boost & ZAGP & NARR & ZAGA & Boost & ZAGP \\
\hline\hline
Groton & 32.672 & 51.715 & 35.379 & \textbf{26.605} & 49.967 & 80.932 & 54.468 & \textbf{39.332} \\
Bradley & 34.381 & 43.329 & 39.232 & \textbf{29.405} & 52.896 & 65.547 & 59.443 & \textbf{45.514} \\
New Haven & 30.486 & 38.671 & 33.695 & \textbf{25.856} & 46.154 & 57.459 & 50.338 & \textbf{38.345} \\
Danbury & 31.478 & 36.994 & 34.364 & \textbf{26.900} & 48.149 & 54.201 & 51.236 & \textbf{40.086} \\
Windham & 30.513 & 45.667 & 35.616 & \textbf{25.995} & 45.355 & 65.512 & 51.451 & \textbf{38.313} \\
Meriden & 30.944 & 35.959 & 33.619 & \textbf{26.375} & 47.724 & 48.805 & 47.329 & \textbf{39.021} \\
Sikorsky & 31.496 & 41.135 & 35.825 & \textbf{25.877} & 48.221 & 64.754 & 55.405 & \textbf{40.074} \\
\hline
\end{tabular}\par\vspace{0.5cm}
\noindent\textbf{Panel B: Q99--Q99.5}\par\vspace{0.15cm}

\begin{tabular}{|l|rrrr|rrrr|rrrr|}
\hline
& \multicolumn{4}{c|}{\textbf{Q99}} & \multicolumn{4}{c|}{\textbf{Q99.25}} & \multicolumn{4}{c|}{\textbf{Q99.5}} \\
\cline{2-5}\cline{6-9}\cline{10-13}
Station & NARR & ZAGA & Boost & ZAGP & NARR & ZAGA & Boost & ZAGP & NARR & ZAGA & Boost & ZAGP \\
\hline\hline
Groton & 77.101 & 107.778 & 77.282 & \textbf{60.335} & 90.794 & 114.525 & 87.595 & \textbf{73.095} & 112.471 & 140.677 & 109.808 & \textbf{91.723} \\
Bradley & 84.242 & 85.488 & 83.351 & \textbf{75.528} & 97.099 & 100.316 & 96.728 & \textbf{87.371} & 112.130 & 106.985 & 106.275 & \textbf{102.157} \\
New Haven & 71.881 & 81.058 & 73.526 & \textbf{61.923} & 79.425 & 91.374 & 80.959 & \textbf{66.524} & 91.741 & 107.002 & 94.523 & \textbf{77.565} \\
Danbury & 77.283 & 73.022 & 73.448 & \textbf{65.645} & 83.920 & 75.948 & 77.101 & \textbf{71.574} & 110.756 & 101.996 & 103.633 & \textbf{100.211} \\
Windham & 74.754 & 119.875 & 89.083 & \textbf{67.035} & 82.696 & 133.171 & 98.831 & \textbf{75.197} & 100.345 & 129.282 & 104.964 & \textbf{90.557} \\
Meriden & 70.584 & 68.854 & 67.966 & \textbf{59.629} & 79.379 & 69.570 & 72.085 & \textbf{67.865} & 99.028 & \textbf{84.320} & 88.593 & 85.604 \\
Sikorsky & 69.820 & 94.238 & 80.216 & \textbf{59.891} & 76.332 & 105.756 & 90.140 & \textbf{68.151} & 101.841 & 124.257 & 110.146 & \textbf{91.633} \\
\hline
\end{tabular}\par\vspace{0.1cm}
\caption{Out-of-sample upper-tail \textbf{MASE} for unadjusted NARR and three lag-0--6 recalibration models (ZAGA \texttt{gamlss}, ZAGA gamboostLSS, and ZAGP \texttt{gamlss}). For each station and quantile, observations are selected using the empirical quantile of positive training-period CONUS404 precipitation. 
Boldface indicates the minimum unrounded value for each station and threshold. Lower values are better.}
\label{tab:oos_lag6_upper_mase}
\end{table}


\begin{table}[H]
\centering
\tiny
\setlength{\tabcolsep}{3pt}
\noindent\textbf{Panel A: Q95 and Q97.5}\par\vspace{0.15cm}

\begin{tabular}{|l|rrrr|rrrr|}
\hline
& \multicolumn{4}{c|}{\textbf{Q95}} & \multicolumn{4}{c|}{\textbf{Q97.5}} \\
\cline{2-5}\cline{6-9}
Station & NARR & ZAGA & Boost & ZAGP & NARR & ZAGA & Boost & ZAGP \\
\hline\hline
Groton & 137.536 & 116.409 & 118.562 & \textbf{96.391} & 151.278 & 130.235 & 133.246 & \textbf{107.922} \\
Bradley & 130.452 & 116.709 & 122.231 & \textbf{101.621} & 148.681 & 132.444 & 137.315 & \textbf{118.391} \\
New Haven & 128.798 & 117.907 & 124.185 & \textbf{98.964} & 146.401 & 129.971 & 135.589 & \textbf{110.887} \\
Danbury & 128.809 & 114.730 & 120.732 & \textbf{100.316} & 143.955 & 122.015 & 127.874 & \textbf{108.006} \\
Windham & 130.870 & 119.460 & 124.957 & \textbf{99.864} & 141.547 & 127.845 & 133.126 & \textbf{108.977} \\
Meriden & 128.928 & 118.856 & 125.291 & \textbf{103.244} & 148.883 & 127.584 & 134.125 & \textbf{112.251} \\
Sikorsky & 131.197 & 116.464 & 122.666 & \textbf{96.530} & 152.509 & 135.061 & 138.423 & \textbf{115.036} \\
\hline
\end{tabular}\par\vspace{0.5cm}
\noindent\textbf{Panel B: Q99--Q99.5}\par\vspace{0.15cm}

\begin{tabular}{|l|rrrr|rrrr|rrrr|}
\hline
& \multicolumn{4}{c|}{\textbf{Q99}} & \multicolumn{4}{c|}{\textbf{Q99.25}} & \multicolumn{4}{c|}{\textbf{Q99.5}} \\
\cline{2-5}\cline{6-9}\cline{10-13}
Station & NARR & ZAGA & Boost & ZAGP & NARR & ZAGA & Boost & ZAGP & NARR & ZAGA & Boost & ZAGP \\
\hline\hline
Groton & 164.337 & 131.368 & 136.416 & \textbf{115.210} & 169.728 & 138.890 & 143.194 & \textbf{127.472} & 180.726 & 148.142 & 155.425 & \textbf{140.020} \\
Bradley & 164.936 & 141.711 & 147.555 & \textbf{136.873} & 173.138 & 149.346 & 154.072 & \textbf{143.835} & 179.840 & 153.627 & 159.127 & \textbf{151.903} \\
New Haven & 165.857 & 145.926 & 150.695 & \textbf{134.091} & 165.468 & 137.525 & 141.765 & \textbf{124.864} & 174.907 & 146.974 & 150.293 & \textbf{132.616} \\
Danbury & 168.339 & 134.771 & 140.141 & \textbf{125.013} & 168.722 & 138.197 & 143.865 & \textbf{129.251} & 179.180 & 155.281 & 159.939 & \textbf{148.970} \\
Windham & 154.043 & 145.300 & 146.334 & \textbf{129.672} & 158.749 & 148.395 & 150.304 & \textbf{137.074} & 166.361 & 148.865 & 149.187 & \textbf{141.373} \\
Meriden & 164.032 & 137.989 & 144.211 & \textbf{126.972} & 173.152 & 142.370 & 149.859 & \textbf{136.103} & 179.738 & 144.084 & 152.881 & \textbf{140.855} \\
Sikorsky & 162.563 & 143.148 & 144.038 & \textbf{127.350} & 161.000 & 146.935 & 147.988 & \textbf{133.892} & 171.178 & 151.241 & 152.106 & \textbf{141.521} \\
\hline
\end{tabular}\par\vspace{0.1cm}
\caption{Out-of-sample upper-tail \textbf{sMAPE} (\%) for unadjusted NARR and three lag-0--6 recalibration models (ZAGA \texttt{gamlss}, ZAGA gamboostLSS [Boost], and ZAGP \texttt{gamlss}). For each station and quantile, observations are selected using the empirical quantile of positive training-period CONUS404 precipitation. 
Boldface indicates the minimum unrounded value for each station and threshold. Lower values are better.}
\label{tab:oos_lag6_upper_smape}
\end{table}



To assess the fitted conditional distributions, we examine the out-of-sample randomized quantile residuals for ZAGA, \texttt{gamboostLSS}, and ZAGP. Under a correctly specified conditional distribution, these residuals should follow a standard normal distribution. Figures~ \ref{fig:oos_qres_coastal} and \ref{fig:oos_qres_inland} present the corresponding
normal QQ plots for the coastal and inland
Connecticut stations.
The differences in the three models become apparent towards the upper tail. The ZAGA and \texttt{gamboostLSS} residuals show pronounced upward departures from the normal reference, indicating that the fitted Gamma-based distributions do not adequately account for the largest positive precipitation observations.
In contrast, the upper quantiles of the ZAGP residuals remain considerably closer to the theoretical normal reference across the seven stations. This improvement is particularly visible at Groton, Bradley, Windham, and Sikorsky, where the two Gamma-based models exhibit substantial departures in the extreme right tail. 

The residual diagnostics therefore complement the out-of-sample prediction results. While the lower RMSE and MAE establish improvements in the estimated magnitude of heavy precipitation, the QQ plots provides additional evidence that ZAGP better represents the conditional upper-tail distribution. The agreement between these findings supports the use of the Gamma-Pareto specification for precipitation readjustment.
\begin{figure}[H]
\centering
\begin{subfigure}[b]{0.4\textwidth}
\centering
\includegraphics[width=\textwidth]{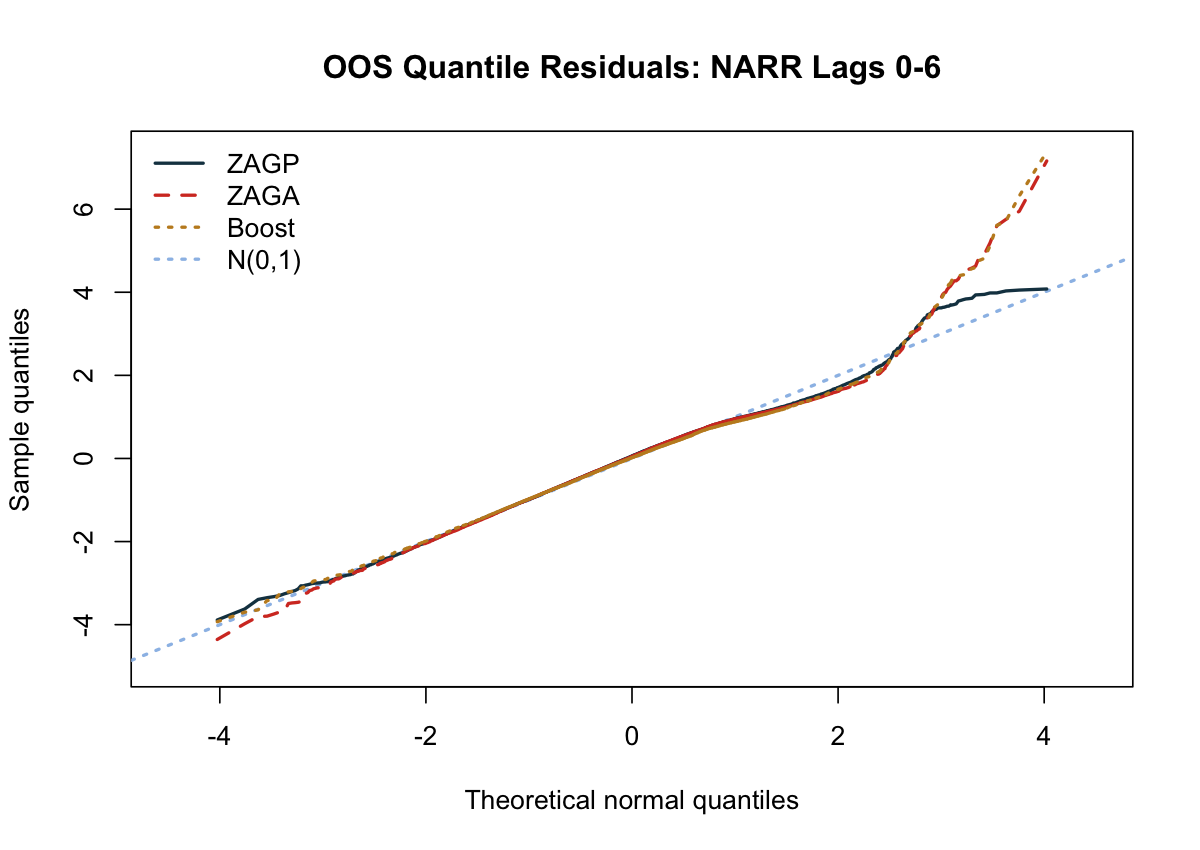}
\caption{Sikorsky}
\end{subfigure}
\hfil
\begin{subfigure}[b]{0.4\textwidth}
\centering
\includegraphics[width=\textwidth]{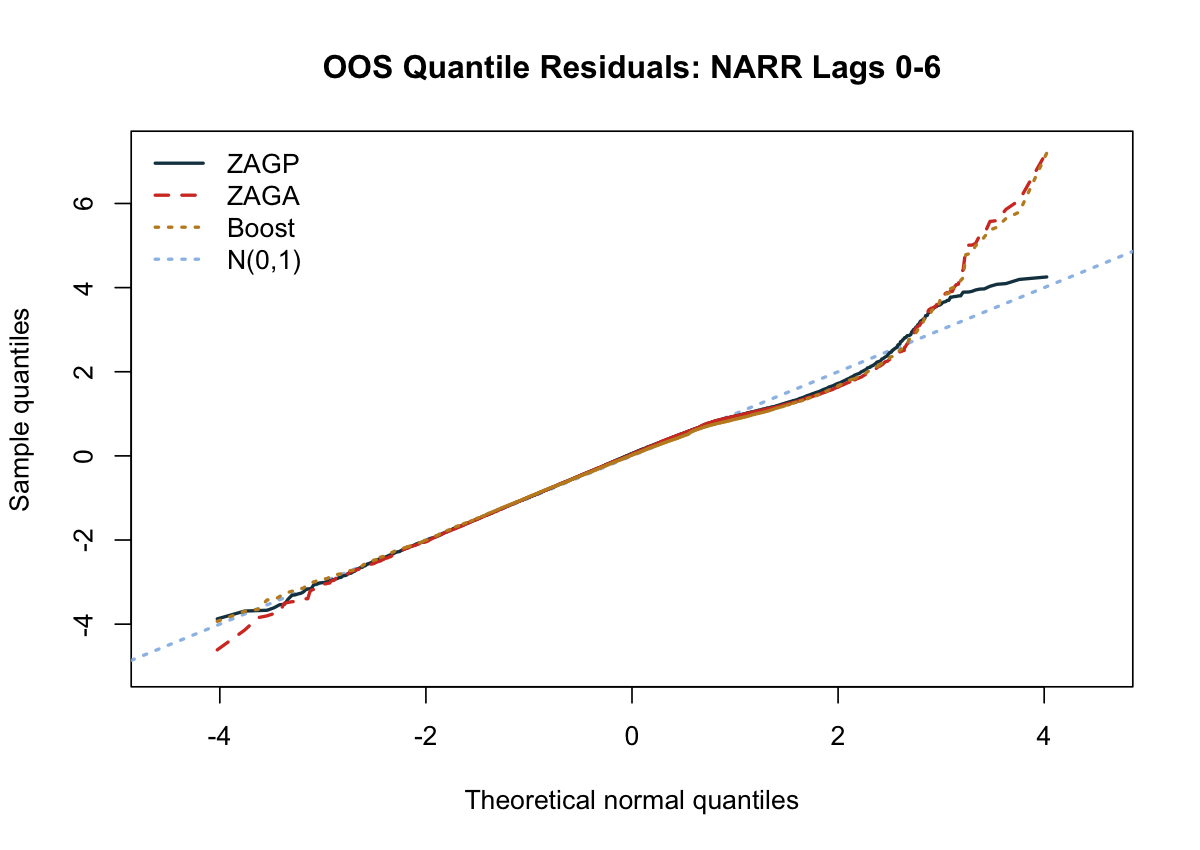}
\caption{New Haven}
\end{subfigure}
\vspace{0.4cm}
\begin{subfigure}[b]{0.4\textwidth}
\centering
\includegraphics[width=\textwidth]{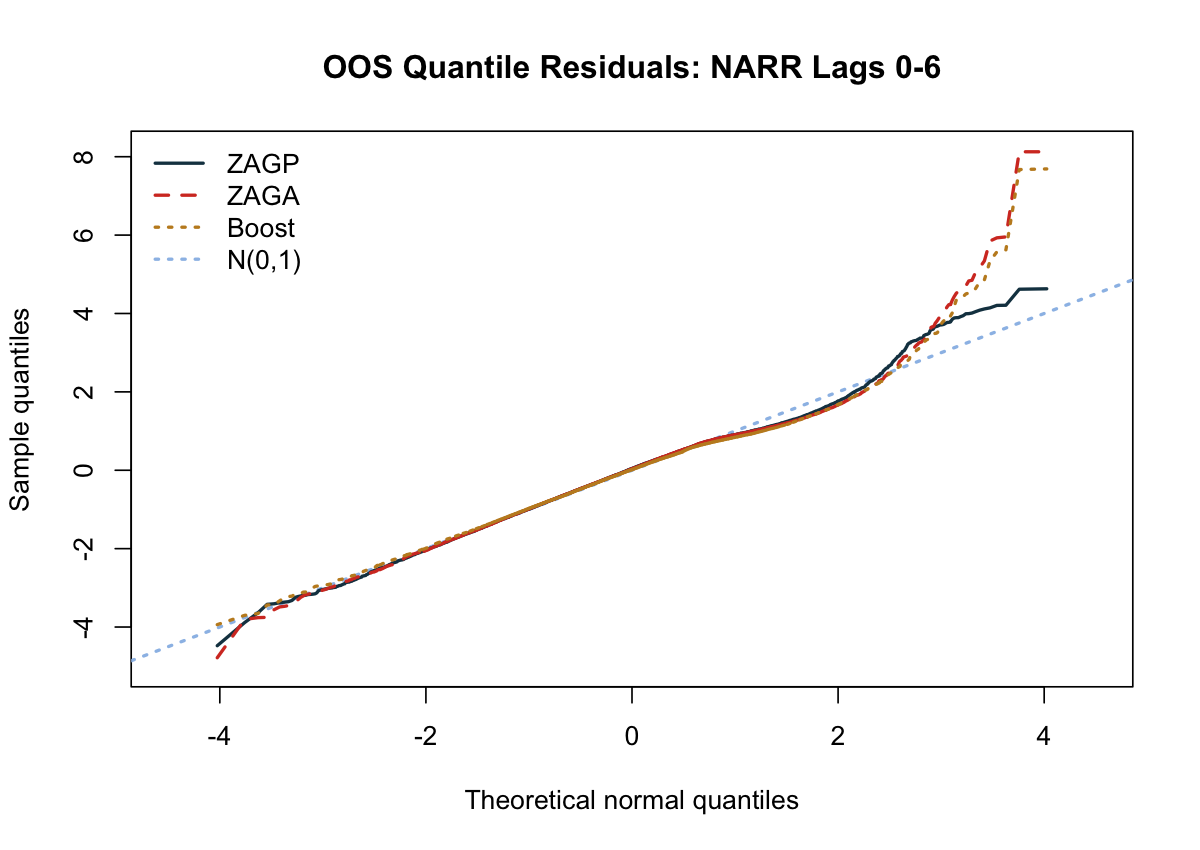}
\caption{Groton}
\end{subfigure}

\caption{Normal QQ plots of out-of-sample randomized quantile residuals for ZAGA \texttt{gamlss}, ZAGA \texttt{gamboostLSS}, and ZAGP \texttt{gamlss} at the \textit{coastal} Connecticut stations. The dotted reference line represents the standard normal distribution. ZAGP exhibits smaller departures from the reference in the extreme upper tail than the Gamma-only models.}
\label{fig:oos_qres_coastal}
\end{figure}

\begin{figure}[H]
\centering

\begin{subfigure}[b]{0.4\textwidth}
\centering
\includegraphics[width=\textwidth]{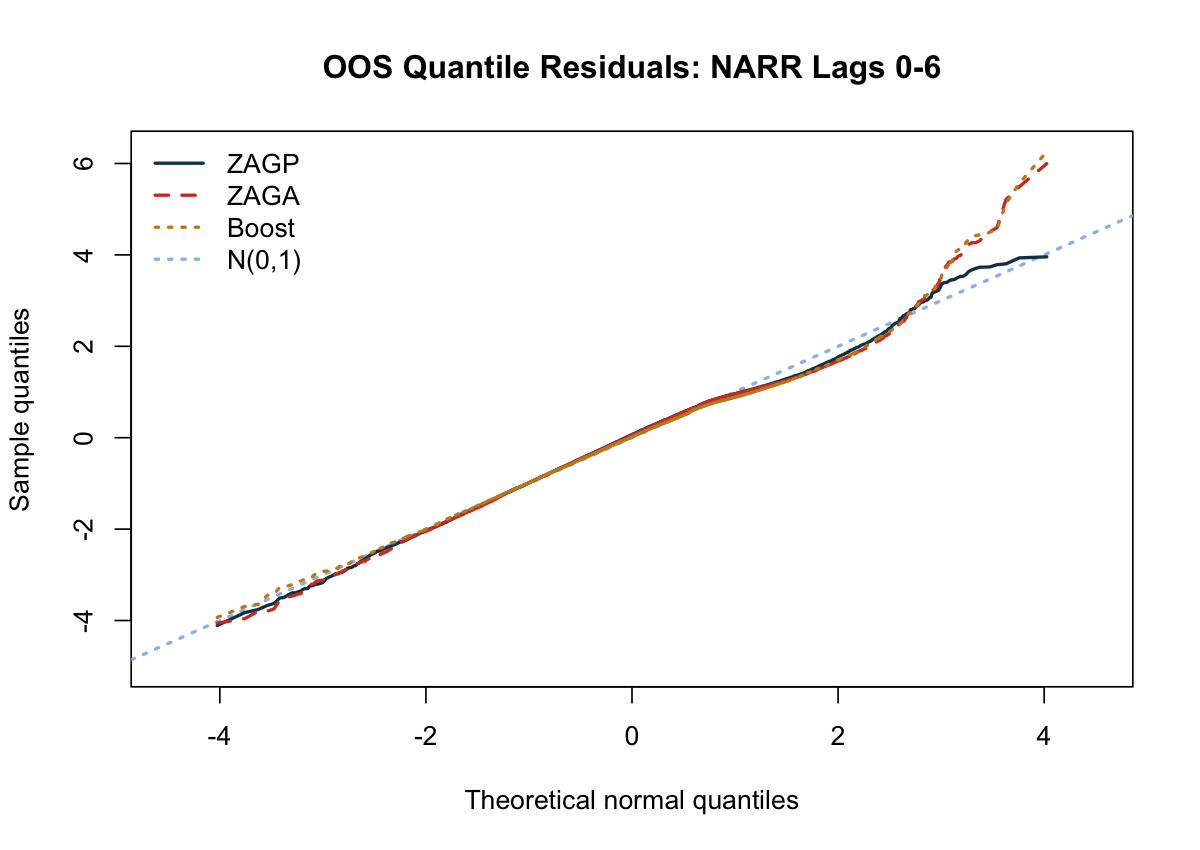}
\caption{Danbury}
\end{subfigure}
\hfil
\begin{subfigure}[b]{0.4\textwidth}
\centering
\includegraphics[width=\textwidth]{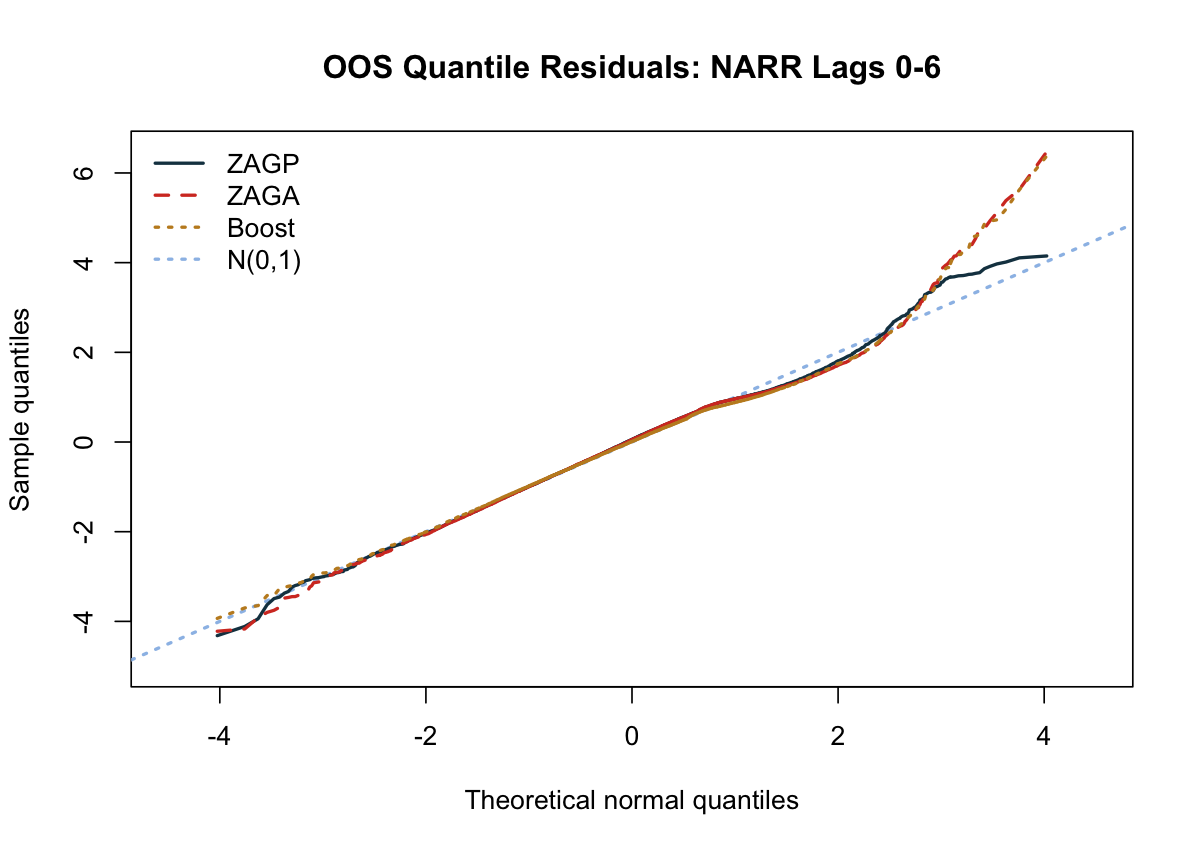}
\caption{Meriden}
\end{subfigure}
\vspace{0.4cm}
\begin{subfigure}[b]{0.4\textwidth}
\centering
\includegraphics[width=\textwidth]{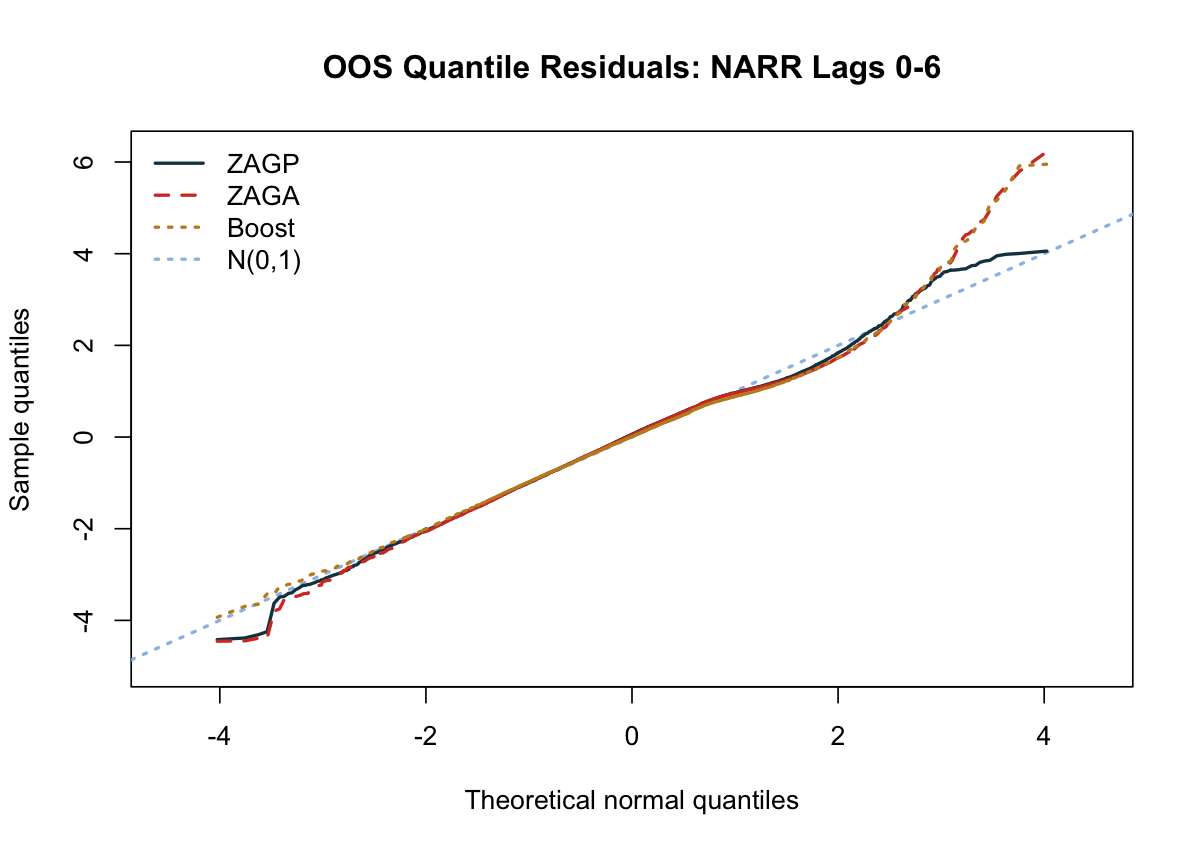}
\caption{Bradley}
\end{subfigure}
\hfil
\begin{subfigure}[b]{0.4\textwidth}
\centering
\includegraphics[width=\textwidth]{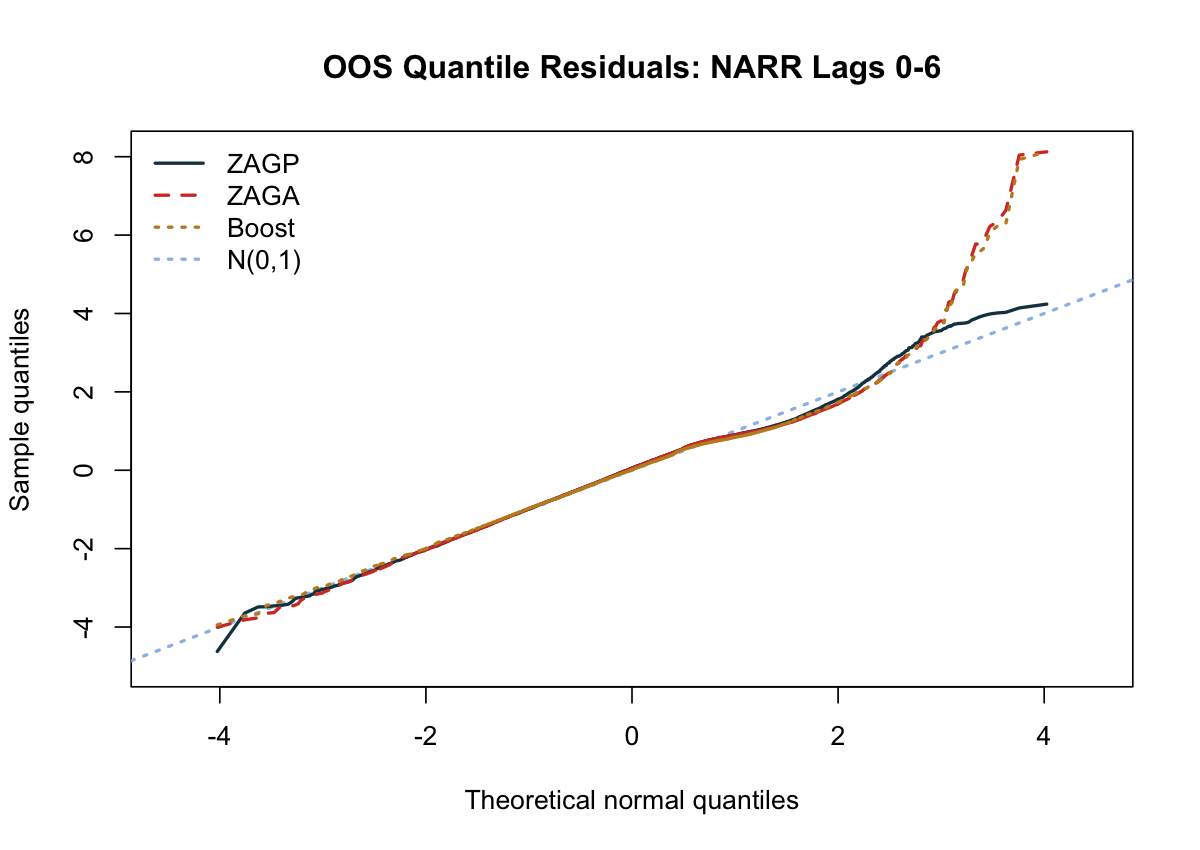}
\caption{Windham}
\end{subfigure}

\caption{Normal QQ plots of out-of-sample randomized quantile residuals for ZAGA \texttt{gamlss}, ZAGA \texttt{gamboostLSS}, and ZAGP \texttt{gamlss} at the \textit{inland} Connecticut stations. The dotted reference line represents the standard normal distribution. ZAGP exhibits smaller departures from the reference in the extreme upper tail than the ZAGA models.}
\label{fig:oos_qres_inland}
\end{figure}
\begin{figure}[H]
\centering

\begin{subfigure}[b]{0.4\textwidth}
\centering
\includegraphics[width=\textwidth]{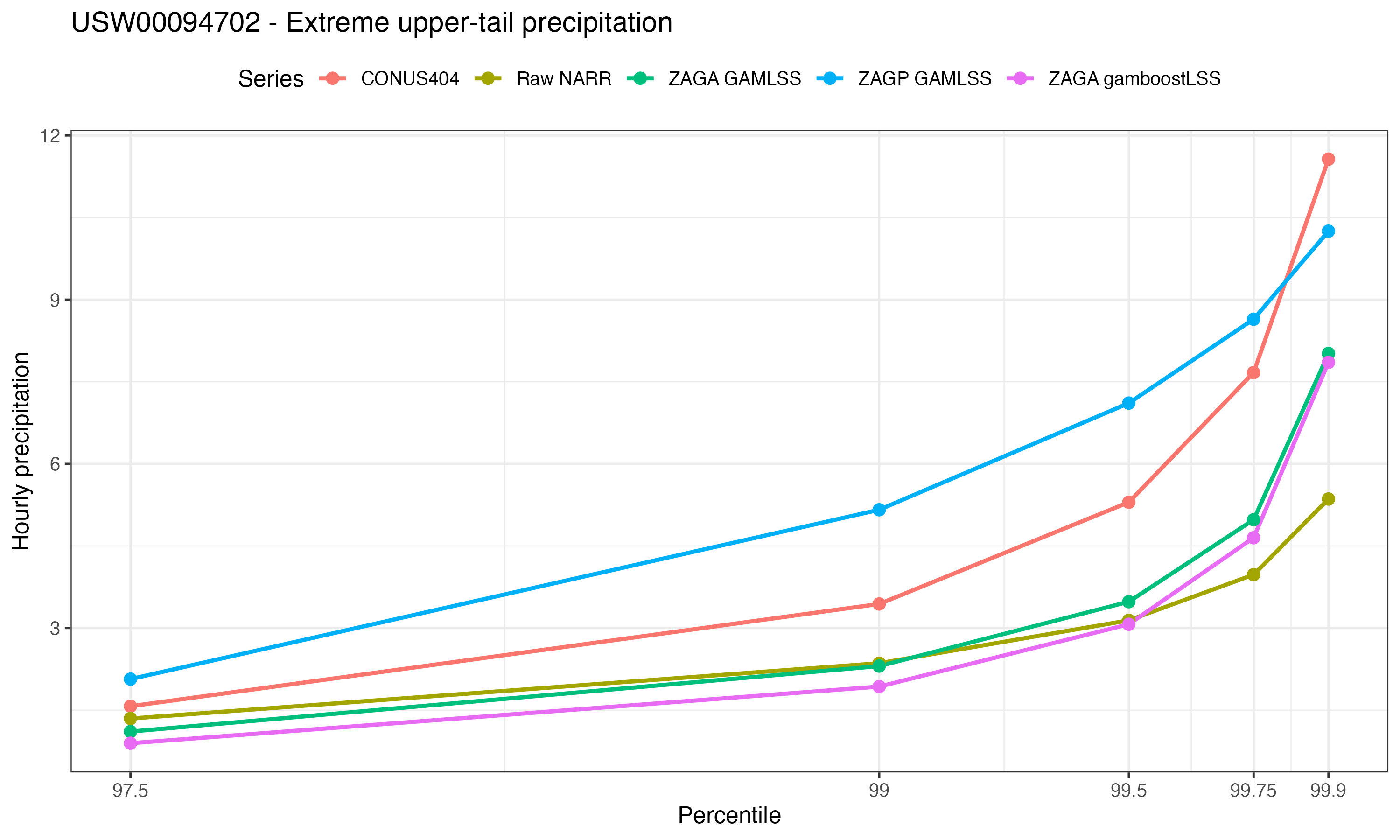}
\caption{Sikorsky}
\end{subfigure}
\hfill
\begin{subfigure}[b]{0.4\textwidth}
\centering
\includegraphics[width=\textwidth]{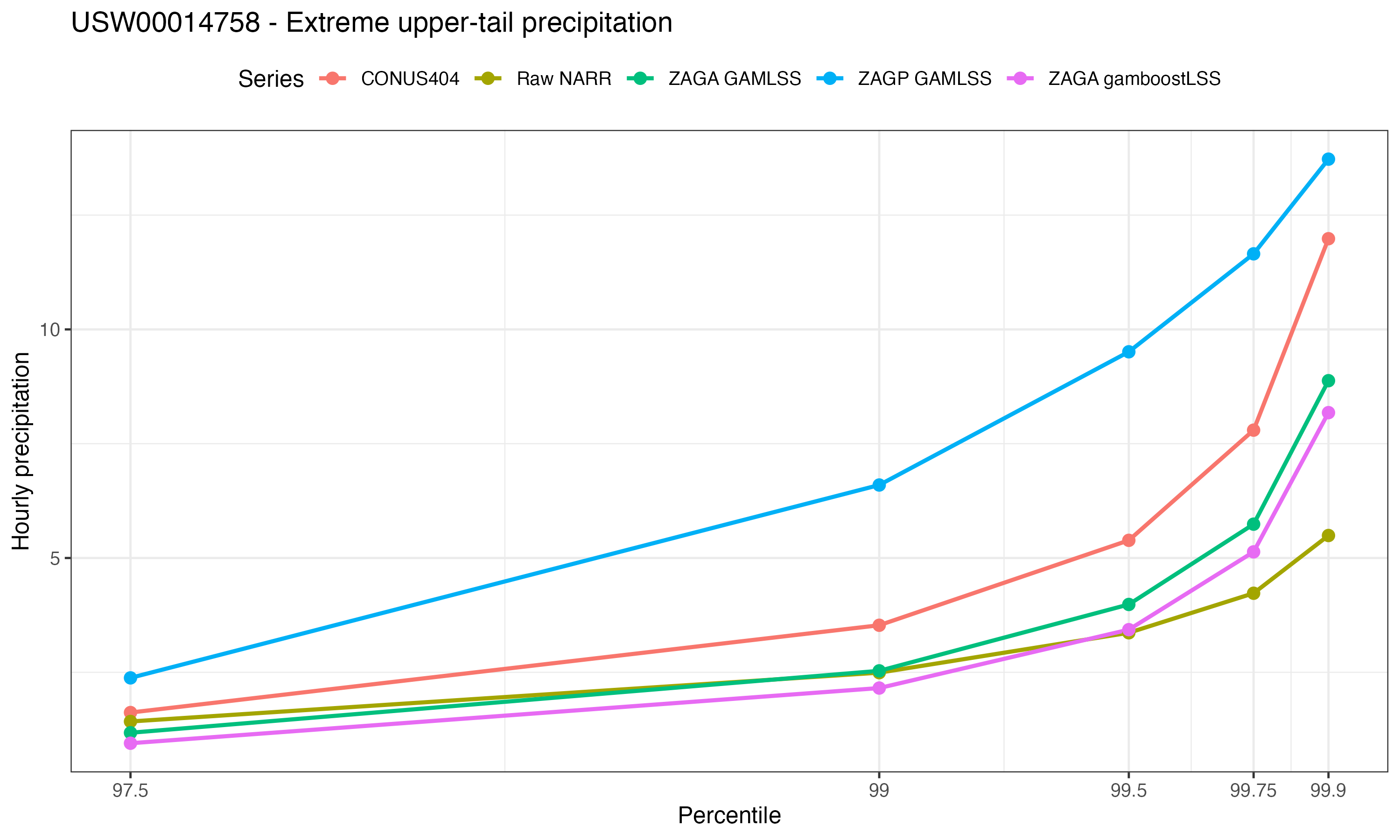}
\caption{New Haven}
\end{subfigure}

\vspace{0.4cm}

\begin{subfigure}[b]{0.4\textwidth}
\centering
\includegraphics[width=\textwidth]{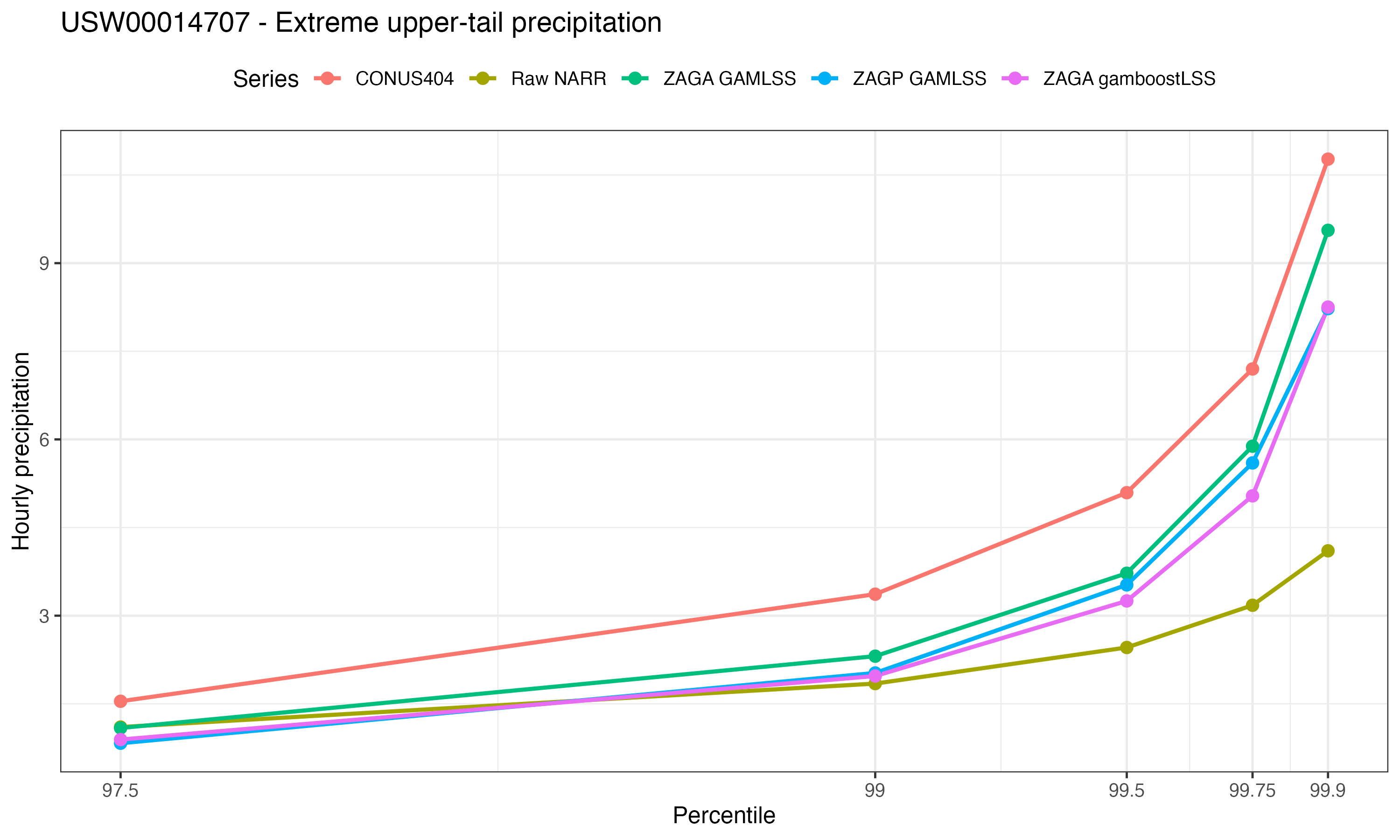}
\caption{Groton}
\end{subfigure}

\caption{Empirical precipitation quantiles for CONUS404, unadjusted NARR, ZAGA \texttt{gamlss}, ZAGA gamboostLSS, and ZAGP \texttt{gamlss} at the coastal Connecticut stations. The curves illustrate differences between the reference and the competing readjustment models, particularly at higher quantiles.}
\label{fig:coastal_quantiles}
\end{figure}

\begin{figure}[H]
\centering

\begin{subfigure}[b]{0.4\textwidth}
\centering
\includegraphics[width=\textwidth]{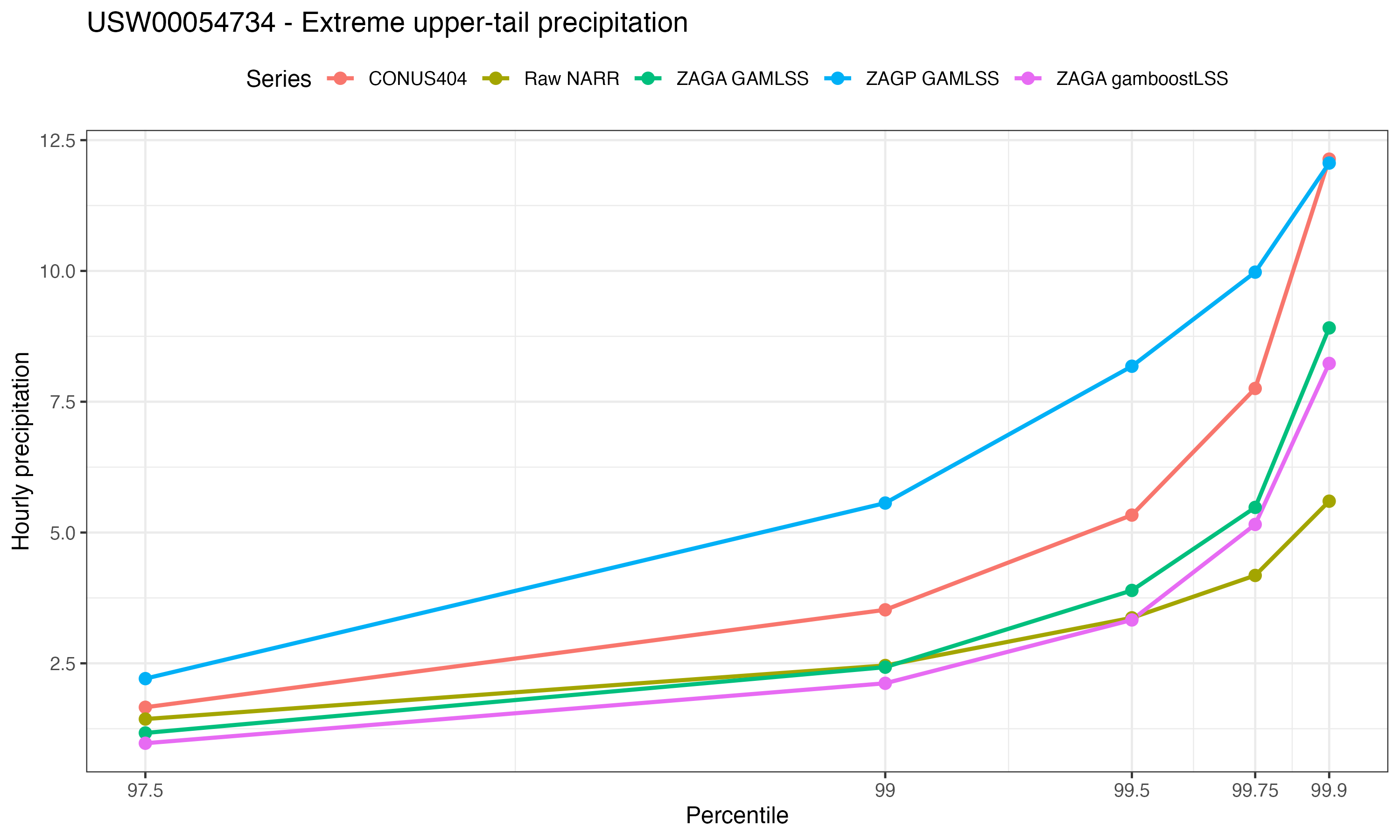}
\caption{Danbury}
\end{subfigure}
\hfill
\begin{subfigure}[b]{0.4\textwidth}
\centering
\includegraphics[width=\textwidth]{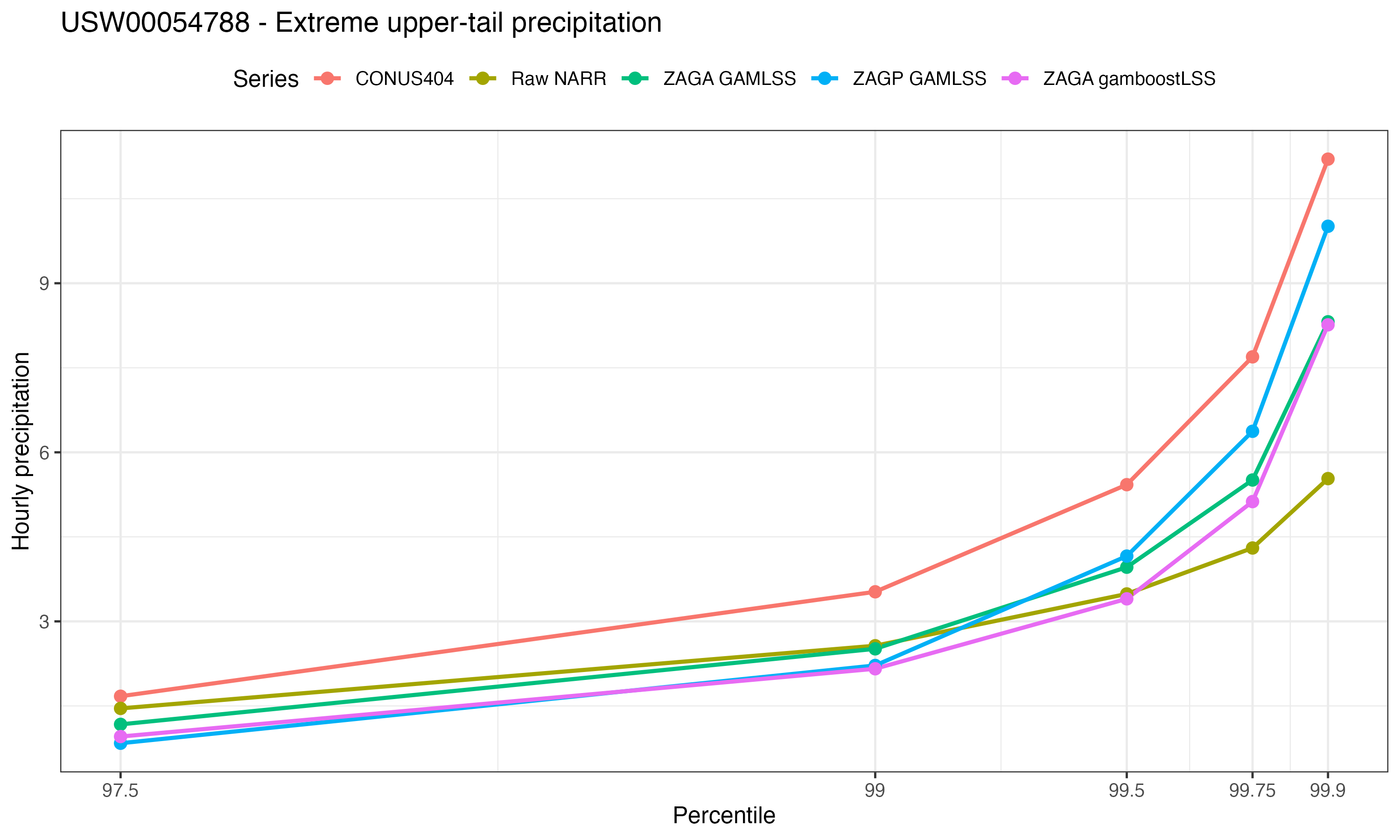}
\caption{Meriden}
\end{subfigure}

\vspace{0.4cm}

\begin{subfigure}[b]{0.4\textwidth}
\centering
\includegraphics[width=\textwidth]{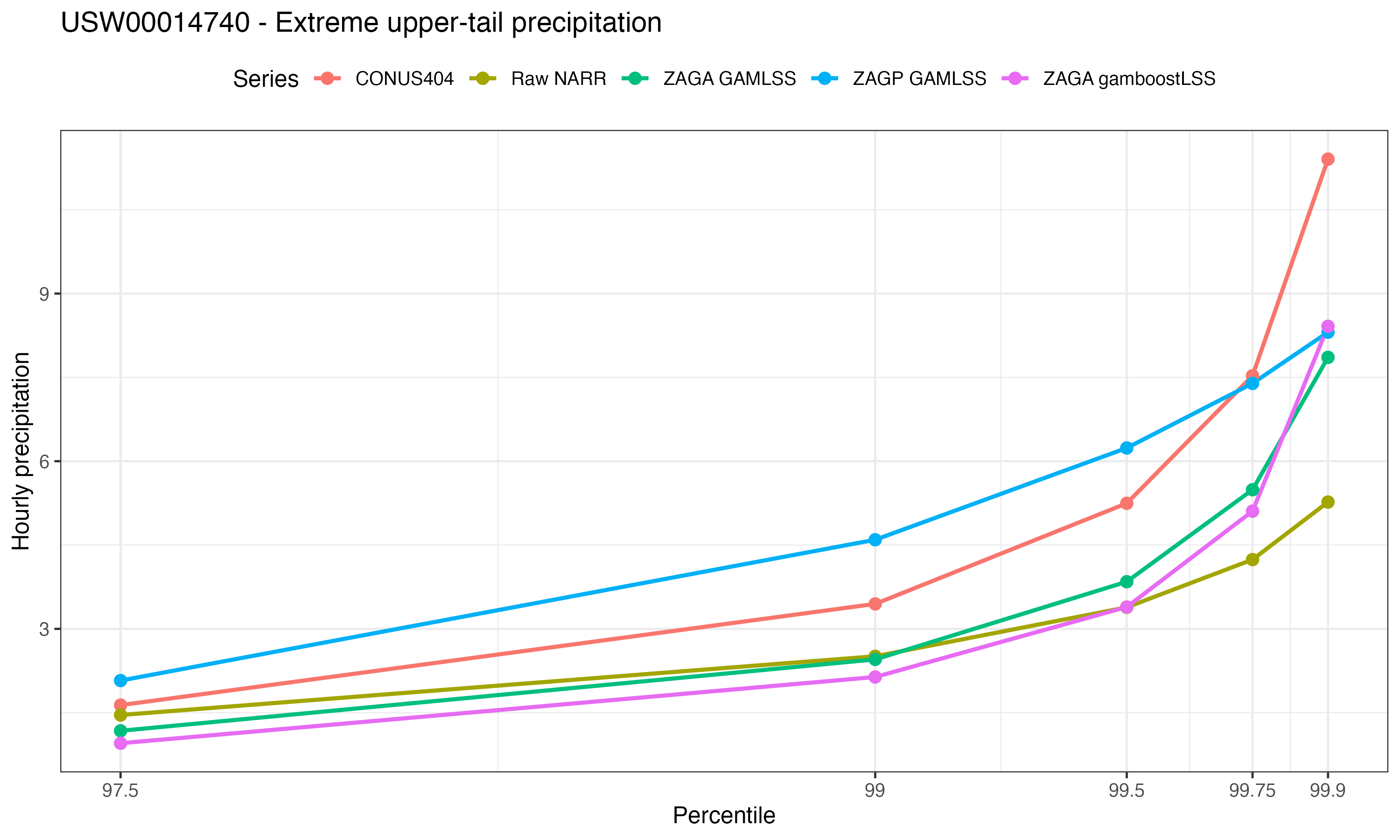}
\caption{Bradley}
\end{subfigure}
\hfill
\begin{subfigure}[b]{0.4\textwidth}
\centering
\includegraphics[width=\textwidth]{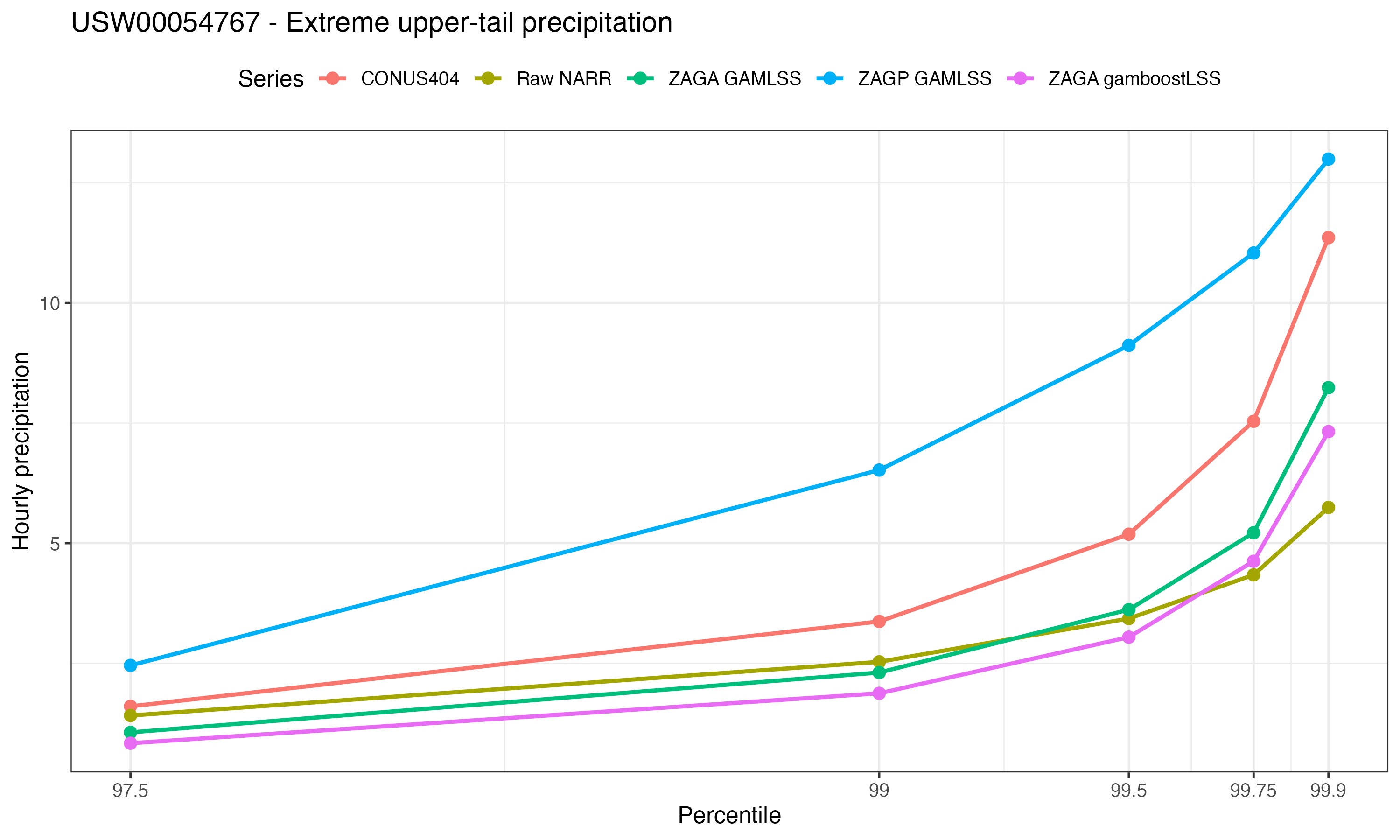}
\caption{Windham}
\end{subfigure}

\caption{Empirical precipitation quantiles for CONUS404, unadjusted NARR, ZAGA \texttt{gamlss}, ZAGA gamboostLSS, and ZAGP \texttt{gamlss} at the inland Connecticut stations. The comparison highlights differences in the representation of upper-tail precipitation amounts.}
\label{fig:inland_quantiles}
\end{figure}

\section{Discussion and Conclusions} \label{sec:conclusion}

This paper develops the Zero-Adjusted Gamma–Pareto (ZAGP) distribution for non-negative observations with frequent zeros, right-skewed positive values, and heavy upper tails. By combining a point mass at zero, a Gamma component for moderate positive observations, and a Pareto upper tail, the proposed distribution extends the conventional zero-adjusted Gamma model while retaining a relatively simple parameterization. We derive its principal distributional properties, develop likelihood-based estimation procedures, and implement the distribution within the \texttt{gamlss} framework. This implementation allows the zero-adjustment probability, Gamma parameters, and Pareto tail shape to depend separately on explanatory variables.

The Monte Carlo study demonstrates generally improving parameter recovery as the sample size increases. The estimators of the Gamma parameters and the zero-adjustment probability exhibit relatively small biases, while estimation of the Pareto shape and threshold is more sensitive to the availability of extreme observations. This distinction is particularly evident in the rare-exceedances scenario, where limited tail information leads to substantially greater estimation error at smaller sample sizes.

The application to hourly precipitation illustrates the practical value of the proposed regression framework. Using CONUS404 as the reference response, ZAGP is employed to readjust NARR precipitation across seven Connecticut weather stations. The proposed model improves upper-tail prediction accuracy relative to unadjusted NARR, conventional ZAGA \texttt{gamlss}, and boosted ZAGA for most of the extreme-precipitation comparisons considered. However, the improvements are not uniform across overall prediction measures, indicating that greater flexibility in modeling extreme values does not necessarily translate into superior performance for every aspect of the response distribution. These findings suggest that ZAGP is particularly useful when accurate representation of large positive observations is a principal modeling objective.

From a statistical practice perspective, the results highlight the importance of matching distributional flexibility to the modeling objective. Conventional zero-adjusted Gamma regression provides a relatively simple approach for non-negative outcomes with frequent zeros, whereas the ZAGP formulation introduces additional flexibility when unusually large positive observations are of particular interest. This flexibility comes with greater estimation difficulty, especially when threshold exceedances are scarce, and does not guarantee improved performance across all evaluation measures. The proposed framework therefore represents a practical alternative rather than a universal replacement for existing zero-adjusted models.

Several limitations warrant consideration. Estimation of the Pareto component becomes less reliable when threshold exceedances are scarce, and the selected threshold may influence both the fitted distribution and the resulting predictions. Furthermore, the precipitation application uses CONUS404 as the reference rather than treating the available station measurements as the primary validation target. The conversion of three-hour NARR precipitation to an hourly analysis grid also introduces an additional approximation. Future research could investigate robustness under model misspecification, alternative threshold-selection procedures, and multivariate or spatiotemporal extensions capable of representing dependence in extreme observations across locations. More generally, the ZAGP formulation offers a practical option for distributional regression problems in which zeros, moderate positive values, and extreme upper-tail observations need to be modeled together.

\section*{Statements and Declarations}
\noindent\textbf{Funding:} The funding for this project was provided by the Connecticut Institute for Resilience and Climate Adaptation (CIRCA) through their climate research seed grants program. 
\medskip \\
\noindent\textbf{Competing interests:}
The authors declare no conflict of interests.
\medskip \\
\noindent\textbf{Data availability:}
The precipitation datasets for \href{https://psl.noaa.gov/data/gridded/data.narr.html}{\textit{NARR}}, \href{https://www.usgs.gov/data/conus404-four-kilometer-long-term-regional-hydroclimate-reanalysis-over-conterminous-united}{\textit{CONUS404}} used in this study are publicly available. The pre-processed data has been made available in this \href{https://github.com/Rohan-Chhatre/precip_2.0}{Github repository}.
\medskip \\
\noindent\textbf{Code availability:} 
The R code associated with defining the ZAGP random variable, simulation study, \texttt{gamlss} implementations have been made available in this \href{https://github.com/Rohan-Chhatre/precip_2.0}{Github repository}.
The repository also sets up some more simulation scenarios along with those described in Section~\ref{subsec:simulation}. It also provides some residual diagnostics in addition to those shown 
in Section~\ref{sec:oos}.
\medskip \\
\noindent\textbf{CRediT Author Statement:}
\textit{RHC}: Conceptualization, Methodology, Software, Formal analysis, Investigation, Validation, Visualization, Writing - original draft, Writing - editing. \textit{NR}: Methodology, Conceptualization, Writing - Review \& Editing, Supervision. \textit{JoD}: Conceptualization, Methodology, Writing - Review \& Editing, Supervision.
\medskip \\
\noindent\textbf{Acknowledgements I:} 
The authors thank Dr. Zheng Ren and Dr. Marc De Vos for their helpful suggestions and for assistance in obtaining the data.
\medskip \\
\noindent\textbf{Acknowledgements II:}
The authors acknowledge the use of Mathematica  \citep{Mathematica} for simplifying some results presented in Appendix~\ref{app:limiting_distributions},~\ref{app:zagp_mle_gamma}. Additional details of this implementation are available on \href{https://github.com/Rohan-Chhatre/precip_2.0}{Github}. 
\medskip \\
\noindent\textbf{Declaration of generative AI:}
During the preparation of this work, the authors used ChatGPT to assist with language editing and manuscript organization. After using this tool, the authors reviewed and edited the content as needed and take full responsibility for the content of the publication.
\section*{Bibliography}
\bibliography{references}
\appendix

\section{Proofs of Limiting Distribution Results}
\label{app:limiting_distributions}

\subsection{Proof of Proposition~\ref{prop:zagp_zaga}}

\begin{proof}
Let $Z\sim\operatorname{ZAGP}(\mu,\sigma,\nu,\tau;u)$.
For any fixed $y>0$, there exists a sufficiently
large $u$ such that $y\leq u$. Therefore, for $y\leq u$, the c.d.f of $Z$ is given in \eqref{eq:zagp_cdf}
\begin{align*}
\lim_{u\to\infty}F_{Z_u}(y)
&=\nu+(1-\nu)F_X(y\mid\mu,\sigma)\\
&=F_Y(y\mid\mu,\sigma,\nu)
\end{align*}
where $Y\sim\operatorname{ZAGA}(\mu,\sigma,\nu)$.
For $y<0$, both distribution functions equal zero.
Thus, convergence holds at every continuity point
of the limiting CDF, implying
\begin{align}    
Z\xrightarrow[u\to\infty]{d}Y
\label{eq:proof_prop_1}
\end{align}

\end{proof}

\subsection{Proof of Proposition~\ref{prop:zagp_gp}}

\begin{proof}
For $0<y\leq u$, taking $\nu\to0$ gives
\begin{align*}
\lim_{\nu\to0}F_{Z_\nu}(y)
&=\lim_{\nu\to0}
\left[\nu+(1-\nu)F_X(y\mid\mu,\sigma)\right]\\
&=F_X(y\mid\mu,\sigma)
\end{align*}

For $y>u$,
\begin{align*}
\lim_{\nu\to0}F_{Z_\nu}(y)
&=1-[1-F_X(u\mid\mu,\sigma)]
\left(\frac{u}{y}\right)^\tau
\end{align*}
Since the distribution functions converge at every
continuity point of the limiting Gamma--Pareto
distribution, we conclude that
\[
Z_\nu \xrightarrow{d} V,
\qquad \nu\to 0,
\]
where $V\sim\mathrm{GP}(\mu,\sigma,\tau,u)$.

\end{proof}

\subsection{Proof of Proposition~\ref{prop:zagp_degenerate}}

\begin{proof}
For any $\varepsilon>0$, since $Z_\nu\geq0$,
\begin{align*}
P(|Z_\nu|>\varepsilon)
&=P(Z_\nu>\varepsilon)\\
&\leq P(Z_\nu>0)\\
&=1-\nu
\end{align*}

As $\nu\to1$,
\[
P(|Z_\nu|>\varepsilon)\to0
\]

Therefore,
\[
Z_\nu\xrightarrow[\nu\to1]{P}0
\]
Since convergence in probability implies
convergence in distribution,
\[
Z_\nu\xrightarrow[\nu\to1]{d}0
\]
\end{proof}

\section{Maximum likelihood estimation of the $\mu,\sigma$ parameters}
\label{app:zagp_mle_gamma}

We derive the maximum likelihood estimating equations for the Gamma parameters $\mu$ and $\sigma$ of the proposed zero-adjusted Gamma--Pareto (ZAGP) distribution
. Let $Y_1,\ldots,Y_n$ be independent observations from the ZAGP distribution. 
Under the Gamma parameterization,
\begin{equation}    
\label{eq:gamma_reparam}
k=\frac{1}{\sigma^2},
\qquad
\theta=\mu\sigma^2
\end{equation}
the Gamma density under the proposed reparameterization is
\begin{equation}
f_G(y;\mu,\sigma)
=
\frac{y^{k-1}e^{-y/\theta}}
{\Gamma(k)\theta^k}
\quad \mathbf{1}(y>0)
\end{equation} 
Define
\begin{equation*}
z=\frac{u}{\mu\sigma^2},
\qquad
Q(k,z)=\frac{\Gamma(k,z)}{\Gamma(k)}
\label{eq:zagp_Q_definition}
\end{equation*}
where $\Gamma(k,z)$ denotes the upper incomplete Gamma function. Thus,
\[
S_G(u;\mu,\sigma)=Q(k,z)
\]
The component of the log-likelihood depending on
$(\mu,\sigma)$ is
\begin{equation}
\ell_G(\mu,\sigma)
=
\sum_{i\in\mathcal I_B}
\log f_G(Y_i;\mu,\sigma)
+
n_T\log Q(k,z).
\label{eq:zagp_gamma_loglik}
\end{equation}

\subsection{Maximum likelihood estimation of $\mu$}

Differentiating the Gamma log-density with respect to
$\mu$ gives
\begin{equation*}
\frac{\partial}{\partial\mu}
\log f_G(y;\mu,\sigma)
=
\frac{y-\mu}{\mu^2\sigma^2}
\label{eq:zagp_mu_bulk_score}
\end{equation*}
For the Pareto-tail contribution, the Gamma survival
probability depends on $\mu$ through
$z=u/(\mu\sigma^2)$. Since
\[
\frac{\partial z}{\partial\mu}
=-\frac{z}{\mu}
\]
and
\[
\frac{\partial Q(k,z)}{\partial z}
=
-\frac{z^{k-1}e^{-z}}{\Gamma(k)}
\]
the chain rule yields
\begin{align}
\frac{\partial}{\partial\mu}\log Q(k,z)
&=
\frac{1}{Q(k,z)}
\frac{\partial Q(k,z)}{\partial z}
\frac{\partial z}{\partial\mu}
\nonumber\\
&=
\frac{z^k e^{-z}}
{\mu\Gamma(k)Q(k,z)}
\label{eq:zagp_mu_tail_score}
\end{align}

Define
\begin{equation}
A(k,z)=\frac{z^k e^{-z}}{\Gamma(k)}
\label{eq:zagp_A_definition}
\end{equation}

Combining the Gamma and Pareto-tail contributions,
the score function for $\mu$ is
\begin{equation}
\frac{\partial\ell_G}{\partial\mu}
=
\sum_{i\in\mathcal I_B}
\frac{Y_i-\mu}{\mu^2\sigma^2}
+
\frac{n_T}{\mu}
\frac{A(k,z)}{Q(k,z)}
\end{equation}

Setting the score equal to zero and rearranging gives
\begin{equation}
\widehat{\mu}
=
\frac{
\displaystyle\sum_{i\in\mathcal I_B}Y_i
}{
\displaystyle
n_B
-
n_T\widehat{\sigma}^{\,2}
\frac{
A(\widehat{k},\widehat{z})
}{
Q(\widehat{k},\widehat{z})
}
}
\label{eq:zagp_mu_mle}
\end{equation}
where
\[
\widehat{k}=\widehat{\sigma}^{-2}
,\qquad
\widehat{z}
=
\frac{u}{\widehat{\mu}\widehat{\sigma}^{\,2}}
\]
Equation~\eqref{eq:zagp_mu_mle} provides an implicit
expression for the maximum likelihood estimator of
$\mu$, since $\widehat{\mu}$ also appears through
$\widehat{z}$ on the right-hand side.

\subsection{Maximum likelihood estimation of $\sigma$}

The Gamma log-density can be expressed as
\begin{equation}
\log f_G(y;\mu,\sigma)
=
(k-1)\log y
-\frac{y}{\mu\sigma^2}
-k\log(\mu\sigma^2)
-\log\Gamma(k)
\end{equation}
Using
\[
\frac{\partial k}{\partial\sigma}
=-\frac{2}{\sigma^3},
\qquad
\frac{\partial z}{\partial\sigma}
=-\frac{2z}{\sigma}
\]
differentiation with respect to $\sigma$ gives
\begin{equation}
\frac{\partial}{\partial\sigma}
\log f_G(y;\mu,\sigma)
=
\frac{2}{\sigma^3}
\left[
\frac{y}{\mu}-1
+\log\left(\frac{\mu\sigma^2}{y}\right)
+\psi(k)
\right],
\label{eq:zagp_sigma_bulk_score}
\end{equation}
where $\psi(k)=\frac{\Gamma'(x)}{\Gamma(x)}$ denotes the digamma function.
For the Pareto-tail contribution, applying the chain
rule to $\log Q(k,z)$ gives
\begin{align}
\frac{\partial}{\partial\sigma}\log Q(k,z)
&=
\frac{\partial\log Q(k,z)}{\partial k}
\frac{\partial k}{\partial\sigma}
+
\frac{\partial\log Q(k,z)}{\partial z}
\frac{\partial z}{\partial\sigma}
\nonumber\\
&=
-\frac{2}{\sigma^3}
\frac{\partial\log Q(k,z)}{\partial k}
+
\frac{2}{\sigma}
\frac{A(k,z)}{Q(k,z)}
\label{eq:zagp_sigma_tail_score}
\end{align}

The resulting score function is
\begin{equation}
\begin{aligned}
\frac{\partial\ell_G}{\partial\sigma}
={}&
\frac{2}{\sigma^3}
\sum_{i\in\mathcal I_B}
\left[
\frac{Y_i}{\mu}-1
+\log\left(\frac{\mu\sigma^2}{Y_i}\right)
+\psi(k)
\right]
-
\frac{2n_T}{\sigma^3}
\frac{\partial\log Q(k,z)}{\partial k}
+
\frac{2n_T}{\sigma}
\frac{A(k,z)}{Q(k,z)}
\end{aligned}
\label{eq:zagp_sigma_score}
\end{equation}
Setting this expression equal to zero and multiplying
by $\sigma^3/2$ yields the estimating equation
\begin{equation*}
\begin{aligned}
0={}&
\sum_{i\in\mathcal I_B}
\left[
\frac{Y_i}{\widehat{\mu}}-1
+
\log\left(
\frac{\widehat{\mu}\widehat{\sigma}^{\,2}}{Y_i}
\right)
+
\psi(\widehat{k})
\right]-
n_T
\left.
\frac{\partial\log Q(k,z)}{\partial k}
\right|_{(\widehat{k},\widehat{z})}
+
n_T\widehat{\sigma}^{\,2}
\frac{A(\widehat{k},\widehat{z})}
{Q(\widehat{k},\widehat{z})}
\end{aligned}
\end{equation*}

\begin{equation}    
\label{eq:zagp_sigma_mle}
\begin{aligned}
\widehat{\sigma}
=\exp\Bigg\{
&-\frac{1}{2n_B}
\sum_{i\in\mathcal I_B}
\left[
\frac{Y_i}{\widehat{\mu}}-1+
\log\left(\frac{\widehat{\mu}}{Y_i}\right)
\right]-\frac12\psi(\widehat{k})
+\frac{n_T}{2n_B}
\left.
\frac{\partial\log Q(k,z)}{\partial k}
\right|_{(\widehat{k},\widehat{z})}- \ \frac{n_T\widehat{\sigma}^{\,2}}{2n_B}
\frac{A(\widehat{k},\widehat{z})}
{Q(\widehat{k},\widehat{z})}
\Bigg\}
\end{aligned}
\end{equation}
\\
Unlike the estimators of the zero adjustment and Pareto tail-shape parameters, the estimators
$\widehat{\mu}$ and $\widehat{\sigma}$ do not
generally admit explicit closed-form solutions. They are obtained numerically by maximizing $\ell_G(\mu,\sigma)$, or equivalently by solving~\eqref{eq:zagp_mu_score}~and~\eqref{eq:zagp_sigma_score} and verifying that the resulting solution maximizes the likelihood.

In the implemented ZAGP \texttt{gamlss} family, these analytical score expressions form the basis of the parameter-specific first derivatives used during estimation. The derivative with respect to the Gamma shape argument of $\log Q(k,z)$ is evaluated numerically using the first principle of derivatives.
\section{Derivation of Characteristic Function, and Moments}\label{app:zagp_moments_derivation}
In this section, we derive the Characteristic Function (C.F.), Moments associated with the ZAGP distribution. We consider the random variable $Z\sim ZAGP(\mu,\sigma,\nu,\tau,u)$ for the remainder of this section.
\subsection{Characteristic Function of ZAGP}
\begin{proposition}
\label{prop:cf_zagp}
    Let the random variable $Z\sim ZAGP(\mu,\sigma,\nu,\tau,u)$, $k=\frac{1}{\sigma^2}$, and $\theta=\mu \sigma^2$. 
    The characteristic function of $Z$, denoted by
    $C_Z(t)$, exists for all $t\in\mathbb{R}$ and,
    for $t\neq0$, it can be represented as
    \begin{equation*}
    \mathrm{C}_Z(t) =
    \nu \ +
    \bigg\{\frac{(1-\nu)\ \gamma(k,(\theta^{-1}-\mathrm{i}t)u)\ (\theta^{-1}-\mathrm{i}t)^{-k}}{\theta^k\Gamma(k)}\bigg\} \ + 
    \bigg\{(1-\nu)\ (1-F_G(u;k,\theta))\ (-\mathrm{i}t)^{\tau}\ \Gamma(-\tau,-\mathrm{i}tu)\ \tau u^{\tau} \bigg\}
    \end{equation*}
\end{proposition}

\begin{proof}
Using the definition of Characteristic Function, let $\mathrm{i}=\sqrt{-1}$ such that
\begin{align*}
    \mathrm{C}_Z(t) = \mathbb{E}(e^{\mathrm{i}tz}), \ \forall \ t\in \mathbb{R}
\end{align*}
We use the expression for the p.d.f of ZAGP distribution defined in~\eqref{eq:zagp_pdf}. Consider $t\in \mathbb{R}$


\begin{align}
    \mathbb{E}(e^{\mathrm{i}tz}) &=\int_{0}^{\infty}e^{\mathrm{i}tz} \cdot f_Z(z \mid \mu,\sigma,\nu,\tau,u) \ dz \notag \\
    &= (\nu \cdot e^{\mathrm{i}t0}) \ + \
    \int_{0}^{u}(1-\nu)\frac{1}{(\sigma^2\mu)^{1/\sigma^2}\Gamma(1/\sigma^2)} \ z^{\big(\frac{1}{\sigma^2}-1\big)} \ e^{-z/\sigma^2\mu} \ e^{\mathrm{i}tz} \cdot dz \notag \\
    & \ \ \ \ \ \  +\int_{u}^{\infty}\frac{\tau u^{\tau}}{z^{\tau+1}} \ e^{\mathrm{i}tz} \cdot (1-\nu)\big(1-F_G(u;\mu,\sigma)\big) \cdot dz
\label{eq:C.1.1}
\end{align}
For simplifying this expression, we substitute
$k=\frac{1}{\sigma^2}$, and $\theta=\mu \sigma^2$. Observe that the first integral in~\eqref{eq:C.1.1} can be represented as follows:

\begin{align}
     \int_{0}^{u}(1-\nu)\frac{1}{(\sigma^2\mu)^{1/\sigma^2}\Gamma(1/\sigma^2)} \ z^{\big(\frac{1}{\sigma^2}-1\big)} \ e^{-z/\sigma^2\mu} \ e^{\mathrm{i}tz} \cdot dz
     &=
     \int_{0}^{u}(1-\nu)\frac{1}{(\theta)^{k}\Gamma(k)} \ z^{(k-1)} \ e^{-z/\theta} \ e^{\mathrm{i}tz} \cdot dz \notag \\
     &=
     (1-\nu) \ \frac{1}{(\theta)^{k}\Gamma(k)} \cdot \int_{0}^{u} z^{(k-1)} \ \ e^{-z \big(\theta^{-1} - \mathrm{i}t\big)} \notag 
\end{align}
We can use the Lower Incomplete gamma function~\citep{NIST:DLMF,Gradshteyn2014} to further simplify this integral, and hence we get
\begin{align}
  (1-\nu) \ \frac{1}{(\theta)^{k}\Gamma(k)} \cdot \int_{0}^{u} z^{(k-1)} \ \ e^{-z \big(\theta^{-1} - \mathrm{i}t\big)}
     &=
    (1-\nu) \ \frac{\gamma\big(k,(\theta^{-1}-it)\cdot u\big) \cdot (\theta^{-1}-it)^{-k}}{(\theta)^{k}\Gamma(k)}
\label{eq:C.1.2}    
\end{align}

For $t\neq0$, the Pareto contribution in~\eqref{eq:C.1.1} can be expressed in terms of the upper incomplete Gamma function~\citep{NIST:DLMF,Gradshteyn2014} as

\begin{align}
    \int_{u}^{\infty}\frac{\tau u^{\tau}}{z^{\tau+1}} \ e^{\mathrm{i}tz} \cdot (1-\nu)\big(1-F_G(u;\mu,\sigma)\big) \cdot dz
    &=
    (1-\nu)\big(1-F_G(u;\mu,\sigma)\big) \cdot (-\mathrm{i}t)^{\tau} \cdot
    \Gamma(-\tau, -\mathrm{i}tu) \cdot \tau u^{\tau}
\label{eq:C.1.3}
\end{align}
Substituting ~\eqref{eq:C.1.2},~and~\eqref{eq:C.1.3} in~\eqref{eq:C.1.1} yields an expression for the Characteristic Function of the random variable $Z$ in~\eqref{eq:cf_zagp}, thus proving the Proposition~\ref{prop:cf_zagp}.

\begin{align*}
       \mathrm{C}_Z(t) =
    \nu \ +
    \bigg\{\frac{(1-\nu)\ \gamma(k,(\theta^{-1}-\mathrm{i}t)u)\ (\theta^{-1}-\mathrm{i}t)^{-k}}{\theta^k\Gamma(k)}\bigg\} \ + 
    \bigg\{(1-\nu)\ (1-F_G(u;k,\theta))\ (-\mathrm{i}t)^{\tau}\ \Gamma(-\tau,-\mathrm{i}tu)\ \tau u^{\tau} \bigg\}
\end{align*}
\end{proof}
The preceding representation holds for $t\neq0$. At $t=0$, using the defining integral, we obtain
\begin{align*}
C_Z(0)
&=\nu+(1-\nu)F_G(u;k,\theta)\\
&\quad +(1-\nu)[1-F_G(u;k,\theta)]\\
&=1.
\end{align*}
Moreover, by dominated convergence, $\lim_{t\to0}C_Z(t)=1$. Therefore, the characteristic function exists and is continuous for every $t\in\mathbb{R}$, completing the proof.

\end{document}